\documentclass[
  notitlepage,
  twocolumn,
  preprintnumbers,
  longbibliography,
  noeprint,
  superscriptaddress,
  aps,
  prl,
  amsmath,
  amssymb,
]{revtex4-2}

\usepackage{physics}
\usepackage{tikz}
\usepackage{tkz-euclide}
\usetikzlibrary{positioning}
\usetikzlibrary{decorations.markings}
\usepackage{ifthen}
\usepackage{braket}

\usepackage{amsmath}
\usepackage{amsthm, amssymb}
\usepackage{slashed} 
\usepackage{graphicx}
\usepackage{xcolor}
\usepackage{bm}
\usepackage{braket}

\usepackage[colorlinks=true,linkcolor=magenta,citecolor=magenta,hypertexnames=false]{hyperref}
\usepackage{dsfont}
\usepackage{changepage}
\usepackage{array}
\usepackage{orcidlink}

\def\be{\begin{equation}}
\def\ee{\end{equation}}
\def\ba{\begin{align}}
\def\ea{\end{align}}
\def\>{\rangle}
\def\<{\langle}

\def\bea{\begin{eqnarray}}
\def\eea{\end{eqnarray}}
\def\>{\rangle}
\def\<{\langle}

\newcommand{\magenta}[1]{\textcolor{magenta}{#1}}

\theoremstyle{definition}

\theoremstyle{remark}

\tikzset{midarrow/.style={
    decoration={markings,
        mark= at position 0.625 with {\arrow{#1}} ,
    },
    postaction={decorate}
  }
}

\tikzset{beginarrow/.style={
    decoration={markings,
        mark= at position 0.375 with {\arrow{#1}} ,
    },
    postaction={decorate}
  }
}
\tikzset{endarrow/.style={
    decoration={markings,
        mark= at position 0.875 with {\arrow{#1}} ,
    },
    postaction={decorate}
  }
}

\expandafter\def\expandafter\normalsize\expandafter{%
    \normalsize%
    \setlength\abovedisplayskip{10pt}%
    \setlength\belowdisplayskip{10pt}%
    \setlength\abovedisplayshortskip{-6pt}%
    \setlength\belowdisplayshortskip{2pt}%
}

\begin{document}

\title{Tripartite junction law for the boundary dimension of PEPS}
\author{Kang Wang \orcidlink{0009-0004-6610-6817}}
\affiliation{Department of Physics and Astronomy, University of Pittsburgh, PA 15213, USA}

\author{Zhehao Dai \orcidlink{0000-0002-3789-5683}}
\email{daizhehao@pitt.edu}
\affiliation{Department of Physics and Astronomy, University of Pittsburgh, PA 15213, USA}

\begin{abstract}
Computing physical observables in a projected entangled-pair state (PEPS) requires a boundary dimension $\chi$ in addition to its bond dimension $D$, but the physical meaning of the boundary dimension $\chi$ remains unclear. We relate $\chi$ to the tripartite entanglement of three regions that meet at a T junction, quantified by the R\'enyi-2 genuine multi-entropy $\tilde{S}_2^{(3)}$. We develop an efficient boundary matrix product states (bMPS) algorithm that evaluates this quantity.
For PEPS with $C_{3v}$ and $C_{4v}$ symmetry, we prove the junction law
$\tilde{S}_2^{(3)}\leq 3\ln\chi$ and
$\tilde{S}_2^{(3)}\leq\tfrac92\ln\chi$ respectively.
We further show that boundary truncation acts as a cutoff in critical PEPS, where
$\tilde{S}_2^{(3)}=b_\xi\ln\xi_\chi+\mathrm{const}$ with $\xi_\chi$ the correlation length induced by $\chi$. We tested this scaling in three models: the critical classical Ising PEPS, a critical fermionic PEPS, and the transverse-field Ising PEPS close to the critical point.
Our work provides a powerful tool for detecting multipartite entanglement in gapped and gapless 2D states and reveals a new type of constraint on the complexity of tensor network algorithms.
\end{abstract}

\maketitle

\begin{figure}[t]
  \centering
  \includegraphics[width=\columnwidth]{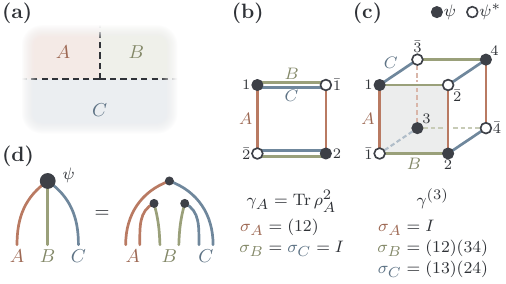}
  \caption{(a) The 2D space divided into 3 regions $A$, $B$, $C$ by the T junction. (b) Replica contraction for the purity $\gamma_A$. Filled and open circles labeled by $r$ and $\bar r$ denote the ket and bra of replica $r$, respectively. Lines represent physical indices in the three regions, and connected lines are summed.
  (c) Four-replica cubic contraction for $\gamma^{(3)}$ in Eq.~\eqref{eq:gamma3}. 
  (d) A triangle state [Eq.~\eqref{eq:triangle}] formed by entangled pairs.
}
  \label{fig:replica}
\end{figure}

\begin{figure*}[t]
  \centering
  \includegraphics[width=\textwidth]{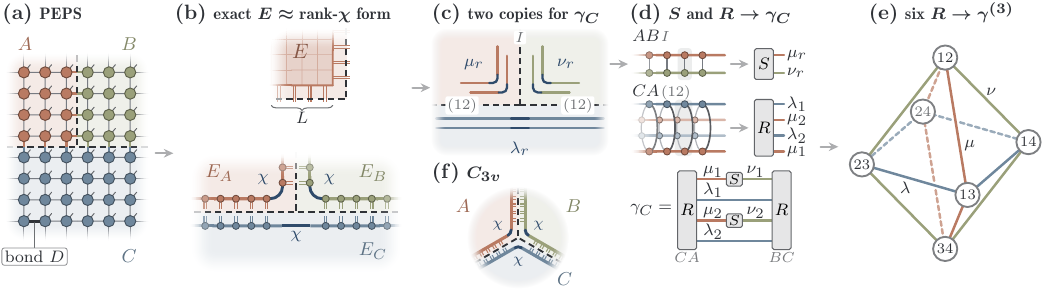}
  \caption{(a) PEPS of bond dimension $D$ partitioned into $A$, $B$, and $C$. (b) Exact environment $E$ of a quadrant, and its rank-$\chi$ bMPS form with two arms joined by a corner bond of dimension $\chi$. Below: bMPS forms of $E_A$, $E_B$, and $E_C$. (c) To compute $\gamma_C$, we take two copies of each environment ($r=1,2$), with corner indices $\mu_r,\nu_r,\lambda_r = 1,2\dots,\chi$. At each interface these bMPS are contracted according to the relative permutations $\sigma_X^{-1}\sigma_Y$. (d) The contraction along the $AB$ and $CA$ interfaces towards the junction, their fixed points $S$ and $R$, and the result for $\gamma_C$.
  (e) The cubic $\gamma^{(3)}$ reduces to the contraction of four copies of the environment in each region, resulting in the octahedron contraction of six $R$ tensors. (f) The $C_{3v}$ setting of three $120^\circ$ wedges.}
  \label{fig:network}
\end{figure*}

\magenta{\it Introduction|}%
Tensor networks provide powerful tools and a useful language for the study of strongly correlated materials and quantum circuits~\cite{Orus2014,Cirac2021,Xiang2023}. In one dimension, matrix product states (MPS) efficiently 
approximate ground states of local Hamiltonians~\cite{VerstraeteCirac2006,Hastings2007}.
The accuracy of an MPS representation is controlled by its bond dimension $D$, which determines the maximum entanglement entropy kept in the MPS: $S\leq\ln D$.
Given the tensors, any local observable $\langle\Psi|O|\Psi\rangle$ can be computed exactly with a computational complexity $O(L\cdot poly(D))$, where $L$ is the system size.
For projected entangled-pair states (PEPS)~\cite{Verstraete2004} in two dimensions, the bond dimension also upper bounds the entropy: for a region $A$ with circumference $|\partial A|$, $S(A)\le|\partial A|\ln D$~\cite{Verstraete2006,Eisert2010}.
However, given a PEPS with a finite bond dimension, the exact contraction of $\langle\psi|O|\psi\rangle$ is exponentially hard in system size~\cite{Schuch2007}.
In practice, the contraction is approximated using corner transfer matrices~\cite{Baxter1968,Baxter1978,Nishino1996,Orus2009,Zhang2026} or boundary matrix product states (bMPS)~\cite{Verstraete2004,OrusVidal2008,ZaunerStauber2018,Fishman2018}, whose accuracy and cost are controlled by the boundary dimension $\chi$.
This boundary dimension is essential for any PEPS calculation and it can vary strongly for different quantum states~\cite{Cirac2011}, but the physical meaning of the boundary dimension is still unclear.

Recently, progress has been made for a special class of quantum states: it was shown that any state with no tripartite entanglement, when the 2D system is divided into three segments by a T-junction [Fig.~\ref{fig:replica}(a)], can be represented by a PEPS with \textit{boundary dimension} 1, and vice versa~\cite{Daizerotripartite}.
It is tempting to think about the following picture: the bond dimension mediates bipartite entanglement, whereas the boundary dimension mediates tripartite entanglement.

To make this idea more quantitative, recent developments in multipartite entanglement come in handy.
In the past decade, many multipartite entanglement probes, for example, entanglement of purification~\cite{Terhal2002,Zou2021}, Markov gap~\cite{Dutta2021,Hayden2021,Zou2021,Siva2022,Zhou26Markovgap}, negativity~\cite{VidalWerner2002,Sabin2008}, and polynomial invariants~\cite{97quantuminfo,Eltschka2012,Gadde2022,Penington2023}, have been proposed or revived to quantify different aspects of multipartite entanglement.
For many different measures, it was shown that the tripartite entanglement in the T-junction geometry is finite for gapped ground states~\cite{Iizuka2026,Siva2022,LiuYH2024}, $O(\log(L))$ for conformal field theories~\cite{Hui26Tripartite,Ma2026negative} and $O(L)$ in the presence of a Fermi surface~\cite{Hui26Tripartite}.
Although many of these measures are difficult to compute in the thermodynamic limit, polynomial invariants are naturally compatible with PEPS: they are contractions of $n$ copies of the wavefunction and its complex conjugate that naturally generalize R\'enyi entropies to multipartite systems.
One of the simplest tripartite entanglement measures constructed from polynomial invariants is the R\'enyi-2 genuine multi-entropy~\cite{Harper2024,Liu2025,Iizuka2025}, $\tilde{S}_2^{(3)}$, which will be the focus of this work.

In the following, we present three results that relate the R\'enyi-2 genuine multi-entropy to the boundary dimension of a PEPS
\begin{enumerate}
    \item Algorithm: an efficient way to compute the genuine multi-entropy of a given PEPS from boundary contraction.
    \item Junction law of symmetric PEPS: for PEPS with $C_{3v}$ or $C_{4v}$ symmetry, the R\'enyi-2 genuine multi-entropy lower bounds the boundary dimension.
    \begin{align}
       \text{$C_{3v}:$ } \tilde{S}_2^{(3)}\le 3\ln \chi \,;\quad \text{$C_{4v}:$ } \tilde{S}_2^{(3)}\le \frac{9}{2}\ln \chi
    \end{align}
    \item Finite tripartite entanglement scaling: For PEPS with power-law correlations, truncating the boundary dimension induces a finite correlation length that scales as $\xi_\chi\propto\chi^\kappa$~\cite{Tagliacozzo2008,Pollmann2009,Rader2018,Corboz2018,Vanhecke2022} and a finite tripartite entanglement $\tilde{S}_2^{(3)}\sim b_\xi\ln \xi_\chi$.
\end{enumerate}

\magenta{\it Multi-entropy|}%
Consider a normalized pure state $|\psi\rangle$ shared by three parties $A$, $B$ and $C$ meeting at a tri-junction [Fig.~\ref{fig:replica}(a)]. R\'enyi entropies and their multipartite generalizations are constructed by contracting $n$ copies of the ket $|\psi\rangle$ with $n$ copies of the bra $\langle\psi|$. 
Within each region $X$ ($X=A,B,C$), the physical leg of the $r$th copy of $\psi$ is contracted with that of the $\sigma_X(r)$th copy of $\psi^*$, where $\sigma_X$ is a permutation of the $n$ replicas in region $X$.
For instance, the bipartite purity $\gamma_A=e^{-S_2(A)}$ of region $A$ uses $n=2$ replicas with the swap $\sigma_A=(12)$ in region $A$ and the identity $\sigma_B=\sigma_C=I$ in regions $B$ and $C$, forming the two-replica loop in Fig.~\ref{fig:replica}(b).

To probe tripartite correlations, the R\'enyi-2 tripartite multi-entropy~\cite{Gadde2022,Penington2023,Hu2026} uses four replicas and assigns a distinct permutation to each region,
\begin{equation}
\gamma^{(3)}=\bra{\psi}^{\otimes 4}P^{A}_{\sigma_A}P^{B}_{\sigma_B}P^{C}_{\sigma_C}\ket{\psi}^{\otimes 4}
  \label{eq:gamma3}
\end{equation}
where $P^{X}_{\sigma}$ permutes the four copies of region $X$, with
$\sigma_A=I$, $\sigma_B=(12)(34)$, $\sigma_C=(13)(24)$ [Fig.~\ref{fig:replica}(c)]. 

Because the replica permutations commute with any factorized unitary $U_A\otimes U_B\otimes U_C$, $\gamma^{(3)}$ is invariant under local unitaries on A, B and C, and therefore defines a valid entanglement measure. However, $\gamma^{(3)}$ still contains bipartite entanglement. Consider a triangle state~\cite{Zou2021} (Fig.~\ref{fig:replica}(d)), in which the Hilbert space of each region decomposes into a tensor product, $X=X_LX_R$, and the tripartite state decomposes into entangled pairs,
\begin{equation}
|\psi\rangle=|\phi\rangle_{A_RB_L}\,|\phi\rangle_{B_RC_L}\,|\phi\rangle_{C_RA_L}.
  \label{eq:triangle}
\end{equation}
Substituting Eq.~\eqref{eq:triangle} into Eq.~\eqref{eq:gamma3} factorizes the cube contraction across the three pairs and yields $\gamma^{(3)}=\gamma_A\gamma_B\gamma_C$.
The R\'enyi-2 genuine multi-entropy~\cite{Harper2024,Liu2025,Iizuka2025} defined below divides out this bipartite contribution and isolates intrinsic tripartite entanglement:
\begin{equation}
  \tilde{S}_2^{(3)}\equiv-\tfrac12\ln\frac{\gamma^{(3)}}{\gamma_A\gamma_B\gamma_C}
  =S_2^{(3)}-\tfrac12[S_2(A)+S_2(B)+S_2(C)],
  \label{eq:Stilde}
\end{equation}
with $S_2^{(3)}=-\tfrac12\ln\gamma^{(3)}$ the R\'enyi-2 multi-entropy normalized as in Refs.~\cite{Penington2023,Gadde2024}.
By construction, $\tilde{S}_2^{(3)}$ vanishes for any triangle state. More generally, tensoring $|\psi\rangle$ with any bipartite state shared by two regions multiplies $\gamma^{(3)}$ and $\gamma_A\gamma_B\gamma_C$ by the same factor, leaving $\tilde{S}_2^{(3)}$ invariant. Thus, a nonzero $\tilde{S}_2^{(3)}$ is an unambiguous signature of genuine tripartite entanglement.
It is annoying from the quantum-information perspective that $\tilde{S}_2^{(3)}$ can be either positive or negative~\cite{Yuan2026,Ma2026negative}, but we shall see that both positive and negative $\tilde{S}_2^{(3)}$ reveal universal long-range physics.


\magenta{\it PEPS evaluation|}
To evaluate R\'enyi entropies for a PEPS [Fig.~\ref{fig:network}(a)], we take $n$ copies of $\psi$ and $\psi^*$ and contract their physical legs as in Fig.~\ref{fig:replica}. Inside region $X$, each ket $r$ pairs with bra $\sigma_X(r)$ to form one copy of the double-layer environment $E_X$, reducing the calculation to $3n$ environment copies meeting at the interfaces. We approximate $E_A$ and $E_B$ by rank-$\chi$ L-shaped boundary MPS and $E_C$ by a rank-$\chi$ straight boundary MPS [Fig.~\ref{fig:network}(b)], built with the oblique projector of matrix product belief propagation~\cite{Woolls2026,SM}. 

We first illustrate this boundary contraction for a bipartite purity $\gamma_C$, which involves two copies of each environment ($r=1,2$) with corner indices $\mu_r,\nu_r,\lambda_r = 1,\dots,\chi$ [Fig.~\ref{fig:network}(c)]. Along each interface $XY$, the bMPS arms pair according to the relative permutation $\sigma_X^{-1}\sigma_Y$ [Fig.~\ref{fig:network}(d)]. On the $AB$ interface, where $\sigma_A^{-1}\sigma_B=I$, the contraction is the same as two copies of the norm contraction, each converges to the $\chi\times\chi$ fixed-point matrix $S$. On $CA$ and $BC$, where $\sigma_X^{-1}\sigma_Y=(12)$, swapped copies form a loop per site with four tensors, converging to a four-leg tensor $R$ on the corner bonds. Joining the two $S$ and two $R$ tensors at the corner gives $\gamma_C$.
For $\gamma^{(3)}$, four copies of each environment meet at the junction. Every interface carries two swaps, $(12)(34)$ on $AB$, $(13)(24)$ on $CA$, and $(14)(23)$ on $BC$. Each swap converges to one $R$. The three interfaces thus give six $R$ tensors, whose shared corner bonds form the octahedron in Fig.~\ref{fig:network}(e). 

\magenta{\it Entanglement bound|}%
When the exact boundary contraction has $\chi=1$ at the corner, the environment of each region factorizes into two pieces. 
Since the single-layer tensor in $X$ is a purification of $E_X$, the single-layer tensor must also factorize.
For example, in region $A$, the physical Hilbert space $\mathcal{H}_A$ must contain a subspace $\mathcal{H}_{A_L}\otimes\mathcal{H}_{A_R}$ on which the single-layer contraction of all PEPS tensors in $A$ decomposes into $T_{V_{AB},A_R}\otimes T_{V_{AC},A_L}$, where $V_{AB}$ and $V_{AC}$ are the virtual bonds along interfaces $AB$ and $AC$. The same decomposition holds in regions $B$ and $C$. Thus $\chi=1$ implies that $|\psi\rangle$ is a triangle state with $\tilde{S}_2^{(3)}=0$, and conversely any triangle state admits a PEPS representation with $\chi=1$~\cite{Daizerotripartite}. For $\chi>1$, it is difficult to find a quantitative relation for an arbitrary PEPS, so we consider symmetric PEPS.

For simplicity, we first consider $C_{3v}$ symmetry, where three $120^\circ$ wedges $A$, $B$, and $C$ meet at the junction [Fig.~\ref{fig:network}(f)]. This is natural for PEPS on honeycomb lattice. The group $C_{3v}$ is generated by the $2\pi/3$ rotation $\mathcal R$ about the junction and the reflection $M$ across the bisector of a wedge. A PEPS is $C_{3v}$-symmetric if its tensors obey
\begin{equation}
  A^{\sigma}_{\mathcal R\boldsymbol\alpha}(\mathcal Rx)=A^{\sigma}_{\boldsymbol\alpha}(x),\qquad
  A^{\sigma}_{M\boldsymbol\alpha}(Mx)=\overline{A^{\sigma}_{\boldsymbol\alpha}}(x),
  \label{eq:sym}
\end{equation}
where $\boldsymbol\alpha$ lists the virtual indices of site $x$ and $g\boldsymbol\alpha$ places each of them on the image leg at site $gx$. The rotation leaves the tensors unchanged, and the reflection maps each tensor to its complex conjugate. 
In our definition, both relations hold strictly without gauge transformations; we expect these constraints could be relaxed in the future. 
On a honeycomb lattice, the reflection planes do not cut through sites.
In this case, the $C_{3v}$ symmetry in Eq.~\eqref{eq:sym} implies $E_A=E_B=E_C=E$ and that $E_A$ is positive semidefinite, viewed as a matrix from $V_{AB}\otimes\bar{V}_{AB}$ to $V_{AC}\otimes\bar{V}_{AC}$. This makes each fixed-point tensor $R$ positive. Reflection positivity then bounds $\gamma^{(3)}$ from below and the purities from above by the same Schatten norm of $R$, giving $\gamma^{(3)}\ge\chi^{-4}\|R\|_6^6$ and $\gamma_X\le\chi^{2/3}\|R\|_6^2$~\cite{SM}. Together they yield $\gamma^{(3)}\ge\chi^{-6}\gamma_A\gamma_B\gamma_C$, or $\tilde{S}_2^{(3)}\le 3\ln\chi$.

On the square lattice, we use the $C_{4v}$ setting of Fig.~\ref{fig:network}(a). A $C_{4v}$-symmetric PEPS obeys Eq.~\eqref{eq:sym} with $\mathcal R$ the $\pi/2$ rotation and $M$ the reflection across the diagonal bisecting $A$. For a tensor $A^\sigma_{lurd}$ with legs left, up, right, and down, this reads $A^\sigma_{lurd}(x)=A^\sigma_{urdl}(\mathcal R x)=\overline{A^\sigma_{uldr}}(M x)$. Quadrants $A$ and $B$ share one environment $E$, and the half-plane $C$ consists of two quadrants glued together, so $E_C=E^2$. 
On a square lattice, we further assume the double-layer tensors on the diagonals are positive semidefinite matrices.
This assumption leads to non-negative environments and CTM eigenvalues.
Under this condition, we show that $\tilde{S}^{(3)}_2\le \frac{9}{2}\ln(\chi)$~\cite{SM}. 


\begin{figure}[t]
  \centering
  \includegraphics[width=\columnwidth]{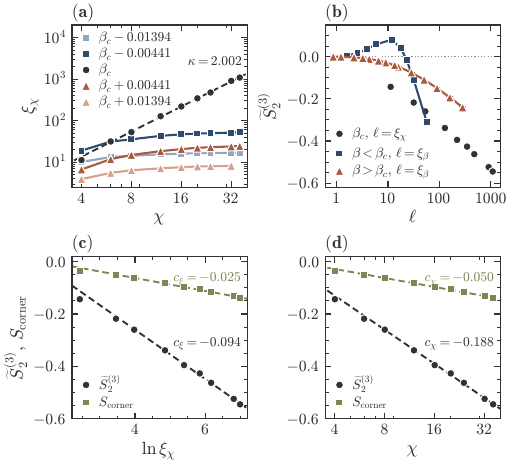}
    \caption{Scaling of the tripartite entanglement in the classical Ising PEPS with $D=2$. We use bMPS with bond dimension $4\le\chi\le36$. Data are shown at the critical point $\beta_c$ and at nearby couplings on both sides of the transition. (a) The correlation length $\xi_\chi$ computed from the environment with boundary dimension $\chi$. At $\beta_c$, the dashed line gives $\xi_\chi\sim\chi^\kappa$ with $\kappa=2.002$. Away from the critical point, $\xi_\chi$ saturates to the physical correlation length $\xi_\beta$. (b) $\tilde{S}_2^{(3)}$ versus the cutoff length $\ell$, with $\ell=\xi_\chi$ at $\beta_c$ and $\ell=\xi_\beta$ away from criticality. 
    (c,d) $\tilde{S}_2^{(3)}$ and $S_{\rm corner}$ at $\beta_c$ versus $\ln\xi_\chi$ (c) and $\chi$ (d), with linear fits shown in dashed lines.
}
\label{fig:rk}
\end{figure}

\begin{figure}[t]
  \centering
  \includegraphics[width=\columnwidth]{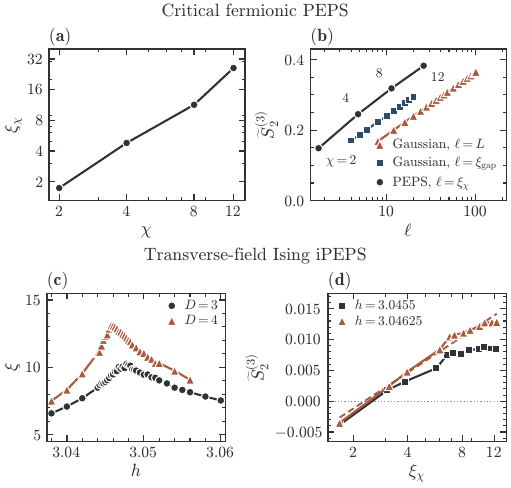}
  \caption{(a),(b) Critical fermionic PEPS of Ref.~\cite{Kraus2010}. (a) Fermion correlation length $\xi_\chi$ versus $\chi$.
  (b) $\tilde{S}_2^{(3)}$ against the cutoff length $\ell$: torus size $L$ for the gapless Gaussian state, $\xi_{\mathrm{gap}}=(2m)^{-1/2}$ for the case with a mass term, and $\xi_\chi$ for the infinite PEPS contracted with boundary truncation.
  (c),(d) Scaling of the tripartite entanglement in variational iPEPS of the transverse-field Ising model. (c) Correlation length $\xi$ versus $h$ for $D=3$ with $\chi_{\mathrm{opt}}=48$ and $D=4$ with $\chi_{\mathrm{opt}}=96$. (d) $\tilde{S}_2^{(3)}$ versus the correlation length $\xi_\chi$ (measured with boundary dimension $2\le\chi\le64$), for $D=4$ states optimized with $\chi_{\rm opt}=96$ at $h=3.04550$ and $3.04625$. The dashed line is a linear fit in $\ln\xi$.
  }
  \label{fig:qbt}
\end{figure}

\magenta{\it Classical Ising PEPS|}%
Now we investigate the consequence of truncating the boundary dimension for a PEPS with power-law correlation functions. We first consider the following state made of the classical Ising model
\begin{equation}
  |\psi(\beta)\rangle=\frac{1}{\sqrt{Z(\beta)}}\sum_{\{\sigma\}}
  e^{\frac{\beta}{2}\sum_{\langle ij\rangle}\sigma_i\sigma_j}\,|\sigma\rangle ,
  \label{eq:rk}
\end{equation}
where $\sigma_i=\pm 1$ labels the Ising spin at site $i$; the probabilities $|\psi(\sigma)|^2$ are proportional to the Boltzmann weights of the classical Ising model~\cite{Fradkin2006,Stephan2010,Zaletel2011}. It can be represented as an exact PEPS with $D=2$~\cite{Verstraete2006}, but the exact boundary contraction has $\chi = \infty$ at the critical point $\beta_c=\tfrac12\ln(1+\sqrt2)$. 
By virtue of quantum-classical correspondence, the bMPS is the ground state of the 1D quantum Ising chain with central charge $c=\tfrac12$.
The boundary dimension therefore follows the 1D finite-entanglement scaling~\cite{Tagliacozzo2008,Pollmann2009}: a finite $\chi$ induces a finite correlation length $\xi_\chi\sim\chi^{\kappa}$, where $\kappa=6/[c(\sqrt{12/c}+1)]\approx2.03$~\cite{Tagliacozzo2008,Pollmann2009}. Our numerics found $\kappa\simeq2.002$ [Fig.~\ref{fig:rk}(a)], close to the theoretical prediction.

Away from $\beta_c$, the physical length $\xi_\beta$ is finite; the boundary contraction converges as we increase $\chi$. In Fig.~\ref{fig:rk}(b), we plot $\tilde{S}_2^{(3)}$ against the cutoff length $\ell$, taking $\ell=\xi_\chi$ at $\beta_c$ and $\ell=\xi_\beta$ away from $\beta_c$. 
Away from $\beta_c$, $\tilde{S}_2^{(3)}$ decreases monotonically on the ordered side, whereas on the disordered side it first increases at small $\xi_\beta$ and then crosses over to a decreasing behavior at larger $\xi_\beta$. At $\beta_c$, the only cutoff is $\xi_\chi$, and the tripartite entanglement follows $\tilde{S}_2^{(3)}\simeq-0.094\ln\xi_\chi$ [Fig.~\ref{fig:rk}(c)]. A finite $\chi$ cuts off the IR divergence of tripartite entanglement in the same way as a finite correlation length. With $\xi_\chi\sim\chi^{\kappa}$, this gives $\tilde{S}_2^{(3)}\simeq-0.19\ln\chi$ [Fig.~\ref{fig:rk}(d)].
We also examine the corner contribution to the R\'enyi-2 entropy of a $\pi/2$ quadrant $A$, defined as $S_2(A)-S_2(C)$, and see a similar logarithmic scaling consistent with a recent work~\cite{VanBastelaere2026}. 

\magenta{\it Critical fermionic PEPS|}%
Next, we consider the critical fermionic PEPS with $D=2$ constructed by Kraus \textit{et al.}~\cite{Kraus2010}, which is the exact ground state of the free-fermion Hamiltonian
\begin{equation}
  H=\frac12\sum_{\bm k}\Psi_{\bm k}^\dagger
  \begin{pmatrix}\varepsilon_{\bm k}&\Delta_{\bm k}\\
  \Delta_{\bm k}^{*}&-\varepsilon_{\bm k}\end{pmatrix}\Psi_{\bm k},
  \qquad \Psi_{\bm k}=\begin{pmatrix}c_{\bm k}\\ c_{-\bm k}^\dagger\end{pmatrix},
  \label{eq:qbt}
\end{equation}
with $\varepsilon_{\bm k}=4\cos k_x\cos k_y$ and
$\Delta_{\bm k}=4(\sin k_x-\sin k_y)$. Its bands
$\pm(\varepsilon_{\bm k}^2+|\Delta_{\bm k}|^2)^{1/2}$ touch quadratically at
$\bm k=\pm(\pi/2,\pi/2)$.
Because the state is Gaussian, we can compute the physical $\tilde{S}_2^{(3)}$ on an $L\times L$ torus exactly~\cite{Peschel2003,Bravyi2005}.
Unlike in the classical Ising PEPS, $\tilde{S}_2^{(3)}$ is positive and grows as $\tilde{S}_2^{(3)}=b\ln L+\text{const}$ with $b=0.078$ [Fig.~\ref{fig:qbt}(b)]. 
We can also open a gap by changing the pairing term $\Delta_{\bm k}\to\Delta_{\bm k}+4im(\sin k_x+\sin k_y)$ and compute $\tilde{S}_2^{(3)}$ in the thermodynamic limit as a function of the finite correlation length $\xi_{\rm gap}=(2m)^{-1/2}$. In this case, $\tilde{S}_2^{(3)}$ grows as $b\ln\xi_{\rm gap}$ with the same coefficient.

Now we discuss the scaling of $\tilde{S}_2^{(3)}$ under boundary truncation of PEPS.
The column transfer matrix of the PEPS is not
Hermitian, so its left and right bMPS $\langle L|$ and $|R\rangle$
differ~\cite{Tang2025}. We determine them using a biorthogonal VUMPS algorithm~\cite{Huang2011,Huang2011b,ZaunerStauber2018,Woolls2026,SM}.
We extract the correlation length $\xi_\chi$ from $\langle c_0c_r\rangle$ computed with the truncated $\langle L|$ and $|R\rangle$. It grows from $\xi_\chi\approx1.7$ at $\chi=2$ to $\xi_\chi\approx26$ at $\chi=12$ [Fig.~\ref{fig:qbt}(a)].
The tripartite entanglement grows as $\tilde{S}_2^{(3)}\simeq b_\xi\ln\xi_\chi+\text{const}$ with $b_\xi\simeq0.08$ for $4\le\chi\le12$ [circles in Fig.~\ref{fig:qbt}(b)], matching the Gaussian coefficient $b=0.078$, and the scaling with boundary dimension is approximately $\tilde{S}_2^{(3)}\simeq0.13\ln\chi+\text{const}$.

\magenta{\it Transverse-field Ising model|}%
Finally, we turn to the transverse-field Ising model, $H=-\sum_{\langle ij\rangle}Z_iZ_j-h\sum_iX_i$. We approximate its ground
state by $C_{4v}$-symmetric iPEPS~\cite{Jordan2008} with $D=3$ and $4$, optimized by automatic
differentiation~\cite{Corboz2016,Vanderstraeten2016,Liao2019} with an environment dimension $\chi_{\rm opt}$, and then evaluate $\tilde{S}_2^{(3)}$ using bMPS of dimension $\chi$. 
At fixed $D$, the correlation length peaks at a pseudo-critical field $h_c^{(D)}\simeq3.0475$ for $D=3$ and $3.0458$ for $D=4$ [Fig.~\ref{fig:qbt}(c)], in good agreement with Ref.~\cite{Rader2018}. From $D=3$ to $D=4$, the peak grows from $\xi\approx10$ to $\xi\approx13$ and shifts toward the critical field $h_c=3.04438$ found by quantum Monte Carlo~\cite{Blote2002}. 
Fig.~\ref{fig:qbt}(d) shows the finite-boundary-dimension scaling for two $D=4$ states near this peak. $\tilde{S}_2^{(3)}$ initially grows approximately as $\tilde{S}_2^{(3)}\simeq0.0084\ln\xi$ before saturating. This saturation is due to the fact that the finite-$D$ variational state is not an exact critical state. We expect the logarithmic scaling of $\tilde{S}_2^{(3)}$ to continue indefinitely with improved optimization of the true critical state.

\magenta{\it Discussion|}%
In this work, we establish a relation between the boundary dimension of PEPS and the tripartite entanglement measured by the R{\'e}nyi-2 genuine multi-entropy $\tilde{S}_2^{(3)}$.
We prove analytic bounds for symmetric PEPS: $\tilde{S}_2^{(3)}\le 3\ln \chi$ ($C_{3v}$ symmetry) and $\tilde{S}_2^{(3)}\le \tfrac92\ln \chi$ ($C_{4v}$ symmetry).
Our goal is to show the existence of a bound; the prefactors are not tight and may be improved in the future.
The difference in the $C_{3v}$ and $C_{4v}$ cases is probably due to the angle-dependence of the genuine multi-entropy~\cite{Casini2007,Hui26Tripartite}.
Our numerical results suggest that the $\ln\chi$ scaling is universal for a large class of critical states, regardless of the symmetry constraint, and the scaling coefficient is far below our analytic bounds.
Physically, boundary truncation of a critical PEPS induces a correlation length $\xi_\chi\sim\chi^\kappa$, and $\tilde{S}_2^{(3)}$ follows a universal critical scaling $b_\xi\ln\xi_\chi$. Combining the two gives the logarithmic scaling, $\tilde{S}_2^{(3)}\simeq b_\chi\ln\chi$ with $b_\chi=\kappa b_\xi$.
We find $b_\chi\simeq-0.19$ for the classical Ising PEPS and $b_\chi\simeq0.13$ for the critical fermionic PEPS.
Both values of $|b_\chi|$ are more than an order of magnitude smaller than the upper bound prefactors.

Our work reveals a new type of constraint on the complexity of PEPS simulation.
For 2+1D conformal field theories, the bipartite entanglement entropy obeys an area law, which only gives a constant lower bound on the bond dimension and the computational complexity. But the $\ln L$ scaling of the tripartite entanglement~\cite{Hui26Tripartite} implies that the cost of boundary contraction is at least a poly(L).
On the other hand, a metal with a Fermi surface has $O(L)$ tripartite entanglement~\cite{Hui26Tripartite}, which requires $\chi\sim\exp(O(L))$, much more severe than the implication of the log violation of the area law~\cite{Wolf2006,Gioev2006}.

{\it Acknowledgments}.---K.W. thanks Jia-Lin Chen for discussions on
biorthogonalization schemes for contracting PEPS and Zhi-Yuan Xie for benchmarks. The PEPS calculations were
performed with TensorKit~\cite{Devos2025} and PEPSKit~\cite{PEPSKit}. 
Z.D. thanks Michael P. Zaletel for discussions on boundary contractions and Roger Mong for discussions on polynomial invariants.
The analytic bound in the $C_{4v}$ case is proved by GPT-6 Astra.
Z.D. is supported by startup funds from the University of Pittsburgh.
This research was supported in part by the University of Pittsburgh Center for Research Computing through the resources provided.

{\it Data availability}.---The data supporting this study will be made openly available upon publication.

\bibliography{ref}

@article{Daizerotripartite,
title = {A tripartite entanglement criterion for two-dimensional tensor network representation},
author = {Dai, Zhehao and Fan, Ruihua and Wu, Yantao and Zaletel, Michael P.},
journal = {to appear}
}

@misc{Hui26Tripartite,
      title={Tripartite entanglement for two-dimensional gapless fermions}, 
      author={Hui Yang and Girgis Falstin and Zhehao Dai},
      year={2026},
      eprint={2612.23129},
      archivePrefix={arXiv},
      primaryClass={cond-mat.str-el},
      url={https://arxiv.org/abs/2612.23129}, 
}

@article{97quantuminfo,
  title = {Computing local invariants of quantum-bit systems},
  author = {Grassl, Markus and R{\"o}tteler, Martin and Beth, Thomas},
  journal = {Phys. Rev. A},
  volume = {58},
  issue = {3},
  pages = {1833--1839},
  numpages = {0},
  year = {1998},
  month = {Sep},
  publisher = {American Physical Society},
  doi = {10.1103/PhysRevA.58.1833},
  url = {https://link.aps.org/doi/10.1103/PhysRevA.58.1833}
}

@article{Gadde2022,
  title = {New multipartite entanglement measure and its holographic dual},
  author = {Gadde, Abhijit and Krishna, Vineeth and Sharma, Trakshu},
  journal = {Phys. Rev. D},
  volume = {106},
  issue = {12},
  pages = {126001},
  numpages = {7},
  year = {2022},
  month = {Dec},
  publisher = {American Physical Society},
  doi = {10.1103/PhysRevD.106.126001},
  url = {https://link.aps.org/doi/10.1103/PhysRevD.106.126001}
}

@article{Penington2023,
  author  = {Penington, Geoff and Walter, Michael and Witteveen, Freek},
  title   = {Fun with replicas: tripartitions in tensor networks and gravity},
  journal={Journal of High Energy Physics},
  year={2023},
  month={May},
  day={02},
  volume={2023},
  number={5},
  pages={8},
  issn={1029-8479},
  doi={10.1007/JHEP05(2023)008},
  url={https://doi.org/10.1007/JHEP05(2023)008}
}

@article{Iizuka2025,
  title = {Genuine multientropy and holography},
  author = {Iizuka, Norihiro and Nishida, Mitsuhiro},
  journal = {Phys. Rev. D},
  volume = {112},
  issue = {2},
  pages = {026011},
  numpages = {19},
  year = {2025},
  month = {Jul},
  publisher = {American Physical Society},
  doi = {10.1103/714c-byxq},
  url = {https://link.aps.org/doi/10.1103/714c-byxq}
}

@article{Iizuka2026,
  title = {Where multipartite entanglement localizes: The junction law for genuine multientropy},
  author = {Iizuka, Norihiro and Miyata, Akihiro},
  journal = {Phys. Rev. D},
  volume = {114},
  issue = {4},
  pages = {045021},
  numpages = {7},
  year = {2026},
  month = {Aug},
  publisher = {American Physical Society},
  doi = {10.1103/jwjk-6tdt},
  url = {https://link.aps.org/doi/10.1103/jwjk-6tdt}
}

@article{Gadde2024,
  author  = {Gadde, Abhijit and Jain, Shraiyance and Krishna, Vineeth and Kulkarni, Harshal and Sharma, Trakshu},
  title={Monotonicity conjecture for multi-party entanglement. Part I},
  journal={Journal of High Energy Physics},
  year={2024},
  month={Feb},
  day={05},
  volume={2024},
  number={2},
  pages={25},
  issn={1029-8479},
  doi={10.1007/JHEP02(2024)025},
  url={https://doi.org/10.1007/JHEP02(2024)025}
}

@article{Casini2007,
  title = {Universal terms for the entanglement entropy in 2+1 dimensions},
  journal = {Nuclear Physics B},
  volume = {764},
  number = {3},
  pages = {183-201},
  year = {2007},
  issn = {0550-3213},
  doi = {https://doi.org/10.1016/j.nuclphysb.2006.12.012},
  url = {https://www.sciencedirect.com/science/article/pii/S0550321306010091},
  author = {H. Casini and M. Huerta}
}

@article{Fradkin2006,
  title = {Entanglement Entropy of 2D Conformal Quantum Critical Points: Hearing the Shape of a Quantum Drum},
  author = {Fradkin, Eduardo and Moore, Joel E.},
  journal = {Phys. Rev. Lett.},
  volume = {97},
  issue = {5},
  pages = {050404},
  numpages = {4},
  year = {2006},
  month = {Aug},
  publisher = {American Physical Society},
  doi = {10.1103/PhysRevLett.97.050404},
  url = {https://link.aps.org/doi/10.1103/PhysRevLett.97.050404}
}

@article{Nishino1996,
  author  = {Nishino, Tomotoshi and Okunishi, Kouichi},
  title   = {Corner transfer matrix renormalization group method},
  journal = {Journal of the Physical Society of Japan},
  volume = {65},
  number = {4},
  pages = {891-894},
  year = {1996},
  doi = {10.1143/JPSJ.65.891},
  URL = {https://doi.org/10.1143/JPSJ.65.891}
}

@article{Orus2009,
  title = {Simulation of two-dimensional quantum systems on an infinite lattice revisited: Corner transfer matrix for tensor contraction},
  author = {Or{\'u}s, Rom{\'a}n and Vidal, Guifr{\'e}},
  journal = {Phys. Rev. B},
  volume = {80},
  issue = {9},
  pages = {094403},
  numpages = {4},
  year = {2009},
  month = {Sep},
  publisher = {American Physical Society},
  doi = {10.1103/PhysRevB.80.094403},
  url = {https://link.aps.org/doi/10.1103/PhysRevB.80.094403}
}

@article{ZaunerStauber2018,
  title = {Variational optimization algorithms for uniform matrix product states},
  author = {Zauner-Stauber, V. and Vanderstraeten, L. and Fishman, M. T. and Verstraete, F. and Haegeman, J.},
  journal = {Phys. Rev. B},
  volume = {97},
  issue = {4},
  pages = {045145},
  numpages = {31},
  year = {2018},
  month = {Jan},
  publisher = {American Physical Society},
  doi = {10.1103/PhysRevB.97.045145},
  url = {https://link.aps.org/doi/10.1103/PhysRevB.97.045145}
}

@article{Fishman2018,
  title = {Faster methods for contracting infinite two-dimensional tensor networks},
  author = {Fishman, M. T. and Vanderstraeten, L. and Zauner-Stauber, V. and Haegeman, J. and Verstraete, F.},
  journal = {Phys. Rev. B},
  volume = {98},
  issue = {23},
  pages = {235148},
  numpages = {17},
  year = {2018},
  month = {Dec},
  publisher = {American Physical Society},
  doi = {10.1103/PhysRevB.98.235148},
  url = {https://link.aps.org/doi/10.1103/PhysRevB.98.235148}
}

@article{Kraus2010,
  title = {Fermionic projected entangled pair states},
  author = {Kraus, Christina V. and Schuch, Norbert and Verstraete, Frank and Cirac, J. Ignacio},
  journal = {Phys. Rev. A},
  volume = {81},
  issue = {5},
  pages = {052338},
  numpages = {6},
  year = {2010},
  month = {May},
  publisher = {American Physical Society},
  doi = {10.1103/PhysRevA.81.052338},
  url = {https://link.aps.org/doi/10.1103/PhysRevA.81.052338}
}

@article{Peschel2003,
doi = {10.1088/0305-4470/36/14/101},
url = {https://doi.org/10.1088/0305-4470/36/14/101},
year = {2003},
month = {mar},
publisher = {},
volume = {36},
number = {14},
pages = {L205},
author = {Ingo Peschel},
title = {Calculation of reduced density matrices from correlation functions},
journal = {Journal of Physics A: Mathematical and General}
}

@article{Bravyi2005,
  author = {Bravyi, Sergey},
  title = {Lagrangian representation for fermionic linear optics},
  year = {2005},
  issue_date = {May 2005},
  publisher = {Rinton Press, Incorporated},
  address = {Paramus, NJ},
  volume = {5},
  number = {3},
  issn = {1533-7146},
  journal = {Quantum Info. Comput.},
  month = may,
  pages = {216–238},
  numpages = {23}
}

@article{Choi1975,
  title = {Completely positive linear maps on complex matrices},
  journal = {Linear Algebra and its Applications},
  volume = {10},
  number = {3},
  pages = {285-290},
  year = {1975},
  issn = {0024-3795},
  doi = {https://doi.org/10.1016/0024-3795(75)90075-0},
  url = {https://www.sciencedirect.com/science/article/pii/0024379575900750},
  author = {Man-Duen Choi},
}

@article{EvansHoeghKrohn1978,
  author = {Evans, David E. and Høegh-Krohn, Raphael},
  title = {Spectral Properties of Positive Maps on C*-Algebras},
  journal = {Journal of the London Mathematical Society},
  volume = {s2-17},
  number = {2},
  pages = {345-355},
  doi = {https://doi.org/10.1112/jlms/s2-17.2.345},
  url = {https://londmathsoc.onlinelibrary.wiley.com/doi/abs/10.1112/jlms/s2-17.2.345},
  year = {1978}
}

@misc{SM,
  note = {See Supplemental Material for the replica conventions, the proofs, the contraction algorithm and its benchmarks, and additional data.}
}

@article{Verstraete2006,
  title = {Criticality, the Area Law, and the Computational Power of Projected Entangled Pair States},
  author = {Verstraete, F. and Wolf, M. M. and Perez-Garcia, D. and Cirac, J. I.},
  journal = {Phys. Rev. Lett.},
  volume = {96},
  issue = {22},
  pages = {220601},
  numpages = {4},
  year = {2006},
  month = {Jun},
  publisher = {American Physical Society},
  doi = {10.1103/PhysRevLett.96.220601},
  url = {https://link.aps.org/doi/10.1103/PhysRevLett.96.220601}
}

@article{Tagliacozzo2008,
  title = {Scaling of entanglement support for matrix product states},
  author = {Tagliacozzo, L. and de Oliveira, Thiago. R. and Iblisdir, S. and Latorre, J. I.},
  journal = {Phys. Rev. B},
  volume = {78},
  issue = {2},
  pages = {024410},
  numpages = {14},
  year = {2008},
  month = {Jul},
  publisher = {American Physical Society},
  doi = {10.1103/PhysRevB.78.024410},
  url = {https://link.aps.org/doi/10.1103/PhysRevB.78.024410}
}

@article{Pollmann2009,
  title = {Theory of Finite-Entanglement Scaling at One-Dimensional Quantum Critical Points},
  author = {Pollmann, Frank and Mukerjee, Subroto and Turner, Ari M. and Moore, Joel E.},
  journal = {Phys. Rev. Lett.},
  volume = {102},
  issue = {25},
  pages = {255701},
  numpages = {4},
  year = {2009},
  month = {Jun},
  publisher = {American Physical Society},
  doi = {10.1103/PhysRevLett.102.255701},
  url = {https://link.aps.org/doi/10.1103/PhysRevLett.102.255701}
}

@article{Blote2002,
  title = {Cluster Monte Carlo simulation of the transverse Ising model},
  author = {Bl{\"o}te, Henk W. J. and Deng, Youjin},
  journal = {Phys. Rev. E},
  volume = {66},
  issue = {6},
  pages = {066110},
  numpages = {8},
  year = {2002},
  month = {Dec},
  publisher = {American Physical Society},
  doi = {10.1103/PhysRevE.66.066110},
  url = {https://link.aps.org/doi/10.1103/PhysRevE.66.066110}
}

@article{Liao2019,
  title = {Differentiable Programming Tensor Networks},
  author = {Liao, Hai-Jun and Liu, Jin-Guo and Wang, Lei and Xiang, Tao},
  journal = {Phys. Rev. X},
  volume = {9},
  issue = {3},
  pages = {031041},
  numpages = {12},
  year = {2019},
  month = {Sep},
  publisher = {American Physical Society},
  doi = {10.1103/PhysRevX.9.031041},
  url = {https://link.aps.org/doi/10.1103/PhysRevX.9.031041}
}

@article{Rader2018,
  title = {Finite Correlation Length Scaling in Lorentz-Invariant Gapless iPEPS Wave Functions},
  author = {Rader, Michael and L{\"a}uchli, Andreas M.},
  journal = {Phys. Rev. X},
  volume = {8},
  issue = {3},
  pages = {031030},
  numpages = {16},
  year = {2018},
  month = {Jul},
  publisher = {American Physical Society},
  doi = {10.1103/PhysRevX.8.031030},
  url = {https://link.aps.org/doi/10.1103/PhysRevX.8.031030}
}

@article{Corboz2018,
  title = {Finite Correlation Length Scaling with Infinite Projected Entangled-Pair States},
  author = {Corboz, Philippe and Czarnik, Piotr and Kapteijns, Geert and Tagliacozzo, Luca},
  journal = {Phys. Rev. X},
  volume = {8},
  issue = {3},
  pages = {031031},
  numpages = {10},
  year = {2018},
  month = {Jul},
  publisher = {American Physical Society},
  doi = {10.1103/PhysRevX.8.031031},
  url = {https://link.aps.org/doi/10.1103/PhysRevX.8.031031}
}

@article{Schuch2007,
  title = {Computational Complexity of Projected Entangled Pair States},
  author = {Schuch, Norbert and Wolf, Michael M. and Verstraete, Frank and Cirac, J. Ignacio},
  journal = {Phys. Rev. Lett.},
  volume = {98},
  issue = {14},
  pages = {140506},
  numpages = {4},
  year = {2007},
  month = {Apr},
  publisher = {American Physical Society},
  doi = {10.1103/PhysRevLett.98.140506},
  url = {https://link.aps.org/doi/10.1103/PhysRevLett.98.140506}
}

@misc{Verstraete2004,
  title={Renormalization algorithms for Quantum-Many Body Systems in two and higher dimensions}, 
  author={F. Verstraete and J. I. Cirac},
  year={2004},
  eprint={cond-mat/0407066},
  archivePrefix={arXiv},
  primaryClass={cond-mat.str-el},
  url={https://arxiv.org/abs/cond-mat/0407066}, 
}

@Article{Dutta2021,
author={Dutta, Souvik
and Faulkner, Thomas},
title={A canonical purification for the entanglement wedge cross-section},
journal={Journal of High Energy Physics},
year={2021},
month={Mar},
day={18},
volume={2021},
number={3},
pages={178},
issn={1029-8479},
doi={10.1007/JHEP03(2021)178},
url={https://doi.org/10.1007/JHEP03(2021)178}
}

@Article{Hayden2021,
author={Hayden, Patrick
and Parrikar, Onkar
and Sorce, Jonathan},
title={The Markov gap for geometric reflected entropy},
journal={Journal of High Energy Physics},
year={2021},
month={Oct},
day={06},
volume={2021},
number={10},
pages={47},
issn={1029-8479},
doi={10.1007/JHEP10(2021)047},
url={https://doi.org/10.1007/JHEP10(2021)047}
}

@article{Zou2021,
  title = {Universal Tripartite Entanglement in One-Dimensional Many-Body Systems},
  author = {Zou, Yijian and Siva, Karthik and Soejima, Tomohiro and Mong, Roger S. K. and Zaletel, Michael P.},
  journal = {Phys. Rev. Lett.},
  volume = {126},
  issue = {12},
  pages = {120501},
  numpages = {6},
  year = {2021},
  month = {Mar},
  publisher = {American Physical Society},
  doi = {10.1103/PhysRevLett.126.120501},
  url = {https://link.aps.org/doi/10.1103/PhysRevLett.126.120501}
}

@misc{Zhou26Markovgap,
  title={Operational meaning of Markov gap in tripartite entanglement of quantum dynamics}, 
  author={Zongsheng Zhou and Riqiang Zhang and Yu-Xiang Zhang},
  year={2026},
  eprint={2607.08615},
  archivePrefix={arXiv},
  primaryClass={quant-ph},
  url={https://arxiv.org/abs/2607.08615}, 
}

@misc{Woolls2026,
  title={Matrix Product Belief Propagation}, 
  author={Gabriel Woolls and Shahin Jahanbani and Adarsh Pashikanti and Matthew T. Fishman and Joseph Tindall and Michael P. Zaletel},
  year={2026},
  eprint={2609.05598},
  archivePrefix={arXiv},
  primaryClass={quant-ph},
  url={https://arxiv.org/abs/2609.05598}, 
}

@misc{Devos2025,
  title={{TensorKit.jl}: A {Julia} package for large-scale tensor computations, with a hint of category theory}, 
  author={Lukas Devos and Jutho Haegeman},
  year={2026},
  archivePrefix={arXiv},
  eprint={2508.10076},
  primaryClass={cs.MS},
  url={https://arxiv.org/abs/2508.10076}, 
}

@misc{PEPSKit,
  title={{PEPSKit.jl}: A Julia package for projected entangled-pair state simulations}, 
  author={Paul Brehmer and Lander Burgelman and Zheng-Yuan Yue and Gleb Fedorovich and Jutho Haegeman and Lukas Devos},
  year={2026},
  eprint={2605.19960},
  archivePrefix={arXiv},
  primaryClass={cond-mat.str-el},
  url={https://arxiv.org/abs/2605.19960}, 
}

@article{Swendsen1987,
  title = {Nonuniversal critical dynamics in Monte Carlo simulations},
  author = {Swendsen, Robert H. and Wang, Jian-Sheng},
  journal = {Phys. Rev. Lett.},
  volume = {58},
  issue = {2},
  pages = {86--88},
  numpages = {0},
  year = {1987},
  month = {Jan},
  publisher = {American Physical Society},
  doi = {10.1103/PhysRevLett.58.86},
  url = {https://link.aps.org/doi/10.1103/PhysRevLett.58.86}
}

@article{Stephan2009,
  title = {Shannon and entanglement entropies of one- and two-dimensional critical wave functions},
  author = {St{\'e}phan, Jean-Marie and Furukawa, Shunsuke and Misguich, Gr{\'e}goire and Pasquier, Vincent},
  journal = {Phys. Rev. B},
  volume = {80},
  issue = {18},
  pages = {184421},
  numpages = {24},
  year = {2009},
  month = {Nov},
  publisher = {American Physical Society},
  doi = {10.1103/PhysRevB.80.184421},
  url = {https://link.aps.org/doi/10.1103/PhysRevB.80.184421}
}

@article{Hastings2010RenyiQMC,
  title = {Measuring Renyi Entanglement Entropy in Quantum Monte Carlo Simulations},
  author = {Hastings, Matthew B. and Gonz{\'a}lez, Iv{\'a}n and Kallin, Ann B. and Melko, Roger G.},
  journal = {Phys. Rev. Lett.},
  volume = {104},
  issue = {15},
  pages = {157201},
  numpages = {4},
  year = {2010},
  month = {Apr},
  publisher = {American Physical Society},
  doi = {10.1103/PhysRevLett.104.157201},
  url = {https://link.aps.org/doi/10.1103/PhysRevLett.104.157201}
}

@article{Humeniuk12QMC,
  title = {Quantum Monte Carlo calculation of entanglement R\'enyi entropies for generic quantum systems},
  author = {Humeniuk, Stephan and Roscilde, Tommaso},
  journal = {Phys. Rev. B},
  volume = {86},
  issue = {23},
  pages = {235116},
  numpages = {8},
  year = {2012},
  month = {Dec},
  publisher = {American Physical Society},
  doi = {10.1103/PhysRevB.86.235116},
  url = {https://link.aps.org/doi/10.1103/PhysRevB.86.235116}
}

@article{Orus2014,
  title = {A practical introduction to tensor networks: Matrix product states and projected entangled pair states},
  journal = {Annals of Physics},
  volume = {349},
  pages = {117-158},
  year = {2014},
  issn = {0003-4916},
  doi = {https://doi.org/10.1016/j.aop.2014.06.013},
  url = {https://www.sciencedirect.com/science/article/pii/S0003491614001596},
  author = {Román Orús}
}

@article{Cirac2021,
  title = {Matrix product states and projected entangled pair states: Concepts, symmetries, theorems},
  author = {Cirac, J. Ignacio and P{\'e}rez-Garc{\'{\i}}a, David and Schuch, Norbert and Verstraete, Frank},
  journal = {Rev. Mod. Phys.},
  volume = {93},
  issue = {4},
  pages = {045003},
  numpages = {65},
  year = {2021},
  month = {Dec},
  publisher = {American Physical Society},
  doi = {10.1103/RevModPhys.93.045003},
  url = {https://link.aps.org/doi/10.1103/RevModPhys.93.045003}
}

@book{Xiang2023,
  author    = {Xiang, Tao},
  title     = {Density Matrix and Tensor Network Renormalization},
  publisher = {Cambridge University Press},
  address   = {Cambridge},
  year      = {2023},
  doi       = {10.1017/9781009398671}
}

@article{Baxter1968,
  author = {Baxter, R. J.},
  title = {Dimers on a Rectangular Lattice},
  journal = {Journal of Mathematical Physics},
  volume = {9},
  number = {4},
  pages = {650-654},
  year = {1968},
  month = {04},
  issn = {0022-2488},
  doi = {10.1063/1.1664623},
  url = {https://doi.org/10.1063/1.1664623},
  eprint = {https://pubs.aip.org/aip/jmp/article-pdf/9/4/650/19064920/650_1_online.pdf},
}

@article{Baxter1978,
  author  = {Baxter, R. J.},
  title   = {Variational approximations for square lattice models in statistical mechanics},
  journal={Journal of Statistical Physics},
  year={1978},
  month={Nov},
  day={01},
  volume={19},
  number={5},
  pages={461-478},
  doi={10.1007/BF01011693},
  url={https://doi.org/10.1007/BF01011693}
}

@article{Zhang2026,
  title = {Accelerating two-dimensional tensor network contractions using QR decompositions},
  author = {Zhang, Yining and Yang, Qi and Corboz, Philippe},
  journal = {Phys. Rev. B},
  volume = {113},
  issue = {20},
  pages = {L201106},
  numpages = {7},
  year = {2026},
  month = {May},
  publisher = {American Physical Society},
  doi = {10.1103/ptls-kr9z},
  url = {https://link.aps.org/doi/10.1103/ptls-kr9z}
}

@article{OrusVidal2008,
  title = {Infinite time-evolving block decimation algorithm beyond unitary evolution},
  author = {Or{\'u}s, R. and Vidal, G.},
  journal = {Phys. Rev. B},
  volume = {78},
  issue = {15},
  pages = {155117},
  numpages = {11},
  year = {2008},
  month = {Oct},
  publisher = {American Physical Society},
  doi = {10.1103/PhysRevB.78.155117},
  url = {https://link.aps.org/doi/10.1103/PhysRevB.78.155117}
}

@article{Cirac2011,
  title = {Entanglement spectrum and boundary theories with projected entangled-pair states},
  author = {Cirac, J. Ignacio and Poilblanc, Didier and Schuch, Norbert and Verstraete, Frank},
  journal = {Phys. Rev. B},
  volume = {83},
  issue = {24},
  pages = {245134},
  numpages = {12},
  year = {2011},
  month = {Jun},
  publisher = {American Physical Society},
  doi = {10.1103/PhysRevB.83.245134},
  url = {https://link.aps.org/doi/10.1103/PhysRevB.83.245134}
}

@article{Vanhecke2022,
  title = {Scaling Hypothesis for Projected Entangled-Pair States},
  author = {Vanhecke, Bram and Hasik, Juraj and Verstraete, Frank and Vanderstraeten, Laurens},
  journal = {Phys. Rev. Lett.},
  volume = {129},
  issue = {20},
  pages = {200601},
  numpages = {5},
  year = {2022},
  month = {Nov},
  publisher = {American Physical Society},
  doi = {10.1103/PhysRevLett.129.200601},
  url = {https://link.aps.org/doi/10.1103/PhysRevLett.129.200601}
}

@article{Harper2024,
  title = {Multi-entropy at low Renyi index in 2d CFTs},
  pages = {125},
  author = {Harper, Jonathan and Takayanagi, Tadashi and Tsuda, Takashi},
  journal = {SciPost Phys.},
  volume = {16},
  year = {2024},
  publisher = {SciPost},
  doi = {10.21468/SciPostPhys.16.5.125},
  url = {https://scipost.org/10.21468/SciPostPhys.16.5.125}
}

@article{Siva2022,
  title = {Universal tripartite entanglement signature of ungappable edge states},
  author = {Siva, Karthik and Zou, Yijian and Soejima, Tomohiro and Mong, Roger S. K. and Zaletel, Michael P.},
  journal = {Phys. Rev. B},
  volume = {106},
  issue = {4},
  pages = {L041107},
  numpages = {5},
  year = {2022},
  month = {Jul},
  publisher = {American Physical Society},
  doi = {10.1103/PhysRevB.106.L041107},
  url = {https://link.aps.org/doi/10.1103/PhysRevB.106.L041107}
}

@article{Liu2025,
  title = {Multiwavefunction overlap and multientropy for topological ground states in ($2+1$) dimensions},
  author = {Liu, Bowei and Zhang, Junjia and Ohyama, Shuhei and Kusuki, Yuya and Ryu, Shinsei},
  journal = {Phys. Rev. B},
  volume = {112},
  issue = {12},
  pages = {125160},
  numpages = {16},
  year = {2025},
  month = {Sep},
  publisher = {American Physical Society},
  doi = {10.1103/tjcf-yryh},
  url = {https://link.aps.org/doi/10.1103/tjcf-yryh}
}

@article{LiuYH2024,
  title = {Multipartite entanglement in two-dimensional chiral topological liquids},
  author = {Liu, Yuhan and Kusuki, Yuya and Kudler-Flam, Jonah and Sohal, Ramanjit and Ryu, Shinsei},
  journal = {Phys. Rev. B},
  volume = {109},
  issue = {8},
  pages = {085108},
  numpages = {20},
  year = {2024},
  month = {Feb},
  publisher = {American Physical Society},
  doi = {10.1103/PhysRevB.109.085108},
  url = {https://link.aps.org/doi/10.1103/PhysRevB.109.085108}
}

@article{Hu2026,
   title={Multi-entropy in random tensor networks},
   volume={2026},
   ISSN={1029-8479},
   url={http://dx.doi.org/10.1007/JHEP08(2026)136},
   DOI={10.1007/jhep08(2026)136},
   number={8},
   pages={136},
   journal={Journal of High Energy Physics},
   publisher={Springer Science and Business Media LLC},
   author={Hu, Miao and Lin, Simon and Nechita, Ion},
   year={2026},
   month=Aug }

@Article{Yuan2026,
author={Yuan, Ma-Ke
and Li, Mingyi
and Zhou, Yang},
title={Multi-entropy from linking in Chern-Simons theory},
journal={Journal of High Energy Physics},
year={2026},
month={Sep},
day={01},
volume={2026},
number={9},
pages={10},
issn={1029-8479},
doi={10.1007/JHEP09(2026)010},
url={https://doi.org/10.1007/JHEP09(2026)010}
}

@misc{Ma2026negative,
      title={Negative Junction Logarithms in Scalar Multipartite Entanglement}, 
      author={Chen-Te Ma},
      year={2026},
      eprint={2611.04220},
      archivePrefix={arXiv},
      primaryClass={hep-th},
      url={https://arxiv.org/abs/2611.04220}, 
}

@article{Eisert2010,
  title = {Colloquium: Area laws for the entanglement entropy},
  author = {Eisert, J. and Cramer, M. and Plenio, M. B.},
  journal = {Rev. Mod. Phys.},
  volume = {82},
  issue = {1},
  pages = {277--306},
  numpages = {0},
  year = {2010},
  month = {Feb},
  publisher = {American Physical Society},
  doi = {10.1103/RevModPhys.82.277},
  url = {https://link.aps.org/doi/10.1103/RevModPhys.82.277}
}

@article{Stephan2010,
  title = {R\'enyi entropy of a line in two-dimensional Ising models},
  author = {St{\'e}phan, J.-M. and Misguich, G. and Pasquier, V.},
  journal = {Phys. Rev. B},
  volume = {82},
  issue = {12},
  pages = {125455},
  numpages = {8},
  year = {2010},
  month = {Sep},
  publisher = {American Physical Society},
  doi = {10.1103/PhysRevB.82.125455},
  url = {https://link.aps.org/doi/10.1103/PhysRevB.82.125455}
}

@article{Zaletel2011,
  title = {Logarithmic Terms in Entanglement Entropies of 2D Quantum Critical Points and Shannon Entropies of Spin Chains},
  author = {Zaletel, Michael P. and Bardarson, Jens H. and Moore, Joel E.},
  journal = {Phys. Rev. Lett.},
  volume = {107},
  issue = {2},
  pages = {020402},
  numpages = {4},
  year = {2011},
  month = {Jul},
  publisher = {American Physical Society},
  doi = {10.1103/PhysRevLett.107.020402},
  url = {https://link.aps.org/doi/10.1103/PhysRevLett.107.020402}
}

@article{Huang2011,
  title = {Biorthonormal transfer-matrix renormalization-group method for non-Hermitian matrices},
  author = {Huang, Yu-Kun},
  journal = {Phys. Rev. E},
  volume = {83},
  issue = {3},
  pages = {036702},
  numpages = {5},
  year = {2011},
  month = {Mar},
  publisher = {American Physical Society},
  doi = {10.1103/PhysRevE.83.036702},
  url = {https://link.aps.org/doi/10.1103/PhysRevE.83.036702}
}

@article{Huang2011b,
  doi = {10.1088/1742-5468/2011/07/P07003},
  url = {https://doi.org/10.1088/1742-5468/2011/07/P07003},
  year = {2011},
  month = {jul},
  publisher = {},
  volume = {2011},
  number = {07},
  pages = {P07003},
  author = {Huang, Yu-Kun},
  title = {Biorthonormal matrix-product-state analysis for the non-Hermitian transfer-matrix
  renormalization group in the thermodynamic limit},
  journal = {Journal of Statistical Mechanics: Theory and Experiment}
}

@article{Tang2025,
  title = {Matrix product state fixed points of non-Hermitian transfer matrices},
  author = {Tang, Wei and Verstraete, Frank and Haegeman, Jutho},
  journal = {Phys. Rev. B},
  volume = {111},
  issue = {3},
  pages = {035107},
  numpages = {13},
  year = {2025},
  month = {Jan},
  publisher = {American Physical Society},
  doi = {10.1103/PhysRevB.111.035107},
  url = {https://link.aps.org/doi/10.1103/PhysRevB.111.035107}
}

@article{Jordan2008,
  title = {Classical Simulation of Infinite-Size Quantum Lattice Systems in Two Spatial Dimensions},
  author = {Jordan, J. and Or{\'u}s, R. and Vidal, G. and Verstraete, F. and Cirac, J. I.},
  journal = {Phys. Rev. Lett.},
  volume = {101},
  issue = {25},
  pages = {250602},
  numpages = {4},
  year = {2008},
  month = {Dec},
  publisher = {American Physical Society},
  doi = {10.1103/PhysRevLett.101.250602},
  url = {https://link.aps.org/doi/10.1103/PhysRevLett.101.250602}
}

@article{Corboz2016,
  title = {Variational optimization with infinite projected entangled-pair states},
  author = {Corboz, Philippe},
  journal = {Phys. Rev. B},
  volume = {94},
  issue = {3},
  pages = {035133},
  numpages = {11},
  year = {2016},
  month = {Jul},
  publisher = {American Physical Society},
  doi = {10.1103/PhysRevB.94.035133},
  url = {https://link.aps.org/doi/10.1103/PhysRevB.94.035133}
}

@article{Vanderstraeten2016,
  title = {Gradient methods for variational optimization of projected entangled-pair states},
  author = {Vanderstraeten, Laurens and Haegeman, Jutho and Corboz, Philippe and Verstraete, Frank},
  journal = {Phys. Rev. B},
  volume = {94},
  issue = {15},
  pages = {155123},
  numpages = {14},
  year = {2016},
  month = {Oct},
  publisher = {American Physical Society},
  doi = {10.1103/PhysRevB.94.155123},
  url = {https://link.aps.org/doi/10.1103/PhysRevB.94.155123}
}

@article{VerstraeteCirac2006,
  title = {Matrix product states represent ground states faithfully},
  author = {Verstraete, F. and Cirac, J. I.},
  journal = {Phys. Rev. B},
  volume = {73},
  issue = {9},
  pages = {094423},
  numpages = {8},
  year = {2006},
  month = {Mar},
  publisher = {American Physical Society},
  doi = {10.1103/PhysRevB.73.094423},
  url = {https://link.aps.org/doi/10.1103/PhysRevB.73.094423}
}

@article{Hastings2007,
  doi = {10.1088/1742-5468/2007/08/P08024},
  url = {https://doi.org/10.1088/1742-5468/2007/08/P08024},
  year = {2007},
  month = {aug},
  publisher = {},
  volume = {2007},
  number = {08},
  pages = {P08024},
  author = {Hastings, M B},
  title = {An area law for one-dimensional quantum systems},
  journal = {Journal of Statistical Mechanics: Theory and Experiment}
}

@article{Wolf2006,
  title = {Violation of the Entropic Area Law for Fermions},
  author = {Wolf, Michael M.},
  journal = {Phys. Rev. Lett.},
  volume = {96},
  issue = {1},
  pages = {010404},
  numpages = {4},
  year = {2006},
  month = {Jan},
  publisher = {American Physical Society},
  doi = {10.1103/PhysRevLett.96.010404},
  url = {https://link.aps.org/doi/10.1103/PhysRevLett.96.010404}
}

@article{Gioev2006,
  title = {Entanglement Entropy of Fermions in Any Dimension and the Widom Conjecture},
  author = {Gioev, Dimitri and Klich, Israel},
  journal = {Phys. Rev. Lett.},
  volume = {96},
  issue = {10},
  pages = {100503},
  numpages = {4},
  year = {2006},
  month = {Mar},
  publisher = {American Physical Society},
  doi = {10.1103/PhysRevLett.96.100503},
  url = {https://link.aps.org/doi/10.1103/PhysRevLett.96.100503}
}

@misc{VanBastelaere2026,
  title={Corner entanglement scaling with projected entangled pair states}, 
  author={Chloé Van Bastelaere and Rui-Zhen Huang and Laurens Vanderstraeten},
  year={2026},
  eprint={2609.20020},
  archivePrefix={arXiv},
  primaryClass={cond-mat.str-el},
  url={https://arxiv.org/abs/2609.20020}, 
}

@article{Terhal2002,
  author = {Terhal, Barbara M. and Horodecki, Michał and Leung, Debbie W. and DiVincenzo, David P.},
  title = {The entanglement of purification},
  journal = {Journal of Mathematical Physics},
  volume = {43},
  number = {9},
  pages = {4286-4298},
  year = {2002},
  month = {09},
  issn = {0022-2488},
  doi = {10.1063/1.1498001},
  url = {https://doi.org/10.1063/1.1498001},
  eprint = {https://pubs.aip.org/aip/jmp/article-pdf/43/9/4286/19183123/4286_1_online.pdf},
}

@article{VidalWerner2002,
  title = {Computable measure of entanglement},
  author = {Vidal, G. and Werner, R. F.},
  journal = {Phys. Rev. A},
  volume = {65},
  issue = {3},
  pages = {032314},
  numpages = {11},
  year = {2002},
  month = {Feb},
  publisher = {American Physical Society},
  doi = {10.1103/PhysRevA.65.032314},
  url = {https://link.aps.org/doi/10.1103/PhysRevA.65.032314}
}

@article{Sabin2008,
  author  = {Sab{\'i}n, Carlos and Garc{\'i}a-Alcaine, Guillermo},
  title   = {A classification of entanglement in three-qubit systems},
  journal={The European Physical Journal D},
  year={2008},
  month={Jul},
  day={01},
  volume={48},
  number={3},
  pages={435-442},
  issn={1434-6079},
  doi={10.1140/epjd/e2008-00112-5},
  url={https://doi.org/10.1140/epjd/e2008-00112-5}
}

@article{Eltschka2012,
  title = {Multipartite-entanglement monotones and polynomial invariants},
  author = {Eltschka, Christopher and Bastin, Thierry and Osterloh, Andreas and Siewert, Jens},
  journal = {Phys. Rev. A},
  volume = {85},
  issue = {2},
  pages = {022301},
  numpages = {4},
  year = {2012},
  month = {Feb},
  publisher = {American Physical Society},
  doi = {10.1103/PhysRevA.85.022301},
  url = {https://link.aps.org/doi/10.1103/PhysRevA.85.022301}
}
\end{document}


\title{Supplemental Material for: Tripartite junction law for the boundary dimension of PEPS}

\maketitle

\setlength{\lineskiplimit}{1.5pt}\setlength{\lineskip}{1.5pt}
\section{Definition}
\label{sec:setting}

\begin{figure}[t]
\centering
\includegraphics[width=0.51\textwidth]{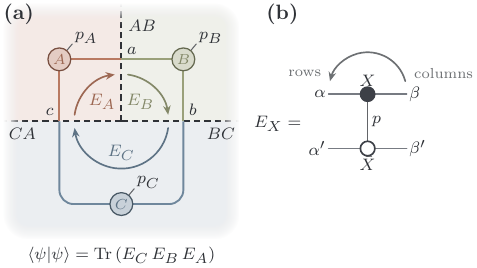}
\caption{Regions and environments. (a)~Three regions $A$, $B$, $C$ meet at the tri-junction
$J$; the dashed lines are their interfaces, and $a$, $b$, $c$ the interface indices of Eq.~\eqref{eq:psi}. The arrows orient the environments: $E_X$ runs from
the interface at the tail of its arrow (its columns) to the interface at the head (its rows), so that the norm is the closed loop
$\langle\psi|\psi\rangle=\Tr(E_CE_BE_A)$. (b)~The environment $E_X$, the
double layer of $X$ (ket, filled) and $\bar X$ (bra, open),
Eq.~\eqref{eq:env}, read from its column legs to its row legs.}
\label{fig:setting}
\end{figure}

We first define the tripartite entanglement $\tilde{S}_2^{(3)}$ and write it for a
PEPS. These definitions are shared by the following sections:
Sec.~\ref{sec:contract} evaluates $\tilde{S}_2^{(3)}$ for a PEPS,
Sec.~\ref{sec:proofs} proves the bounds of the main text, 
Sec.~\ref{sec:mc} evaluates $\tilde{S}_2^{(3)}$ for the classical Ising state on finite lattices by Monte Carlo, and Sec.~\ref{sec:tfim} describes the transverse-field Ising iPEPS.

Consider a pure state $|\psi\rangle$ whose sites are divided into three regions $A$, $B$, and $C$.
The purity of region $X$, $\gamma_X=e^{-S_2(X)}$, contracts two
replicas of $|\psi\rangle$ and $\langle\psi|$ with the physical indices of $X$ swapped. The R\'enyi-2
tripartite multi-entropy~\cite{Gadde2022,Penington2023} uses four replicas,
\begin{equation}
\gamma^{(3)}=\frac{\langle\psi|^{\otimes4}\,P^A_{\sigma_A}P^B_{\sigma_B}P^C_{\sigma_C}|\psi\rangle^{\otimes4}}{\langle\psi|\psi\rangle^4},
\qquad
\sigma_A=I,\quad\sigma_B=(12)(34),\quad\sigma_C=(13)(24),
\label{eq:gamma3}
\end{equation}
where $P^X_\sigma$ permutes the four copies of region $X$ [the cube of
main-text Fig.~\FigReplica(c)]. We study the R\'enyi-2 genuine multi-entropy~\cite{Harper2024,Liu2025,Iizuka2025}
\begin{equation}
\tilde{S}_2^{(3)}=-\tfrac12\ln\frac{\gamma^{(3)}}{\gamma_A\gamma_B\gamma_C}
=S_2^{(3)}-\tfrac12\big[S_2(A)+S_2(B)+S_2(C)\big],\qquad S_2^{(3)}=-\tfrac12\ln\gamma^{(3)} .
\label{eq:Sdef}
\end{equation}

All three quantities are ratios of unnormalized replica contractions.
Let $Z(\sigma_A,\sigma_B,\sigma_C)=\langle\psi|^{\otimes n}P^A_{\sigma_A}P^B_{\sigma_B}P^C_{\sigma_C}|\psi\rangle^{\otimes n}$ denote the contraction of $n$ copies of $|\psi\rangle$ and $\langle\psi|$, where the physical indices of region $X$ in ket $r$ are contracted with those in bra $\sigma_X(r)$ for every replica $r$ and region $X$. The norm is $Z_1\equiv\langle\psi|\psi\rangle$, with $n=1$. 
The bipartite contraction $Z_2^X$ uses $n=2$ with
$\sigma_X=(12)$ and the other two permutations equal to the identity, and $Z_4$ uses $n=4$
with the permutations of Eq.~\eqref{eq:gamma3}. Then
\begin{equation}
\gamma_X=\frac{Z_2^X}{Z_1^2},\qquad
\gamma^{(3)}=\frac{Z_4}{Z_1^4},\qquad
e^{-2\tilde{S}_2^{(3)}}=\frac{\gamma^{(3)}}{\gamma_A\gamma_B\gamma_C}
=\frac{Z_4\,Z_1^2}{Z_2^AZ_2^BZ_2^C}.
\label{eq:gammas}
\end{equation}
Complex conjugation exchanges kets and bras, which replaces each $\sigma_X$ by
$\sigma_X^{-1}$. These permutations are involutions, so $\gamma^{(3)}$ is real.

On a PEPS, each replica contraction $Z(\sigma_A,\sigma_B,\sigma_C)$ simplifies because the permutations act region by region. The
three regions meet at one tri-junction along the interfaces  $AB$, $BC$ and $CA$ [Fig.~\ref{fig:setting}(a)]. Contracting all virtual bonds inside region $X$ leaves a single region tensor $X_{p;\alpha\beta}$. Here $p$ collects all physical indices in $X$, and $\alpha$, $\beta$
collect the virtual bonds crossing its two interfaces; for an interface of $L$ bonds,
each collective virtual index has dimension $D^L$. The state $|\psi\rangle$ is the contraction of
the three region tensors across the three interfaces,
\begin{equation}
|\psi\rangle=\sum A_{p_A;ac}\,B_{p_B;ba}\,C_{p_C;cb}\,|p_Ap_Bp_C\rangle ,
\label{eq:psi}
\end{equation}
with $a$, $b$, $c$ denoting the virtual indices along $AB$, $BC$,  and $CA$.

In $Z(\sigma_A,\sigma_B,\sigma_C)$, the physical indices of region $X$ are
contracted between a ket copy and a bra copy of the same region tensor, 
leaving the double-layer environment of $X$ [Fig.~\ref{fig:setting}(b)],
\begin{equation}
(E_X)_{\alpha\alpha';\beta\beta'}\;=\;\tnEnv{X}\;=\;
\sum_pX_{p;\alpha\beta}\,\cj{X_{p;\alpha'\beta'}} ,
\label{eq:env}
\end{equation}
with unprimed (primed) indices in the ket (bra) layer. The environment $E_X$ keeps only the
virtual indices on the two interfaces of $X$.
We view $E_X$ as a matrix from its column legs
$(\beta\beta')$ to its row legs $(\alpha\alpha')$, oriented along the arrows of
Fig.~\ref{fig:setting}(a). The rows of $E_A$, $E_B$, and $E_C$ lie on $AB$, $BC$, and
$CA$, and their columns lie on $CA$, $AB$, and $BC$, so the norm is a trace of three
environments, $Z_1=\Tr(E_CE_BE_A)$.

Region $X$ thus contributes $n$ copies of $E_X$ to $Z(\sigma_A,\sigma_B,\sigma_C)$, with copy $r$ pairing ket $r$ and bra $\sigma_X(r)$. Copies from adjacent regions are coupled only through the interface
indices on the interfaces: the ket indices of replica $r$ connect to ket $r$, and the bra indices of replica $s$ connect to bra $s$. With $a_r$ ($a'_r$) denoting the ket (bra) index of replica $r$ on $AB$, and
$b_r,b'_r$ and $c_r,c'_r$ those on $BC$ and $CA$,
Eqs.~\eqref{eq:psi} and~\eqref{eq:env} give
\begin{equation}
Z(\sigma_A,\sigma_B,\sigma_C)=\sum\prod_{r=1}^{n}
(E_A)_{a_ra'_{\sigma_A(r)};\,c_rc'_{\sigma_A(r)}}\;
(E_B)_{b_rb'_{\sigma_B(r)};\,a_ra'_{\sigma_B(r)}}\;
(E_C)_{c_rc'_{\sigma_C(r)};\,b_rb'_{\sigma_C(r)}} ,
\label{eq:Z}
\end{equation}
summed over all interface indices. Thus $Z_2^X$ contains six environments and $Z_4$ twelve. Each $E_X$ appears six times in both $Z_4Z_1^2$ and $Z_2^AZ_2^BZ_2^C$, so $e^{-2\tilde{S}_2^{(3)}}$ is invariant under $E_X\to c_XE_X$.

As a map between its two interfaces, $E_X$ is a $D^{2L}\times D^{2L}$ matrix of rank up to $D^{2L}$, so Eq.~\eqref{eq:Z} cannot be evaluated directly for large $L$. Section~\ref{sec:contract} approximates each environment by a boundary MPS (bMPS) that passes through a single corner bond of dimension $\chi$, and
Sec.~\ref{sec:proofs} bounds $\tilde{S}_2^{(3)}$ for such rank-$\chi$ environments.

\section{PEPS evaluation of \texorpdfstring{$\tilde{S}_2^{(3)}$}{S-tilde}}
\label{sec:contract}
In this section, we introduce the details of computing the environments $E_X$ and tripartite entanglement $\tilde{S}_2^{(3)}$ for an infinite PEPS on the square lattice. We use the geometry of the main text: $C$ is the lower half-plane and $A$, $B$ are the upper-left and upper-right quadrants, which meet at a single junction $J$. The computation has four steps.

\begin{figure*}[t]
\centering
\includegraphics[width=\textwidth]{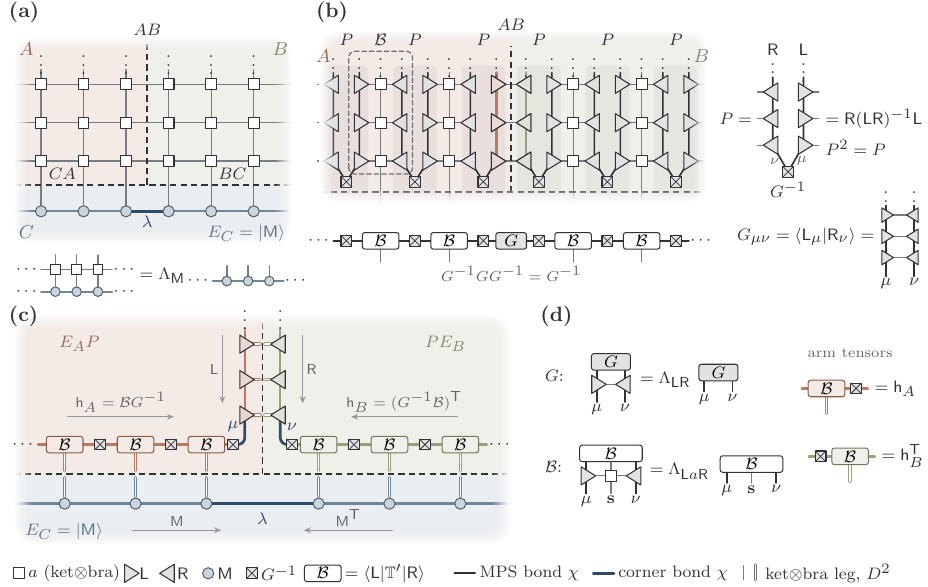}
\caption{From boundary MPS to L-shaped MPS. (a)~The lower half-plane $C$ contracts into its boundary MPS $|\Mb\rangle$ (circles), the dominant eigenvector of the row transfer matrix $\mathbb T$ built from double-layer tensors $a$ (squares) [Eq.~\eqref{eq:bmps}]. The left and right half-planes contract in the same way into $\langle\Lb|$ and $|\Rb\rangle$. The upper half-plane is shared by $A$ and $B$. 
(b)~Right: the oblique projector $P=\Rb(\Lb\Rb)^{-1}\Lb$ on the upper half of a vertical cut [Eq.~\eqref{eq:proj}], formed by the upper half-chains of $\Rb$ and $\Lb$ joined through $G^{-1}$ (crossed square), where $G=\langle\Lb|\Rb\rangle$. Inserting $P$ on every vertical cut groups each column into $\Bc$ (dashed box) and reduces the upper half-plane to the MPS $\cdots\Bc G^{-1}\Bc G^{-1}\cdots$ [Eq.~\eqref{eq:half}]. Inserting $P^2=P$ on the cut $AB$ splits the cut between $A$ and $B$.
(c)~Opening the cut $AB$ yields the
L-shaped MPS for $E_A$ and $E_B$ and the straight boundary MPS $E_C=|\Mb\rangle$ [Eq.~\eqref{eq:LMPS}], each passing through a single corner bond of dimension $\chi$ ($\mu$, $\nu$, and $\lambda$, shown in red). Arrows indicate the direction from the far ends toward $J$ along which the seam transfer matrices of Fig.~\ref{fig:seam} are contracted. (d)~Fixed-point equations for $G$ and $\Bc$ [Eq.~\eqref{eq:fp}] and definitions of the horizontal arm tensors $\hA=\Bc G^{-1}$ and $\hB^{\mathsf T}=G^{-1}\Bc$.}
\label{fig:lmps}
\end{figure*}

\begin{itemize}\setlength{\itemsep}{2pt}\setlength{\parskip}{0pt}
\item[(i)] Approximate half-plane environments using boundary MPS
of bond dimension $\chi$ (Sec.~\ref{sec:bmps}). 
\item[(ii)] Construct an oblique projector $P=\Rb(\Lb\Rb)^{-1}\Lb$ from the left and right boundary MPS, following matrix product belief propagation (MP-BP)~\cite{Woolls2026}. Insert $P$ on the upper half of every vertical cut between adjacent columns, and contract each semi-infinite column with the boundary-MPS half-chains on either side. This gives L-shaped MPS for $A, B$ quadrants [Fig.~\ref{fig:lmps}; Secs.~\ref{sec:lmps} and~\ref{sec:fp}].

\item[(iii)] For a two-cycle on an interface $XY$, two copies of $E_X$ and two copies of $E_Y$ contribute four arms along the seam. Their contraction is equivalent to repeatedly applying a transfer matrix to a four-index tensor, with one index for each arm. The semi-infinite seam is then described by the fixed point $R^{XY}$ of this transfer matrix. Similarly, a one-cycle involves two arms and gives a fixed-point matrix $S^{XY}$ [Fig.~\ref{fig:seam}(a--c); Sec.~\ref{sec:seams}]. 
 
\item[(iv)] Contract the seam tensors at the junction: six $R^{XY}$ tensors form the octahedron for $Z_4$, three $S^{XY}$ tensors form the triangle for $Z_1$, and two $R$ and two $S$ tensors give each $Z_2^X$. 
\end{itemize}

\subsection{Boundary MPS}
\label{sec:bmps}
For a PEPS with local tensor $A^\sigma_{nwse}$, contracting the
physical index between the ket and bra layers gives the
double-layer tensor
\begin{equation}
a_{\mathbf n\mathbf w\mathbf s\mathbf e}
\;=\;\tnDL\;=\;
\sum_{\sigma}A^\sigma_{nwse}\,
\cj{A^\sigma_{n'w's'e'}},
\qquad
\mathbf n=(n,n'),\quad
\mathbf w=(w,w'),\quad
\mathbf s=(s,s'),\quad
\mathbf e=(e,e').
\label{eq:dl}
\end{equation}
Here $\sigma$ has dimension $d$, and each virtual index has dimension $D$. 
We keep track of the ket and bra indices separately for the replica contractions. The norm $\langle\psi|\psi\rangle$ is obtained by contracting an infinite square lattice of these double-layer tensors.
Expectation values require the same contraction, with the appropriate operator inserted in the physical layer.
We approximate the half-plane environments by uniform boundary
MPS of bond dimension $\chi$. Each boundary MPS approximates
a dominant eigenvector of the transfer matrix that adds one
row or column to the corresponding half-plane.

For a network without spatial symmetries, the boundary MPS
in different directions must be determined separately.
Our construction uses three: $|\Mb\rangle$ for the lower
half-plane, and $\langle\Lb|$ and $|\Rb\rangle$ for the left
and right half-planes [Fig.~\ref{fig:lmps}(a)].
Their fixed-point equations are
\begin{equation}
\mathbb T|\Mb\rangle=\Lambda_{\Mb}|\Mb\rangle,\qquad
\langle\Lb|\mathbb T'=\Lambda'\langle\Lb|,\qquad
\mathbb T'|\Rb\rangle=\Lambda'|\Rb\rangle,
\label{eq:bmps}
\end{equation}
where $\mathbb T$ and $\mathbb T'$ are the row and column
transfer matrices, respectively. These equations are solved
approximately within the MPS ansatz at finite $\chi$.
In particular, when $\mathbb T'$ is non-Hermitian, its left
and right boundary MPS must be computed independently.
We use VUMPS~\cite{ZaunerStauber2018,Fishman2018} to obtain the boundary MPS. For a non-Hermitian $\mathbb T'$ we use its biorthogonal form (Sec.~\ref{sec:bivumps}).

The lower boundary MPS directly approximates $E_C$.
In Sec.~\ref{sec:lmps}, we use
$\langle\Lb|$ and $|\Rb\rangle$ to construct separate
L-shaped environments for the two quadrants.

\subsection{Biorthogonal VUMPS}
\label{sec:bivumps}
When $\mathbb T'$ is non-Hermitian, $\langle\Lb|$ and $|\Rb\rangle$ are distinct MPS that we determine jointly~\cite{Huang2011,Huang2011b,Tang2025}. We require the generalized Rayleigh quotient
\begin{equation}
\Lambda'(\Lb,\Rb)=\frac{\langle\Lb|\mathbb T'|\Rb\rangle}{\langle\Lb|\Rb\rangle}
\label{eq:birq}
\end{equation}
to be stationary with respect to both MPS. For exact eigenvectors, $\Lambda'$ equals the eigenvalue in Eq.~\eqref{eq:bmps}. At finite $\chi$, this stationarity condition defines the boundary MPS, though it does not provide a variational bound because $\mathbb T'$ is non-Hermitian.

\textbf{Mixed form.} Both MPS run along a column, with $\Lb^{\mathbf p}$ parameterizing the bra tensors directly so that contractions use bilinear pairing without extra complex conjugation. We read $\Lb^{\mathbf p}$ and $\Rb^{\mathbf p}$ as $\chi\times\chi$ matrices from top to bottom, where $\mathbf p$ is the double leg attached to the column. Using the bond gauge freedom, we bring each MPS into its own mixed canonical form with the center on the same site, where $\Rb_\uparrow$ and $\Rb_\downarrow$ are isometric toward the center,
\begin{equation}
|\Rb\rangle=\cdots\Rb_\uparrow\Rb_\uparrow\Rb_{\rm c}\Rb_\downarrow\Rb_\downarrow\cdots
\;=\;\tnMixR\;,
\qquad
\Rb_{\rm c}^{\mathbf p}=\Rb_\uparrow^{\mathbf p}C_\Rb=C_\Rb\Rb_\downarrow^{\mathbf p}:
\quad\tnRc\;=\;\tnRuC\;=\;\tnCRd\;,
\label{eq:mixed}
\end{equation}
and likewise for $\langle\Lb|$ with $\Lb_\uparrow$, $\Lb_{\rm c}$, $\Lb_\downarrow$, and the center matrix $C_\Lb$. Dark symbols denote the center tensors and center matrices.

\textbf{Environments.} The half-chains above and below the center contract into the dominant fixed points of the two-layer and three-layer transfer maps,
\begin{equation}
\begin{aligned}
\Lambda_{\Lb\Rb}\,G_\uparrow&=\sum_{\mathbf p}(\Lb_\uparrow^{\mathbf p})^{\mathsf T}G_\uparrow\Rb_\uparrow^{\mathbf p}:
&\tnGufp\;&=\;\Lambda_{\Lb\Rb}\;\tnGubox\;,\\[4pt]
\Lambda_{\Lb\Rb}\,G_\downarrow&=\sum_{\mathbf p}\Lb_\downarrow^{\mathbf p}G_\downarrow(\Rb_\downarrow^{\mathbf p})^{\mathsf T}:
&\tnGdfp\;&=\;\Lambda_{\Lb\Rb}\;\tnGdbox\;,\\[4pt]
\Lambda_{\Lb a\Rb}\,\Bc_\uparrow^{\mathbf s}&=\sum_{\mathbf n\mathbf w\mathbf e}a_{\mathbf n\mathbf w\mathbf s\mathbf e}\,(\Lb_\uparrow^{\mathbf w})^{\mathsf T}\Bc_\uparrow^{\mathbf n}\Rb_\uparrow^{\mathbf e}:
&\tnBufp\;&=\;\Lambda_{\Lb a\Rb}\;\tnBubox\;,\\[4pt]
\Lambda_{\Lb a\Rb}\,\Bc_\downarrow^{\mathbf n}&=\sum_{\mathbf w\mathbf s\mathbf e}a_{\mathbf n\mathbf w\mathbf s\mathbf e}\,\Lb_\downarrow^{\mathbf w}\Bc_\downarrow^{\mathbf s}(\Rb_\downarrow^{\mathbf e})^{\mathsf T}:
&\tnBdfp\;&=\;\Lambda_{\Lb a\Rb}\;\tnBdbox\;.
\end{aligned}
\label{eq:envs}
\end{equation}
Here $G_\uparrow$ and $\Bc_\uparrow$ coincide with the overlap matrix $G$ and the column tensor $\Bc$ of Sec.~\ref{sec:lmps}, written in the gauge of $\Lb_\uparrow$ and $\Rb_\uparrow$.

\textbf{Center equations.} We pair two center tensors by $\langle X,Y\rangle=\sum_{\mathbf p}\Tr[(X^{\mathbf p})^{\mathsf T}Y^{\mathbf p}]$. Cutting the network at the center site gives $\langle\Lb|\Rb\rangle\propto\langle\Lb_{\rm c},N(\Rb_{\rm c})\rangle$ and $\langle\Lb|\mathbb T'|\Rb\rangle\propto\langle\Lb_{\rm c},H(\Rb_{\rm c})\rangle$ with the linear maps
\begin{equation}
N(X)^{\mathbf p}=G_\uparrow X^{\mathbf p}G_\downarrow^{\mathsf T},
\qquad
H(X)^{\mathbf w}=\sum_{\mathbf n\mathbf s\mathbf e}a_{\mathbf n\mathbf w\mathbf s\mathbf e}\,\Bc_\uparrow^{\mathbf n}X^{\mathbf e}(\Bc_\downarrow^{\mathbf s})^{\mathsf T}.
\label{eq:HN}
\end{equation}
Cutting at a bond gives the corresponding maps $N_0(Y)=G_\uparrow YG_\downarrow^{\mathsf T}$ and $H_0(Y)=\sum_{\mathbf n}\Bc_\uparrow^{\mathbf n}Y(\Bc_\downarrow^{\mathbf n})^{\mathsf T}$ on center matrices. Stationarity of Eq.~\eqref{eq:birq} with respect to the center tensors and center matrices yields the generalized eigenvalue problems
\begin{equation}
\begin{aligned}
H(\Rb_{\rm c})&=z\,N(\Rb_{\rm c}):&\tnCen{R}{H}\;&=\;z\;\tnCen{R}{N}\;,&\qquad
H^{\mathsf T}(\Lb_{\rm c})&=z\,N^{\mathsf T}(\Lb_{\rm c}):&\tnCen{L}{H}\;&=\;z\;\tnCen{L}{N}\;,\\[6pt]
H_0(C_\Rb)&=z_0\,N_0(C_\Rb):&\tnCen{R}{Hz}\;&=\;z_0\;\tnCen{R}{Nz}\;,&\qquad
H_0^{\mathsf T}(C_\Lb)&=z_0\,N_0^{\mathsf T}(C_\Lb):&\tnCen{L}{Hz}\;&=\;z_0\;\tnCen{L}{Nz}\;,
\end{aligned}
\label{eq:center}
\end{equation}
where $^{\mathsf T}$ denotes the transpose with respect to the bilinear pairing. In these diagrams, the open legs indicate the output of each map. We select the eigenvalue of largest modulus. Because the environments depend on the updated tensors, Eqs.~\eqref{eq:mixed}--\eqref{eq:center} form a self-consistent problem. At the fixed point, $z/z_0=\Lambda_{\Lb a\Rb}/\Lambda_{\Lb\Rb}$ gives the factor that one site of the column contributes to $\Lambda'$.

\textbf{Biorthogonal gauge.} For a Hermitian $\mathbb T'$, we have $\langle\Lb|=|\Rb\rangle^\dagger$, and the canonical form reduces $N$ to the identity. Here each MPS is canonical only with respect to itself, so $G_\uparrow$ and $G_\downarrow$ differ from the identity. In the biorthogonal gauge, the two MPS are canonical with respect to each other,
\begin{equation}
\sum_{\mathbf p}(\Lb_\uparrow^{\mathbf p})^{\mathsf T}\Rb_\uparrow^{\mathbf p}=1:
\quad\tnBiU\;=\;\tnCapU\;,
\qquad
\sum_{\mathbf p}\Lb_\downarrow^{\mathbf p}(\Rb_\downarrow^{\mathbf p})^{\mathsf T}=1:
\quad\tnBiD\;=\;\tnCapD\;,
\label{eq:biorth}
\end{equation}
which sets $G_\uparrow=G_\downarrow=1$. Then $N$ and $N_0$ become the identity, and Eq.~\eqref{eq:center} reduces to ordinary eigenvalue problems for $H$ and $H_0$.

In practice, we avoid transforming the entire semi-infinite chains. A gauge transformation along the chains modifies the environments only on their open legs, $G_\uparrow\to g_\Lb^{\mathsf T}G_\uparrow g_\Rb$, because the gauge matrices on all interior bonds cancel in pairs. We therefore keep each MPS in its own canonical form and apply local gauge matrices only on the upper and lower bonds of the center site. For the upper bond, the singular value decomposition $G_\uparrow=U\Sigma V^\dagger$ gives $g_\Rb=V\Sigma^{-1/2}$ and $g_\Lb=\cj U\Sigma^{-1/2}$, which transforms $G_\uparrow$ to the identity, and we apply the analogous transformation to $G_\downarrow$ on the lower bond. This produces the same ordinary eigenvalue problems as the full biorthogonal gauge and requires only that $G_\uparrow$ and $G_\downarrow$ be invertible, which the projector $P$ already assumes for $G$. After solving for the center tensors and center matrices in this locally biorthogonal basis, we transform them back to the original canonical gauge and update $\Rb_\uparrow$ and $\Rb_\downarrow$ from $\Rb_{\rm c}$ and $C_\Rb$ via QR decompositions as in VUMPS~\cite{ZaunerStauber2018}, which avoids inverting $C_\Rb$, and likewise for $\Lb$.

\subsection{The oblique projector and the L-shaped MPS}
\label{sec:lmps}
To evaluate contractions between the different regions, we approximate $E_A$ and $E_B$ by L-shaped MPS (LMPS). Each LMPS has two arms along the boundaries of its quadrant, joined by a bond of dimension $\chi$. 

We construct these LMPS using the projector approach of matrix product belief propagation (MP-BP)~\cite{Woolls2026}. For a network divided into two parts
$Z=\mathcal N_{\rm l}\mathcal N_{\rm r}$, inserting the
projector $|\Rb\rangle\langle\Lb|/\langle\Lb|\Rb\rangle$
gives the factorized estimate
\begin{equation}
Z \approx
\frac{(\mathcal N_{\rm l}|\Rb\rangle)
      (\langle\Lb|\mathcal N_{\rm r})}
     {\langle\Lb|\Rb\rangle}.
\end{equation}

This construction underlies the Bethe estimate in MP-BP:
the boundary MPS close the neighboring parts, and their
overlap removes the contribution counted twice.

Here we apply the same construction to the upper half of
each vertical cut between adjacent columns.
The upper half-chains $\langle\Lb_\mu|$ and $|\Rb_\nu\rangle$
retain open bonds $\mu,\nu=1,\ldots,\chi$ at their lower ends,
so their overlap is a matrix
$G_{\mu\nu}=\langle\Lb_\mu|\Rb_\nu\rangle$.
The corresponding projector is
\begin{equation}
P=\sum_{\mu,\nu=1}^{\chi}
|\Rb_\nu\rangle\,(G^{-1})_{\nu\mu}\,\langle\Lb_\mu|
\;=\;\tnP[\nu][\mu]
\;\equiv\;\Rb(\Lb\Rb)^{-1}\Lb,
\qquad
G_{\mu\nu}=\tnGlad\;.
\label{eq:proj}
\end{equation}

Assuming $G$ is invertible, $P$ has rank $\chi$ and satisfies $P^2=P$. It preserves both boundary half-chains, $\langle\Lb_\mu|P=\langle\Lb_\mu|$ and $P|\Rb_\nu\rangle=|\Rb_\nu\rangle$, and is independent of their gauge and normalization.

We insert $P$ on every vertical cut in the upper half-plane
[Fig.~\ref{fig:lmps}(b)]. Each semi-infinite column is then
contracted with a half-chain of $\Lb$ on its left and a
half-chain of $\Rb$ on its right, leaving its bottom
double leg $\mathbf p$ open. This gives the tensor
\begin{equation}
\Bc^{\mathbf p}_{\mu\nu}
\;=\;\tnBlad\;=\;
\langle\Lb_\mu|\,\mathbb T'_{\mathbf p}\,|\Rb_\nu\rangle,
\label{eq:Bc}
\end{equation}
with dimensions $\chi\times D^2\times\chi$, where $\mathbb T'_{\mathbf p}$ is the semi-infinite column
with its bottom leg fixed to $\mathbf p$. 
Between neighboring columns each $P$ leaves its $G^{-1}$, so the upper half-plane becomes an MPS of bond dimension $\chi$,
\begin{equation}
(\text{upper half-plane})\;\approx\;
\cdots\Bc^{\mathbf p_{-1}}G^{-1}\Bc^{\mathbf p_0}G^{-1}\Bc^{\mathbf p_1}G^{-1}\cdots
\;=\;\tnHalf\;,
\label{eq:half}
\end{equation} 
the closed form of the upper boundary MPS in terms of $\Lb$ and $\Rb$~\cite[Eq.~(57)]{Woolls2026}.

To keep the interface $AB$ open, we write the projector on this cut as $P=P^2$ and assign one factor to each quadrant [Fig.~\ref{fig:lmps}(c)]. After contracting the columns within each quadrant, the three environments are approximated by
\begin{equation}
\begin{aligned}
E_A\;&\approx\;
\sum_{\mu}
\big[\cdots\Bc G^{-1}\Bc G^{-1}\big]_\mu\,
\langle\Lb_\mu|
\;=\;\tnLA\;,\\[3pt]
E_B\;&\approx\;
\sum_{\nu}
|\Rb_\nu\rangle\,
\big[G^{-1}\Bc G^{-1}\Bc\cdots\big]_\nu
\;=\;\tnLB\;,\\[3pt]
E_C\;&\approx\;|\Mb\rangle
\;=\;\tnLC\;.
\end{aligned}
\label{eq:LMPS}
\end{equation}
The environment of $A$ is an L-shaped MPS: its vertical arm
is the upper half-chain of $\Lb$, and its horizontal arm
consists of the tensors $\Bc^{\mathbf p}G^{-1}$.
For $B$, the vertical arm is the upper half-chain of $\Rb$,
and the horizontal arm consists of $G^{-1}\Bc^{\mathbf p}$.
Reading both horizontal arms from their far ends toward
the junction, we define
\begin{equation}
\hA^{\mathbf p}=\Bc^{\mathbf p}G^{-1},
\qquad
\hB^{\mathbf p}=(G^{-1}\Bc^{\mathbf p})^{\mathsf T},
\label{eq:hAB}
\end{equation}
with the first bond index pointing toward the far end.
Contracting the two vertical arms across $AB$ gives
$\langle\Lb_\mu|\Rb_\nu\rangle=G_{\mu\nu}$, so the two
LMPS recombine into the upper boundary MPS of
Eq.~\eqref{eq:half}.

Each LMPS joins its two arms through a single bond of
dimension $\chi$. The same holds for $E_C$ when its
boundary MPS is cut at the junction. Thus, viewed as maps between their two interfaces, all three approximate environments have rank at most $\chi$, the corner form assumed in Sec.~\ref{sec:hyp} [Fig.~\ref{fig:hyp}(a)].

\subsection{The fixed-point equations}
\label{sec:fp}

The tensors $G$ and $\Bc$ are obtained by contracting the semi-infinite ladders in Fig.~\ref{fig:lmps}(d). Adding one row gives the transfer equations
\begin{equation}
\begin{aligned}
\Lambda_{\Lb\Rb}\,G
&=\sum_{\mathbf p}
(\Lb^{\mathbf p})^{\mathsf T}\,G\,\Rb^{\mathbf p}:
&\tnGfp\;&=\;\Lambda_{\Lb\Rb}\;\tnGbox\;,\\[2pt]
\Lambda_{\Lb a\Rb}\,\Bc^{\mathbf s}
&=\sum_{\mathbf n\mathbf w\mathbf e}
a_{\mathbf n\mathbf w\mathbf s\mathbf e}\,
(\Lb^{\mathbf w})^{\mathsf T}\,
\Bc^{\mathbf n}\,\Rb^{\mathbf e}:
&\tnBfp\;&=\;\Lambda_{\Lb a\Rb}\;\tnBbox\;.
\end{aligned}
\label{eq:fp}
\end{equation}
We solve for the dominant eigenvectors of these maps using an iterative eigensolver. For given boundary MPS, these contractions require no further truncation. Applying the maps costs $O(\chi^3D^2)$ for $G$ and $O(\chi^3D^4+\chi^2D^6d)$ for $\Bc$, with the ket and bra layers applied separately.

\subsection{Replica seams}
\label{sec:seams}

\begin{figure*}[t]
\centering
\includegraphics[width=\textwidth]{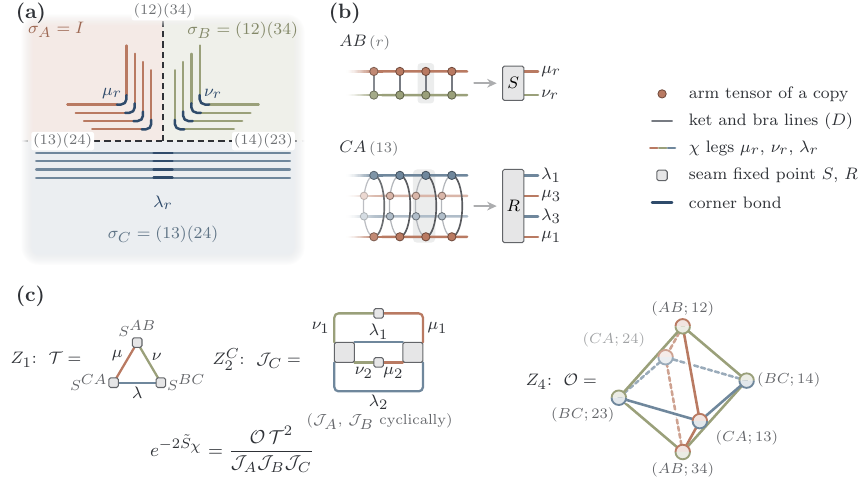}
\caption{Replica seams and junction contractions. (a)~Four copies of each environment ($r=1,\dots,4$) meeting at the junction in $Z_4$. Copy $r$ of region $X$ pairs ket $r$ with bra $s=\sigma_X(r)$ and carries corner label $\mu_r$, $\nu_r$, or $\lambda_r$ [Eq.~\eqref{eq:copies}]. Grey labels indicate the relative permutation $\pi=\sigma_Y^{-1}\sigma_X$ along each interface $XY$.
(b)~Seam transfer matrices and their fixed points. Top: a one-cycle $(r)$ on $AB$ forms a two-arm ladder that converges to the $\chi\times\chi$ matrix $S^{AB}$ [Eq.~\eqref{eq:Sfp}]. Bottom: the two-cycle $(13)$ on $CA$ couples four arms ($C_{1\bar3}$, $A_{3\bar3}$, $C_{3\bar1}$, and $A_{1\bar1}$ from top to bottom); one lattice step (shaded) forms a four-arm loop, and iterating from the far end toward $J$ converges to the four-leg tensor $R^{CA}_{\lambda_1\mu_3\lambda_3\mu_1}$ [Eq.~\eqref{eq:Rfp}].
(c)~Junction contractions for $Z_1$, $Z_2^C$, and $Z_4$ assembled from $S^{XY}$ and $R^{XY}$ [Eqs.~\eqref{eq:close} and~\eqref{eq:Stilde}]. In $Z_4$, each vertex $(XY;rs)$ represents the fixed point $R^{XY}$ of the two-cycle $(rs)$ on interface $XY$, connected by shared corner labels. In $\mathcal J_C$, the large squares are $R^{BC}$ (left) and $R^{CA}$ (right), and the small squares are $S^{AB}$.}
\label{fig:seam}
\end{figure*}

We now evaluate the replica quantities $Z_1$, $Z_2^X$ and $Z_4$ of Sec.~\ref{sec:setting} using the approximate environments constructed above. Each environment passes through a single corner bond of dimension $\chi$ at the junction, with index $\mu$ for $A$, $\nu$ for $B$, and $\lambda$ for $C$ [Fig.~\ref{fig:lmps}(c)]. We refer to these indices as corner labels.
Once the corner labels of all replica copies are fixed, each environment splits into two bMPS arms along its two adjacent interfaces (for $E_C$, these are the left and right halves of $|\Mb\rangle$ on either side). Consequently, any $n$-replica contraction
factorizes into three independent 1D contractions along the interfaces $AB$, $BC$, and $CA$, which we call replica seams. In this subsection we contract a single seam from its far end toward the junction by finding the dominant fixed point of its seam transfer matrix. Section~\ref{sec:close} then sums over the corner labels at the junction.

In an $n$-replica contraction, region $X$ contributes $n$ copies of $E_X$. Copy $r$ ($r=1,\dots,n$) pairs ket $r$ with bra $s=\sigma_X(r)$ and is denoted by $X_{r\bar s}$ (or simply $X_r$), carrying the corner label $\mu_r$, $\nu_r$, or $\lambda_r$. For $Z_4$, the region permutations and corner labels are
\begin{equation}
\begin{array}{c|c|c}
X & \sigma_X & \text{corner label of }X_{r\overline{\sigma_X(r)}}\\
\hline
A & I & \mu_r\\
B & (12)(34) & \nu_r\\
C & (13)(24) & \lambda_r
\end{array}
\qquad (r=1,\ldots,4).
\label{eq:copies}
\end{equation}
Along an interface $XY$, the $n$ copies of $X$ are contracted site by site [Fig.~\ref{fig:seam}(a)]. At each site, the physical-layer ket index of
$X_r$ connects to that of $Y_r$, while its bra index belongs to replica
$\sigma_X(r)$ and connects to the copy of $Y$ carrying the same bra, namely
$Y_{\pi(r)}$ with the relative permutation $\pi=\sigma_Y^{-1}\sigma_X$. Thus,
copies along the interface $XY$ couple only within the disjoint cycles of
$\pi$, and each seam factorizes into one independent contraction per cycle of
$\pi$:
\begin{itemize}\setlength{\itemsep}{2pt}\setlength{\parskip}{0pt}
\item In $Z_1$ ($n=1$), $\pi=I$ on all three interfaces, giving one one-cycle per interface.
\item In $Z_2^X$ ($n=2$), $\pi=I$ on the interface opposite to $X$ (giving two one-cycles, $r=1,2$) and $\pi=(12)$ on the two interfaces adjacent to $X$ (giving one two-cycle on each).
\item In $Z_4$ ($n=4$), $\pi$ equals $(12)(34)$ on $AB$, $(14)(23)$ on $BC$, and $(13)(24)$ on $CA$, giving two disjoint two-cycles on every interface (six two-cycles in total).
\end{itemize}

To write the seam transfer matrices explicitly, let $\xs^{\mathbf p}$ and $\ys^{\mathbf p}$ denote the  bMPS arm tensors on the 
$X$ and $Y$ sides of the interface $XY$, where $\mathbf p$ is the
double-layer virtual leg crossing the interface and the first MPS bond index points away from the tri-junction. Specifically, reading from the far end toward $J$ [Eqs.~\eqref{eq:LMPS} and~\eqref{eq:hAB}], the arm tensors $(\xs,\ys)$ are $(\Lb,\Rb)$ on $AB$, $(\hB,\Mb^{\mathsf T})$ on $BC$, and $(\Mb,\hA)$ on $CA$. The open MPS bond index of each arm at $J$ is the corner label of that copy.

A one-cycle $(r)$ pairs a single copy of $E_X$ with a single copy of $E_Y$
carrying the same ket and bra [Fig.~\ref{fig:seam}(b), top]. At each site along
the interface, their arm tensors $\xs^{\mathbf p}$ and $\ys^{\mathbf p}$ are
contracted over the double leg $\mathbf p=(u,u')$, forming a two-arm ladder
transfer matrix that maps a $\chi\times\chi$ matrix $F$ to
$\sum_{\mathbf p}(\xs^{\mathbf p})^{\mathsf T}F\ys^{\mathbf p}$. Iterating this
uniform transfer matrix from the far end toward $J$ converges, up to a
normalization factor, to its dominant fixed point $S^{XY}$:
\begin{equation}
\Lambda^S_{XY}\,S^{XY}
=\sum_{\mathbf p}
(\xs^{\mathbf p})^{\mathsf T}S^{XY}\ys^{\mathbf p}:
\qquad
\tnSfp<ink,ink>[x][y]
=\Lambda^S_{XY}\,\tnSbox<ink,ink>[x][y].
\label{eq:Sfp}
\end{equation}
On $AB$, where $\xs=\Lb$ and $\ys=\Rb$, Eq.~\eqref{eq:Sfp} coincides with the first fixed-point equation in Eq.~\eqref{eq:fp}, so $S^{AB}=G$. In general $S^{XY}$ is a $\chi\times\chi$ matrix indexed by the corner labels $(x_r,y_r)$ at the tri-junction.

A two-cycle $(rs)$ involves two copies of $E_X$ ($X_r,X_s$) and two copies of $E_Y$ ($Y_r,Y_s$), involving four bMPS arms [Fig.~\ref{fig:seam}(b), bottom].
At each interface site, the ket indices connect $X_r$ to $Y_r$ (index $u$) and $X_s$ to $Y_s$ (index $v$),
while the bra indices connect $X_r$ to $Y_s$ (index $w'$) and $X_s$ to $Y_r$ (index $z'$), with $u,v,w',z'\in\{1,\dots,D\}$. These connections close the four arm tensors into a single ring visiting the
arms in the cyclic order $(X_r,Y_s,X_s,Y_r)$. Stacking these rings from the far
end toward $J$ forms a four-arm transfer matrix acting on a four-index tensor,
which converges to the dominant fixed point $R^{XY}$:
\begin{equation}
\Lambda^R_{XY}\,R^{XY}_{ijkl}
=
\sum_{\substack{i'j'k'l'\\u,v,w',z'}}
\xs^{(u,w')}_{i'i}\,
\ys^{(v,w')}_{j'j}\,
\xs^{(v,z')}_{k'k}\,
\ys^{(u,z')}_{l'l}\,
R^{XY}_{i'j'k'l'}:
\qquad
\tnRfp<ink,ink>[i][j][k][l]
=\Lambda^R_{XY}\,\tnRbox<ink,ink>[i][j][k][l].
\label{eq:Rfp}
\end{equation}

Here the open indices $(i,j,k,l)=(x_r,y_s,x_s,y_r)$ are the corner labels of the
four copies at the tri-junction. For instance, the two-cycle $(13)$ on $CA$ couples the four arms $(C_{1\bar3},A_{3\bar3},C_{3\bar1},A_{1\bar1})$ and converges to
\begin{equation}
\tnSeamTube<regC,regA>
\;\propto\;
R^{CA}_{\lambda_1\mu_3\lambda_3\mu_1}.
\label{eq:tube}
\end{equation}

Because all copies of a given region share the same arm tensors, the seam
transfer matrices depend only on the interface $XY$ and not on the replica
indices, which merely label the open corner bonds at the tri-junction. Thus, the same three tensors $S^{AB},S^{BC},S^{CA}$ and three four-leg tensors $R^{AB},R^{BC},R^{CA}$ suffice to evaluate all replica quantities $Z_1$, $Z_2^X$, and $Z_4$. For example, the two cycles on $CA$ in $Z_4$ give $R^{CA}_{\lambda_1\mu_3\lambda_3\mu_1}$ and $R^{CA}_{\lambda_2\mu_4\lambda_4\mu_2}$.
As for $G$ and $\Bc$, we compute $S^{XY}$ and $R^{XY}$ using an iterative eigensolver without forming the transfer matrices explicitly. Contracting the four-arm transfer matrix in Eq.~\eqref{eq:Rfp} one arm tensor at a time costs $O(\chi^5D^3)$ time and $O(\chi^4D^2)$ memory.

Finally, we note that the fixed-point equations determine $S^{XY}$ and $R^{XY}$ only up to overall normalization factors. 
For a transfer matrix with a unique dominant eigenvalue, a seam of $n$ sites initialized at its far end with a boundary tensor $F_0$ evaluates to $c\,(\Lambda^{S,R}_{XY})^n S^{XY}$ or $c\,(\Lambda^{S,R}_{XY})^n R^{XY}$ up to exponentially small corrections in $n$, where $c$ is the overlap of $F_0$ with the dominant left eigenvector. We choose a fixed boundary cap $F_0$ for each seam transfer matrix across all replica contractions. As shown in Sec.~\ref{sec:close}, the overlap $c$, the extensive eigenvalue factors $(\Lambda^{S,R}_{XY})^n$, and the normalization of $S^{XY}$ and $R^{XY}$ cancel out in the ratio defining $\tilde{S}_2^{(3)}$. Exchanging the two replicas $r\leftrightarrow s$ in a two-cycle swaps the index pairs $(i,j)\leftrightarrow(k,l)$, so choosing a symmetric cap $F_0$ for a bosonic PEPS ensures $R^{XY}_{ijkl}=R^{XY}_{klij}$. When the dominant eigenvalue is degenerate (as occurs when a symmetry is enforced on the bMPS in Sec.~\ref{sec:rkoff}), evolving from the same $F_0$ via power iteration selects the consistent linear combination of dominant eigenvectors across all replica contractions.

\subsection{Closing the junction}
\label{sec:close}

With the seam fixed points $S^{XY}$ and $R^{XY}$ in hand, we now sum over the corner labels at the junction $J$ to assemble $Z_1$, $Z_2^X$, and $Z_4$ and evaluate $\tilde{S}_2^{(3)}$. At the tri-junction, the corner label of each environment copy is shared by its two bMPS arms, connecting the fixed points of its two adjacent seams [Fig.~\ref{fig:seam}(c)]. In $Z_1$, the three one-cycles close
into a triangle $\mathcal T$ of three $S^{XY}$ matrices. In $Z_2^X$, where
$\sigma_X=(12)$ and the other two permutations are the identity, the two
interfaces adjacent to $X$ carry one two-cycle each ($R$) and the third
interface carries two one-cycles ($S$), forming the four-tensor network
$\mathcal J_X$. In $Z_4$, the six two-cycles form the vertices of an octahedron
$\mathcal O$ of six $R^{XY}$ tensors joined along the twelve corner labels:
\begin{equation}
\begin{aligned}
Z_4:&\quad\mathcal O=\sum_{\mu,\nu,\lambda}
R^{AB}_{\mu_1\nu_2\mu_2\nu_1}R^{AB}_{\mu_3\nu_4\mu_4\nu_3}\,
R^{BC}_{\nu_1\lambda_4\nu_4\lambda_1}R^{BC}_{\nu_2\lambda_3\nu_3\lambda_2}\,
R^{CA}_{\lambda_1\mu_3\lambda_3\mu_1}R^{CA}_{\lambda_2\mu_4\lambda_4\mu_2}
\;=\;\tnOctaSmall\;,\\
Z_1:&\quad\mathcal T=\Tr\big(S^{AB}S^{BC}S^{CA}\big)\;=\;\tnTriS\;,\\
Z_2^A:&\quad\mathcal J_A=\sum R^{AB}_{\mu_1\nu_2\mu_2\nu_1}\,R^{CA}_{\lambda_1\mu_2\lambda_2\mu_1}\,
S^{BC}_{\nu_1\lambda_1}S^{BC}_{\nu_2\lambda_2}\;=\;\tnJ<A>\;,\\
Z_2^B:&\quad\mathcal J_B=\sum R^{AB}_{\mu_1\nu_2\mu_2\nu_1}\,R^{BC}_{\nu_1\lambda_2\nu_2\lambda_1}\,
S^{CA}_{\lambda_1\mu_1}S^{CA}_{\lambda_2\mu_2}\;=\;\tnJ<B>\;,\\
Z_2^C:&\quad\mathcal J_C=\sum R^{BC}_{\nu_1\lambda_2\nu_2\lambda_1}\,R^{CA}_{\lambda_1\mu_2\lambda_2\mu_1}\,
S^{AB}_{\mu_1\nu_1}S^{AB}_{\mu_2\nu_2}\;=\;\tnJ<C>\;.
\end{aligned}
\label{eq:close}
\end{equation}
Here every index contraction pattern is fixed by the relative permutations $\pi=\sigma_Y^{-1}\sigma_X$. Substituting these junction contractions into Eq.~\eqref{eq:gammas} gives the finite-$\chi$ estimate of the genuine multi-entropy,
\begin{equation}
e^{-2\tilde{S}_2^{(3)}}=\frac{Z_4\,Z_1^2}{Z_2^AZ_2^BZ_2^C}
=\frac{\mathcal O\,\mathcal T^2}{\mathcal J_A\,\mathcal J_B\,\mathcal J_C}.
\label{eq:Stilde}
\end{equation}
Because the replica permutations are involutions (Sec.~\ref{sec:setting}), the exact ratio in Eq.~\eqref{eq:Stilde} is real and positive. At finite $\chi$, however, the approximate boundary MPS need not preserve ket-bra conjugation symmetry exactly, so the numerical ratio can acquire a small complex phase. We define $\tilde{S}_2^{(3)}$ from the modulus of Eq.~\eqref{eq:Stilde}; the phase vanishes as $\chi$ increases and the boundary MPS converge, providing a useful consistency check on the boundary approximation.

\begin{table}[t]
\caption{Multiplicity of each seam fixed point in the five replica contractions.
Each column sums to $2$ in both the numerator $Z_4Z_1^2$ and the denominator
$Z_2^AZ_2^BZ_2^C$ of Eq.~\eqref{eq:Stilde}.}
\label{tab:cancel}
\centering
\begin{tabular}{l@{\qquad}cccccc}
\hline\hline
 & $R^{AB}$ & $R^{BC}$ & $R^{CA}$ & $S^{AB}$ & $S^{BC}$ & $S^{CA}$\\\hline
$Z_4$   & 2 & 2 & 2 & 0 & 0 & 0\\
$Z_1^2$ & 0 & 0 & 0 & 2 & 2 & 2\\\hline
$Z_2^A$ & 1 & 0 & 1 & 0 & 2 & 0\\
$Z_2^B$ & 1 & 1 & 0 & 0 & 0 & 2\\
$Z_2^C$ & 0 & 1 & 1 & 2 & 0 & 0\\\hline\hline
\end{tabular}
\end{table}

Table~\ref{tab:cancel} lists how many times each of the six seam fixed points
enters the five contractions in Eq.~\eqref{eq:close}. Every fixed point
$R^{XY}$ and $S^{XY}$ appears exactly twice in the numerator $Z_4Z_1^2$ and
twice in the denominator $Z_2^AZ_2^BZ_2^C$. Consequently, the arbitrary
normalizations of $R^{XY}$ and $S^{XY}$ cancel out in Eq.~\eqref{eq:Stilde}, as
do the boundary overlaps $c$ and the extensive eigenvalue powers $(\Lambda^{S,R}_{XY})^n$ from Sec.~\ref{sec:seams}. Physically, the factors $(\Lambda^{S,R}_{XY})^n$ encode the contributions to $S_2(X)$ and $S_2^{(3)}$ that grow linearly with the seam length $n$ (the area-law terms); their exact cancellation ensures that $\tilde{S}_2^{(3)}$ remains finite in the thermodynamic limit $n\to\infty$. By the same token, $\tilde{S}_2^{(3)}$ is independent of the normalizations of the boundary MPS, the arm tensors, and the projector $P$, reflecting the seam-by-seam version of the environment counting in Sec.~\ref{sec:setting}.

Among the junction contractions in Eq.~\eqref{eq:close}, the computational
bottleneck is the octahedron $\mathcal O$. We evaluate $\mathcal O$ by
splitting its six vertices into two triangles,
$\{(AB;12),(BC;14),(CA;13)\}$ and $\{(AB;34),(BC;23),(CA;24)\}$, which are
connected by six corner-bond edges. Contracting the three $R$ tensors within
each triangle over their three internal edges produces a six-leg tensor in
$O(\chi^8)$ time and $O(\chi^6)$ memory, and contracting the resulting two
six-leg tensors over the six connecting edges yields $\mathcal O$. By
comparison, contracting $\mathcal J_X$ and $\mathcal T$ requires only
$O(\chi^5)$ and $O(\chi^3)$ time, respectively.

We now summarize which steps of our evaluation of $\tilde{S}_2^{(3)}$ are
exact and where the finite-$\chi$ approximations enter. Given the rank-$\chi$
environments in Eq.~\eqref{eq:LMPS}, all subsequent steps are exact: the
reduction of the replica contractions to environment networks in
Eq.~\eqref{eq:Z}, the factorization into independent 1D seams once the corner
labels are fixed, the infinite-seam fixed points $G$, $\Bc$, $S^{XY}$, and
$R^{XY}$, the junction closures in Eq.~\eqref{eq:close}, and the normalization
and area-law cancellations in Table~\ref{tab:cancel}.

Only two approximations are made, both controlled solely by the boundary
dimension $\chi$:
\begin{enumerate}\setlength{\itemsep}{2pt}\setlength{\parskip}{0pt}
\item[(i)] The half-plane environments are approximated by uniform boundary MPS
of bond dimension $\chi$ [Eq.~\eqref{eq:bmps}], which is the only approximation
entering $E_C$.
\item[(ii)] The rank-$\chi$ oblique projector $P=\Rb(\Lb\Rb)^{-1}\Lb$ is
inserted on every vertical cut of the upper half-plane [Eq.~\eqref{eq:proj}],
which replaces $E_A$ and $E_B$ by the L-shaped MPS $E_AP$ and $PE_B$
[Eq.~\eqref{eq:LMPS}] and becomes exact as the boundary MPS become exact.
\end{enumerate}
For a single-copy contraction ($Z_1$), the error introduced by inserting $P$ is
of second order in the errors of $\Lb$ and $\Rb$, just as for the Bethe
estimator in MP-BP~\cite{Woolls2026}; in the multi-replica contractions $Z_2^X$
and $Z_4$, the interfaces sew different copies together, so no second-order
error bound is claimed. Overall, $\tilde{S}_2^{(3)}$ is the exact genuine
multi-entropy of the effective replica network in which each region environment
passes through a single corner bond of dimension $\chi$. The algorithm requires
an invertible, well-conditioned overlap matrix $G$ and unique dominant seam
eigenvectors (or a consistent boundary initialization $F_0$ when symmetry
sectors are degenerate). The computational scaling of each step is summarized
in Table~\ref{tab:cost}.

\begin{table}[t]
\caption{Computational cost of each step in the bMPS algorithm ($d$: physical
dimension, $D$: PEPS bond dimension, $\chi$: boundary dimension). For the
boundary MPS and the seam fixed points, the listed scaling is the cost of a
single matrix-vector application in the iterative eigensolver.}
\label{tab:cost}
\centering
\begin{tabular}{l@{\qquad}c}
\hline\hline
step & cost\\\hline
boundary MPS (one VUMPS iteration) & $O(\chi^3D^4+\chi^2D^6d)$\\
$G$ and $S^{XY}$, Eqs.~\eqref{eq:fp} and~\eqref{eq:Sfp} & $O(\chi^3D^2)$\\
$\Bc$, Eq.~\eqref{eq:fp} & $O(\chi^3D^4+\chi^2D^6d)$\\
$R^{XY}$, Eq.~\eqref{eq:Rfp} & $O(\chi^5D^3)$\\
$\mathcal O$, Eq.~\eqref{eq:close} (junction contraction) & $O(\chi^8)$\\\hline\hline
\end{tabular}
\end{table}

\section{Analytical bounds}
\label{sec:proofs}

Here we prove the two bounds of the main text, $\tilde{S}_2^{(3)}\le\tfrac92\ln\chi$ for $C_{4v}$ and $\tilde{S}_2^{(3)}\le3\ln\chi$ for $C_{3v}$, for any interface dimension $D^L$. 
Both bounds rest on one observation: every environment reaches the
tri-junction only through its corner bond. 
Once the corner labels are fixed, each replica reduces to the small junction networks of Eq.~\eqref{eq:close}, and every power of $\chi$ in the bounds counts the range of these corner labels. Section~\ref{sec:hyp} states the symmetry and positivity conditions on the
corner environment, Sec.~\ref{sec:R} expresses the replica quantities in terms
of a single four-leg loop tensor $R$, and Sec.~\ref{sec:tools} summarizes
H\"older's inequality. We then prove the $C_{3v}$ bound in Sec.~\ref{sec:C3} and
the $C_{4v}$ bound in Sec.~\ref{sec:C4}.  Section~\ref{sec:nosym} shows that no bound in terms of $\chi$ alone holds without symmetry.

\subsection{The corner environment}
\label{sec:hyp}

\begin{figure}[b]
\centering
\includegraphics[width=0.83\textwidth]{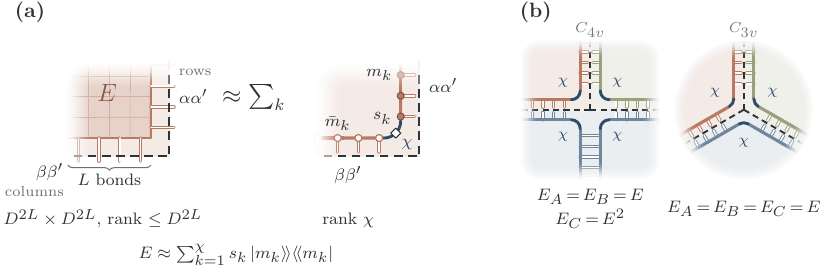}
\caption{The corner environment. (a)~Left: the exact environment $E$ of one
corner region, the whole corner with its ket and bra layers contracted over
the physical indices (shaded block). Its ket$\otimes$bra legs (tabs) on the two
interfaces stay open, the rows $\alpha\alpha'$ on the vertical interface and the columns
$\beta\beta'$ on the horizontal one, so for interfaces of $L$ bonds $E$ is a
$D^{2L}\times D^{2L}$ matrix. Right: its rank-$\chi$ form,
Eq.~\eqref{eq:H2}. An interface matrix $m_k$ on the row interface (an arm of
boundary-MPS tensors) is joined to its conjugate $\bar m_k$ on the column interface
through a single corner bond of dimension $\chi$ (red) carrying the weight
$s_k$ (diamond). (b)~The two symmetric settings. For $C_{4v}$ the half-plane
$C$ consists of two quadrants glued along the downward interface, so that its
environment $E_C=E^2$ contains two corner bonds in series; for $C_{3v}$ the
three $120^\circ$ wedges share one environment $E$.}
\label{fig:hyp}
\end{figure}

Whereas Sec.~\ref{sec:contract} contracts each interface site by site using a seam transfer matrix, the analytical bounds work directly with the whole corner environment $E$ of a single wedge or quadrant [Eq.~\eqref{eq:env}], viewed as a matrix from its column interface to its row interface [Fig.~\ref{fig:hyp}(a), left]. 

We consider PEPS obeying the strict $C_{3v}$ or $C_{4v}$ symmetry of the main
text [Eq.~(5) of the main text; Fig.~\ref{fig:hyp}(b)]:
\begin{equation}
  A^{\sigma}_{\mathcal Rx,\mathcal R\boldsymbol\alpha}=A^{\sigma}_{x,\boldsymbol\alpha},\qquad
  A^{\sigma}_{Mx,M\boldsymbol\alpha}=\overline{A^{\sigma}_{x,\boldsymbol\alpha}} .
  \label{eq:sym_sm}
\end{equation}
In the $C_{3v}$ setting, the $2\pi/3$ rotation $\mathcal R$ identifies the three
$120^\circ$ wedges, giving $E_A=E_B=E_C=E$. In the $C_{4v}$ setting, the $\pi/2$
rotation identifies the quadrants $A$ and $B$, while the half-plane $C$ consists
of two quadrants glued along the downward interface, giving $E_A=E_B=E$ and
$E_C=E^2$. Furthermore, reflection $M$ across the bisector of a corner
exchanges its two interfaces ($E\to E^{\mathsf T}$), while complex conjugation
exchanges the ket and bra layers ($E\to\cj E$). Invariance under their
combination therefore ensures that $E=E^\dagger$ is Hermitian. When the
bisector cuts only virtual bonds (as in the $C_{3v}$ honeycomb setting), the two
halves of a wedge are conjugated mirror images of each other, so $E=GG^\dagger$
(with $G$ the double layer of one half) is automatically positive semidefinite.
In the $C_{4v}$ square-lattice setting, where the diagonal bisector passes
through lattice sites, positive semidefiniteness of $E$ is an additional
condition.

Writing $\kk m=\sum_{\alpha\alpha'}m_{\alpha\alpha'}|\alpha\rangle|\alpha'\rangle$ for a $D^L\times D^L$ matrix $m$ acting on the ket and bra legs of one interface, ket-bra exchange symmetry in Eq.~\eqref{eq:env} implies $E(Y^\dagger)=E(Y)^\dagger$. Every eigenspace of $E$ therefore admits an orthonormal basis of Hermitian interface matrices $m_k=m_k^\dagger$. For a positive semidefinite corner environment $E$ of rank $\chi$, this gives the spectral decomposition
\begin{equation}
E\;=\;\sum_{k=1}^{\chi}\;\tnEspec\;=\;\sum_{k=1}^{\chi}s_k\,\kk{m_k}\bb{m_k},
\qquad s_k>0,\qquad m_k=m_k^\dagger,\qquad \Tr(m_km_l)=\delta_{kl},
\label{eq:H2}
\end{equation}
so that $E_{\alpha\alpha';\beta\beta'}=\sum_ks_k(m_k)_{\alpha\alpha'}(\cj{m_k})_{\beta\beta'}$
[Fig.~\ref{fig:hyp}(a)]. For $C_{4v}$, the half-plane environment is
$E_C=E^2=\sum_ks_k^2\kk{m_k}\bb{m_k}$, which has the same form with weight
$s_k^2$ on the corner bond.

Since $\tilde{S}_2^{(3)}$ is invariant under rescaling $E_X\to c_XE_X$ (Sec.~\ref{sec:setting}), we normalize $E$ such that
\begin{equation}
Z_1=\Tr E^4=\sum_ks_k^4=1\quad(C_{4v}),\qquad
Z_1=\Tr E^3=\sum_ks_k^3=1\quad(C_{3v}),
\label{eq:norm}
\end{equation}
which simplifies Eq.~\eqref{eq:gammas} to $\gamma_X=Z_2^X$ and $\gamma^{(3)}=Z_4$. 

\subsection{Loops at the interfaces}
\label{sec:R}

In the spectral form~\eqref{eq:H2}, fixing the corner label $k$ of a copy of $E$ factorizes it into $\sqrt{s_k}\,m_k$ on its row interface (filled dot) and $\sqrt{s_k}\,\cj{m_k}$ on its column interface (open dot), while a copy of $E_C=E^2$ in $C_{4v}$ carries an extra factor of $s_k$. Just as in Sec.~\ref{sec:seams}, once all corner labels $(\mu_r,\nu_r,\lambda_r)$ are fixed, the replica contractions factorize across the three interfaces into one-cycles and two-cycles of the relative permutations $\pi=\sigma_Y^{-1}\sigma_X$, with the site-by-site seam transfer matrices replaced by whole-interface matrix traces.

Specifically, along an interface $XY$, copy $r$ of $E_X$ places $m_{x_r}$
between ket $r$ and bra $\sigma_X(r)$, which connects to the copy of $E_Y$
sharing the same bra, namely copy $\pi(r)$ placing
$\cj{m_{y_{\pi(r)}}}=m_{y_{\pi(r)}}^{\mathsf T}$ from bra $\sigma_X(r)$ to ket
$\pi(r)$. A one-cycle of $\pi$ thus traces two interface matrices into a Gram
loop, which collapses by orthonormality to the diagonal weight matrix $S$:
\begin{equation}
S_{kl}\;=\;\tnGram\;=\;\sqrt{s_ks_l}\sum_{\alpha\alpha'}(m_k)_{\alpha\alpha'}(\cj{m_l})_{\alpha\alpha'}
\;=\;\sqrt{s_ks_l}\,\Tr(m_km_l)\;=\;s_k\delta_{kl}.
\label{eq:S}
\end{equation}
Similarly, a two-cycle $(rs)$ of $\pi$ traces four interface matrices in the cyclic order $(x_r,y_s,x_s,y_r)$ into the four-leg loop tensor $R$:
\begin{equation}
R_{ijkl}\;=\;\tnRloop\;=\;\sqrt{s_is_js_ks_l}\;f_{ijkl},\qquad
f_{ijkl}=\sum_{abcd}(m_i)_{ab}(\cj{m_j})_{db}(m_k)_{dc}(\cj{m_l})_{ac}
=\Tr(m_im_jm_km_l),
\label{eq:fR}
\end{equation}
where we used $\cj m=m^{\mathsf T}$ for Hermitian $m$. Cyclic permutation of the
trace and Hermitian conjugation give the symmetries
\begin{equation}
R_{ijkl}=R_{jkli},\qquad \cj{R_{ijkl}}=R_{lkji},\qquad\text{since}\quad
\cj{\Tr(m_im_jm_km_l)}=\Tr[(m_im_jm_km_l)^\dagger]=\Tr(m_lm_km_jm_i).
\label{eq:Rsym}
\end{equation}

Substituting Eqs.~\eqref{eq:S} and~\eqref{eq:fR} into the junction networks of
Eq.~\eqref{eq:close} [see also Fig.~\ref{fig:seam}(c)] expresses all replica
quantities in terms of $R$ and the weights $s_k$. For $\gamma^{(3)}=Z_4$, the
six two-cycles form the octahedron
\begin{equation}
\gamma^{(3)}\;=\;\tnOctaSmall\;=\;\sum_{\mu,\nu,\lambda}\varpi_\lambda\;
R_{\mu_1\nu_2\mu_2\nu_1}\,R_{\mu_3\nu_4\mu_4\nu_3}\;
R_{\nu_1\lambda_4\nu_4\lambda_1}\,R_{\nu_2\lambda_3\nu_3\lambda_2}\;
R_{\lambda_1\mu_3\lambda_3\mu_1}\,R_{\lambda_2\mu_4\lambda_4\mu_2},
\label{eq:octa}
\end{equation}
where $\varpi_\lambda\equiv1$ for $C_{3v}$, and
$\varpi_\lambda=s_{\lambda_1}s_{\lambda_2}s_{\lambda_3}s_{\lambda_4}$ for
$C_{4v}$ accounts for the extra weight $s_{\lambda_r}$ of each copy of
$E_C=E^2$. For the purities $\gamma_X=Z_2^X$, the two interfaces adjacent to $X$
carry one $R$ loop each and the third interface carries two diagonal $S$ loops.
Using the cyclic invariance of $|R_{ijkl}|$ and $R_{\lambda_1\mu_2\lambda_2\mu_1}=\cj{R_{\mu_1\lambda_2\mu_2\lambda_1}}$,
the three purities in the $C_{3v}$ setting are equal:
\begin{equation}
C_{3v}:\quad\gamma_A=\gamma_B=\gamma_C\;=\;\tnPurity\;=\;
\sum_{ijkl}s_is_k|R_{ijkl}|^2
=\sum_{ijkl}s_i^2s_js_k^2s_l\,|f_{ijkl}|^2 .
\label{eq:g2C3}
\end{equation}
In the $C_{4v}$ setting, each copy of $E_C=E^2$ contributes an extra factor of
$s$, replacing $S\to S^2$ on the $BC$ and $CA$ Gram loops in $\gamma_A,\gamma_B$
and inserting $s_{\lambda_1}s_{\lambda_2}$ in $\gamma_C$:
\begin{equation}
\begin{aligned}
C_{4v}:\quad\gamma_A=\gamma_B&\;=\;\tnPurityAfour\;=\;\sum_{ijkl}s_i^2s_k^2|R_{ijkl}|^2
=\sum_{ijkl}s_i^3s_js_k^3s_l\,|f_{ijkl}|^2 ,\\[2pt]
\gamma_C&\;=\;\tnPurityCfour\;=\;\sum_{ijkl}s_is_js_ks_l\,|R_{ijkl}|^2
=\sum_{ijkl}(s_is_js_ks_l)^2\,|f_{ijkl}|^2 .
\end{aligned}
\label{eq:g2C4}
\end{equation}
Thus, every replica quantity reduces to a polynomial in the weights $s_k$ and
the $\chi^4$ traces $f_{ijkl}$, while the interface dimension $D^L$ enters only
implicitly through the matrices $m_k$. The two proofs exploit the
$\chi$-dimensional range of the corner labels in complementary ways: for
$C_{3v}$, $R$ is viewed as a positive $\chi^2\times\chi^2$ Gram matrix between
its two replicas; for $C_{4v}$, fixing two corner labels of $R$ confines it to
the $\chi^2$-dimensional operator span of $\{m_u\otimes\cj{m_v}\}$ on its
remaining two legs.

\subsection{H\"older's inequality}
\label{sec:tools}

Both proofs rely on H\"older's inequality for Schatten norms, which we summarize here. For a matrix $Y$, the Schatten $p$-norm
$\norm{Y}{p}=(\Tr|Y|^p)^{1/p}$, with $|Y|=(Y^\dagger Y)^{1/2}$, is the $\ell_p$ norm of the singular values of $Y$, or eigenvalues if $Y$ is
Hermitian. It is non-increasing with $p$, invariant under complex conjugation, and multiplicative under tensor products,
$\norm{Y\otimes Y'}{p}=\norm{Y}{p}\norm{Y'}{p}$. 
H\"older's inequality states that
\begin{equation}
\norm{YY'}{r}\le\norm{Y}{p}\,\norm{Y'}{p'}\quad\Big(\frac1r=\frac1p+\frac1{p'}\Big),
\qquad\qquad
|\Tr(YY')|\le\norm{Y}{p}\,\norm{Y'}{p'}\quad\Big(\frac1p+\frac1{p'}=1\Big).
\label{eq:holder}
\end{equation}
The second form follows from the first with $r=1$, since
$|\Tr Z|\le\norm{Z}{1}$; it reduces to the Cauchy--Schwarz inequality at $p=p'=2$ and to the standard sequence H\"older inequality for diagonal matrices. Taking $Y'$ to be the identity on an $n$-dimensional space yields the dimension bound: 
for $0<a<b$,
\begin{equation}
\Tr|Y|^a\;\le\;n^{1-a/b}\,\big(\Tr|Y|^b\big)^{a/b},
\label{eq:count}
\end{equation}
with equality only if all singular values of $Y$ are equal. This is how the
dimension $\chi$ of the corner bond enters the bounds.

\subsection{\texorpdfstring{The $C_{3v}$ bound}{The C3v bound}}
\label{sec:C3}

\begin{theorem}[$C_{3v}$]\label{thm:C3}
For a corner environment of the form~\eqref{eq:H2} with $E_A=E_B=E_C=E$,
\begin{equation}
\gamma^{(3)}\ge\chi^{-6}\,\gamma_A\gamma_B\gamma_C ,\qquad\text{i.e.}\qquad
\tilde{S}_2^{(3)}\le3\ln\chi .
\label{eq:thmC3}
\end{equation}
\end{theorem}

\noindent The bound holds for every interface dimension $D^L$ and every positive
spectrum $s_k$. It is an equality at $\chi=1$ and strict for $\chi>1$.

\begin{figure}[t]
\centering
\includegraphics[width=0.77\textwidth]{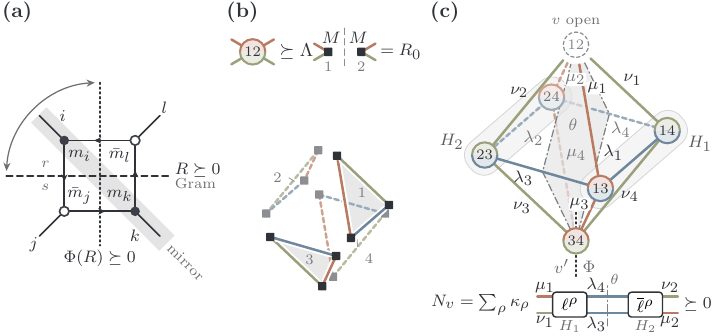}
\caption{Proof of the $C_{3v}$ bound. (a)~Two cuts of the loop,
Eq.~\eqref{eq:groupings}. Across the dashed cut, which separates the
replica-$r$ legs $(i,l)$ from the replica-$s$ legs $(j,k)$, the loop is a Gram
matrix, $R\succeq0$. The mirror through $m_i$, $m_k$ exchanges
$j\leftrightarrow l$, maps the dashed cut onto the dotted one and reverses the
loop, so that also $\Phi(R)\succeq0$. (b)~Top: $R\succeq R_0=\Lambda\kk M\bb M$, Eq.~\eqref{eq:R0}; since
$\cj{M_{jk}}=M_{kj}$, $R_0$ is drawn as two matrices $M$, one per replica
($1\,|\,2$). Bottom: with $R_0$ on every vertex the octahedron falls apart into
four replica triangles, each $\Tr M^3$, Eq.~\eqref{eq:tri}. (c)~Reflection positivity of the replica network
at the vertex $v=(AB;12)$: the antiunitary mirror $\theta$ through the poles
and the midpoints of $\lambda_3$, $\lambda_4$ exchanges the halves $H_1$ and
$H_2$ and cuts the opposite pole $v'=(AB;34)$ in its $\Phi$ grouping. Below:
the environment $N_v$ of $v$ is therefore a Gram matrix,
Eq.~\eqref{eq:Nv}.}
\label{fig:C3v}
\end{figure}

We compare both $\gamma_X$ and $\gamma^{(3)}$ to a single quantity, the Schatten $6$-norm $\norm{R}{6}$ of the loop $R$ viewed as a $\chi^2\times\chi^2$ matrix between its two replicas. The proof has four steps.
\begin{itemize}\setlength{\itemsep}{2pt}\setlength{\parskip}{0pt}
\item[(i)]~Cut between the legs of its two replicas, the loop is a Gram matrix, $R\succeq0$; cut the other way, between legs from different replicas, it is also positive semidefinite [$\Phi(R)\succeq0$, Eqs.~\eqref{eq:Rgram} and~\eqref{eq:PhiR}]. 
\item[(ii)]~H\"older's inequality bounds each purity from above, $\gamma_X\le\chi^{2/3}\norm{R}{6}^2$, Eq.~\eqref{eq:g2bound}. 
\item[(iii)]~Replacing $R$ on all six vertices of the octahedron by its leading spectral component $R_0=\Lambda\kk M\bb M$ decouples the four replicas into four triangles, yielding the lower bound $\gamma^{(3)}(R_0)\ge\chi^{-4}\norm{R}{6}^6$ [Eq.~\eqref{eq:g3lower}].
\item[(iv)]~Reflection positivity of the octahedron ensures that replacing $R_0$
by $R$ can only increase $\gamma^{(3)}$ [$\gamma^{(3)}(R)\ge\gamma^{(3)}(R_0)$,
Eq.~\eqref{eq:mono}].
\end{itemize}
Combining steps (ii)--(iv) immediately gives
\begin{equation*}
\gamma^{(3)}\;\overset{\text{(iv)}}{\ge}\;\gamma^{(3)}(R_0)
\;\overset{\text{(iii)}}{\ge}\;\chi^{-4}\norm{R}{6}^6
\;\overset{\text{(ii)}}{\ge}\;\chi^{-6}\gamma_A\gamma_B\gamma_C .
\end{equation*}

\textbf{\boldmath Positivity of $R$ and $\Phi(R)$.}\ A four-leg tensor $Q_{ijkl}$ defines a $\chi^2\times\chi^2$ matrix once its
legs are grouped into two pairs. We use the two natural cuts into adjacent leg pairs:
\begin{equation}
Q_{(il),(jk)}\equiv Q_{ijkl}{:}\quad \tnRcutH\;,\qquad\qquad
\Phi(Q)_{(ij),(lk)}\equiv Q_{ijkl}{:}\quad \tnRcutV\;.
\label{eq:groupings}
\end{equation}
Here $Q$ denotes the matrix with row index $(il)$ and column index $(jk)$,
which at vertex $(XY;rs)$ separates the replica-$r$ legs $(x_r,y_r)$ from the
replica-$s$ legs $(y_s,x_s)$. Across this dashed cut, the upper half of the loop $R$ defines the matrix $g_{il}\equiv\sqrt{s_is_l}\,m_lm_i$, and the lower half defines $g_{jk}^\dagger$ with $g_{jk}=\sqrt{s_js_k}\,m_km_j$ (since $m_k,m_j$ are Hermitian). Contracting the two cut interface bonds gives the Gram inner product
\begin{equation}
R_{ijkl}=\Tr(g_{il}\,g_{jk}^\dagger)
=\sum_{\alpha\beta}(g_{il})_{\alpha\beta}\,\cj{(g_{jk})_{\alpha\beta}} ,
\qquad\text{so}\qquad R=R^\dagger\succeq0 .
\label{eq:Rgram}
\end{equation}
Across the dotted cut $\Phi(R)$, reflection across the diagonal through $m_i$
and $m_k$ exchanges $j\leftrightarrow l$ and reverses the loop orientation,
which by Eq.~\eqref{eq:Rsym} takes the complex conjugate:
\begin{equation*}
\tnRmirror\qquad\qquad
\Phi(R)_{(ij),(lk)}=R_{ijkl}=R_{jkli}=\cj{R_{ilkj}}=\cj R_{(ij),(lk)} .
\end{equation*}
Since $R$ is Hermitian ($\cj R=R^{\mathsf T}$), $\Phi(R)$ is simply the transpose of $R$ and is therefore also positive semidefinite:
\begin{equation}
\Phi(R)=\cj R=R^{\mathsf T}\succeq0 .
\label{eq:PhiR}
\end{equation}

\textbf{\boldmath Upper bound on $\gamma_X$.}\ Read in the grouping $(il),(jk)$, the purity network in Eq.~\eqref{eq:g2C3} is a trace of matrix products,
\begin{equation}
\gamma_X=\tnPurity*=\Tr[R(1\otimes S)R(S\otimes1)]\le\chi^{2/3}\norm{R}{6}^2 ,
\label{eq:g2bound}
\end{equation}
where $S\otimes1$ multiplies leg $i$ by $s_i$, $1\otimes S$ multiplies leg $k$
by $s_k$, and the second $R$ tensor is $R^\dagger=R$. Applying Cauchy--Schwarz
[Eq.~\eqref{eq:holder} with $p=p'=2$] followed by H\"older's inequality with
$(r,p,p')=(2,6,3)$ gives
\begin{equation*}
\gamma_X\le\norm{R(1\otimes S)}{2}\norm{R(S\otimes1)}{2}
\le\norm{R}{6}^2\norm{1\otimes S}{3}\norm{S\otimes1}{3}=\chi^{2/3}\norm{R}{6}^2,
\end{equation*}
where we used $\norm{1\otimes S}{3}^3=\norm{S\otimes1}{3}^3=(\Tr 1)\sum_k s_k^3=\chi$
by the normalization $\sum_k s_k^3=1$ in Eq.~\eqref{eq:norm}.

\textbf{\boldmath Lower bound on $\gamma^{(3)}(R_0)$.}\ 
Let $\Lambda$ be the largest eigenvalue of the positive matrix $R$. Viewing $R$ as a linear map $\mathcal R(Y)_{il}=\sum_{jk}R_{ijkl}Y_{jk}$ on $\chi\times\chi$ matrices, its Choi matrix has entries $R_{ijkl}=\Phi(R)_{(ij),(lk)}\succeq0$, so $\mathcal R$ is a completely positive map~\cite{Choi1975}. By the Perron--Frobenius theorem for completely positive maps~\cite{EvansHoeghKrohn1978}, its leading eigenvector at eigenvalue $\Lambda$ can be chosen as a positive semidefinite matrix $M=M^\dagger\succeq0$ normalized to $\Tr M^2=1$. Explicitly, since $\mathcal R(Y^\dagger)=\mathcal R(Y)^\dagger$, the $\Lambda$-eigenspace contains a Hermitian unit eigenvector $Y=Y_+-Y_-$ with $Y_\pm\succeq0$ and $Y_+Y_-=0$; setting $M=Y_++Y_-=|Y|$ gives $\Tr M^2=1$ and
\begin{equation}
\bb MR\kk M=\bb YR\kk Y+2\Tr[Y_+\mathcal R(Y_-)+Y_-\mathcal R(Y_+)]\ge\Lambda ,
\label{eq:PF}
\end{equation}
since $\mathcal R(Y_\mp)\succeq0$. Because all other eigenvalues $\Lambda_i$ of
$R\succeq0$ are nonnegative, $R$ bounds its leading rank-one component $R_0$
from above:
\begin{equation}
R\;\succeq\;R_0\;\equiv\;\Lambda\kk M\bb M\;=\;\Lambda\;\tnRzero ,\qquad
(R_0)_{ijkl}=\Lambda M_{il}\cj{M_{jk}}.
\label{eq:R0}
\end{equation}

For any four-leg tensor $Q$, let $\gamma^{(3)}(Q)$ denote the octahedron contraction~\eqref{eq:octa} with $\varpi_\lambda=1$ and $Q$ placed on all six vertices, so that $\gamma^{(3)}=\gamma^{(3)}(R)$ for $C_{3v}$. Replacing $R$ by $R_0$ decouples the two replicas at every vertex because $(R_0)_{x_ry_sx_sy_r}=\Lambda M_{x_ry_r}M_{x_sy_s}$ factorizes across the dashed cut ($M=M^\dagger$). Each replica $r\in\{1,2,3,4\}$ then forms an independent triangle $M_{\mu_r\nu_r}M_{\nu_r\lambda_r}M_{\lambda_r\mu_r}$ [Fig.~\ref{fig:C3v}(b)]:
\begin{equation}
\gamma^{(3)}(R_0)=\Lambda^6\left[\;\tnTri\;\right]^4=\Lambda^6(\Tr M^3)^4 .
\label{eq:tri}
\end{equation}
Applying the dimension bound~\eqref{eq:count} to $M\succeq0$ ($n=\chi,a=2,b=3$) gives $1=\Tr M^2\le\chi^{1/3}(\Tr M^3)^{2/3}$, so $(\Tr M^3)^4\ge\chi^{-2}$.
Furthermore, since $R$ is a $\chi^2\times\chi^2$ matrix with eigenvalues $\Lambda_i\in[0,\Lambda]$, we have $\norm{R}{6}^6=\sum_{i=1}^{\chi^2}\Lambda_i^6\le\chi^2\Lambda^6$. Combining the two inequalities yields
\begin{equation}
\gamma^{(3)}(R_0)\ =\ \Lambda^6(\Tr M^3)^4\ \ge\ \Lambda^6\chi^{-2}\ \ge\
\chi^{-4}\norm{R}{6}^6 .
\label{eq:g3lower}
\end{equation}

\textbf{\boldmath Monotonicity of $\gamma^{(3)}$.}\ 
It remains to show $\gamma^{(3)}(R)\ge\gamma^{(3)}(R_0)$. We interpolate linearly along the segment $R_t=(1-t)R_0+tR$ for $t\in[0,1]$, with $\Delta=R-R_0\succeq0$. For each vertex $v=(XY;rs)$ of the octahedron, let $N_v(Q)$ denote the contraction of the other five vertices carrying $Q$, viewed as a $\chi^2\times\chi^2$ matrix with row index $(x_ry_r)$ and column index $(y_sx_s)$. By multilinearity of Eq.~\eqref{eq:octa}, $\gamma^{(3)}(Q)=\Tr[N_v(Q)^{\mathsf T}Q]$, so the derivative along the segment is
\begin{equation}
\frac{d}{dt}\gamma^{(3)}(R_t)=\sum_v\Tr[N_v(R_t)^{\mathsf T}\Delta]\ \ge0 ,
\label{eq:mono}
\end{equation}
provided that every vertex environment $N_v(R_t)$ is positive semidefinite.

To prove $N_v(R_t)\succeq0$, observe that the entire segment $R_t$ lies inside
the convex cone of reflection-positive tensors,
\begin{equation}
\mathcal C=\{Q:\ Q=Q^\dagger,\ \Phi(Q)\succeq0\} ,
\label{eq:cone}
\end{equation}
since $R\in\mathcal C$ by Eqs.~\eqref{eq:Rgram} and~\eqref{eq:PhiR}, and
$R_0\in\mathcal C$ because $\Phi(R_0)=\Lambda M\otimes\cj M\succeq0$. Any
$Q\in\mathcal C$ satisfies $Q_{ijkl}=\cj{Q_{jilk}}=\cj{Q_{lkji}}=Q_{klij}$, and
is thus invariant under exchanging the two replicas $r\leftrightarrow s$.

For any $Q\in\mathcal C$, reflection positivity of the octahedron guarantees
that $N_v(Q)\succeq0$. Consider first the vertex $v=(AB;12)$
[Fig.~\ref{fig:C3v}(c)]. Removing $v$ and the opposite pole $v'=(AB;34)$ leaves
four equatorial vertices, which split into a right half
$H_1=\{(BC;14),(CA;13)\}$ carrying the replica-1 legs $(\mu_1,\nu_1)$ of $v$,
and a left half $H_2=\{(CA;24),(BC;23)\}$ carrying the replica-2 legs
$(\nu_2,\mu_2)$. The antiunitary mirror $\theta$, defined by the replica swap
$(12)$ combined with region exchange $A\leftrightarrow B$ and complex
conjugation, acts on the corner labels as
\begin{equation*}
\theta:\ \ \mu_1\leftrightarrow\nu_2,\ \ \nu_1\leftrightarrow\mu_2,\ \
\mu_3\leftrightarrow\nu_3,\ \ \mu_4\leftrightarrow\nu_4,\ \
\lambda_1\leftrightarrow\lambda_2\ \ (\lambda_3,\lambda_4\ \text{fixed}).
\end{equation*}
Using $Q_{ijkl}=\cj{Q_{lkji}}$, $\theta$ maps the tensors in $H_1$ to the
complex conjugates of the tensors in $H_2$ [for instance,
$Q_{\nu_1\lambda_4\nu_4\lambda_1}\mapsto Q_{\mu_2\lambda_4\mu_4\lambda_2}=\cj{Q_{\lambda_2\mu_4\lambda_4\mu_2}}$].
Meanwhile, $\theta$ cuts the opposite pole $v'=(AB;34)$ between its $H_1$ legs
$(\mu_3,\nu_4)$ and its $H_2$ legs $(\nu_3,\mu_4)$, which is precisely the
grouping $\Phi(Q)\succeq0$. Expanding $\Phi(Q)$ in its eigendecomposition,
\begin{equation*}
Q_{\mu_3\nu_4\mu_4\nu_3}=\sum_\rho\kappa_\rho\,
\omega^\rho_{\mu_3\nu_4}\,\cj{\omega^\rho_{\nu_3\mu_4}},\qquad
\kappa_\rho\ge0 ,
\end{equation*}
and contracting $H_1$ with $\omega^\rho$ into a tensor
$\ell^\rho_{\mu_1\nu_1;\lambda_3\lambda_4}$ (so that $H_2$ contracted with
$\cj{\omega^\rho}$ gives $\cj{\ell^\rho_{\nu_2\mu_2;\lambda_3\lambda_4}}$)
expresses $N_v(Q)$ as a Gram matrix:
\begin{equation}
[N_v(Q)]_{(\mu_1\nu_1),(\nu_2\mu_2)}=\sum_\rho\kappa_\rho
\sum_{\lambda_3\lambda_4}
\ell^\rho_{\mu_1\nu_1;\lambda_3\lambda_4}\;
\cj{\ell^\rho_{\nu_2\mu_2;\lambda_3\lambda_4}}\ \succeq0 .
\label{eq:Nv}
\end{equation}
By the symmetries of the octahedron (cyclic permutation of the regions combined
with replica permutations), every other vertex $v$ is equivalent to $(AB;12)$ up
to a possible swap of its two legs, which preserves positivity. Thus
$N_v(R_t)\succeq0$ for all $v$ and $t\in[0,1]$, establishing
$\gamma^{(3)}(R)\ge\gamma^{(3)}(R_0)$. Combining this with
$\gamma_A\gamma_B\gamma_C\le\chi^2\norm{R}{6}^6$ [Eq.~\eqref{eq:g2bound}] and
Eq.~\eqref{eq:g3lower} completes the proof of Theorem~\ref{thm:C3}:
\begin{equation}
\frac{\gamma^{(3)}}{\gamma_A\gamma_B\gamma_C}\ \ge\
\frac{\chi^{-4}\norm{R}{6}^6}{\chi^2\norm{R}{6}^6}=\chi^{-6} .
\label{eq:chainC3}
\end{equation}
At $\chi=1$, $s_1=1$, $\gamma_X=(\Tr m_1^4)^2$, and $\gamma^{(3)}=(\Tr m_1^4)^6$,
so Eq.~\eqref{eq:thmC3} is an equality. For $\chi>1$, equality in
Eq.~\eqref{eq:g3lower} would require all $\chi^2$ eigenvalues of $R$ to be equal
($R_{ijkl}=\Lambda\delta_{ij}\delta_{kl}$), which is incompatible with cyclic
symmetry $R_{ijkl}=R_{jkli}$; hence the bound is strict for $\chi>1$.

\subsection{\texorpdfstring{The $C_{4v}$ bound}{The C4v bound}}
\label{sec:C4}

\begin{theorem}[$C_{4v}$]\label{thm:C4}
For a corner environment of the form~\eqref{eq:H2} with $E_A=E_B=E$ and $E_C=E^2$,
\begin{equation}
\gamma^{(3)}\ge\chi^{-9}\,\gamma_A\gamma_B\gamma_C ,\qquad\text{i.e.}\qquad
\tilde{S}_2^{(3)}\le\tfrac92\ln\chi .
\label{eq:thmC4}
\end{equation}
\end{theorem}

\noindent As in Theorem~\ref{thm:C3}, the bound holds for any $D^L$ and
any positive spectrum, is an equality at $\chi=1$, and is strict for $\chi>1$.

\begin{figure}[b]
\centering
\includegraphics[width=\textwidth]{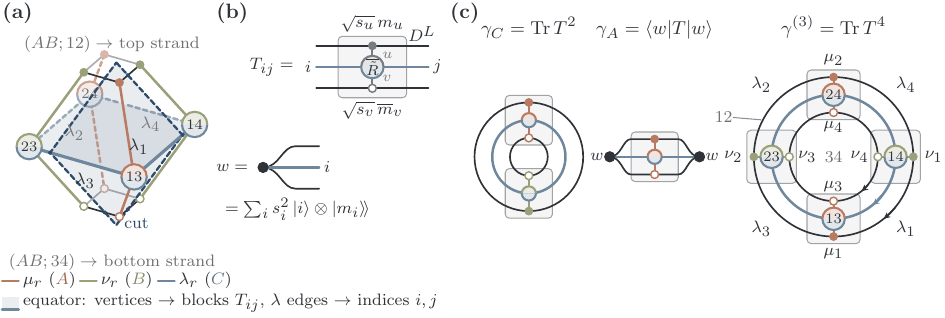}
\caption{The $C_{4v}$ bound: $\gamma_A$, $\gamma_C$ and $\gamma^{(3)}$ are
moments of one Hermitian matrix $T$, the transfer matrix around the equator of
the octahedron. (a)~The octahedron, Eq.~\eqref{eq:octa}, with the poles
$(AB;12)$ and $(AB;34)$ drawn as their loops, as in Fig.~1(b) of the main text:
a $D^L$ interface index through the interface matrices on the four legs. The equator is
the ring of $\lambda$ edges through the vertices $(CA;13)$, $(BC;14)$,
$(CA;24)$, $(BC;23)$, labelled $13$, $14$, $24$, $23$. The cut (dashed) is a
half-plane bounded by the axis through the two poles. It crosses each pole
loop once and the edge $\lambda_3$ once (dots), so it opens both pole
loops into the top and bottom strands of $T$, and the octahedron becomes a
periodic chain of four blocks, one per equatorial vertex. On the strands a dot shows how its matrix acts in the
clockwise direction of (c), $m$ (filled) or $\bar m=m^{\mathsf T}$ (open), not
on which interface it sits as in Fig.~1 of the main text; the loop of $(AB;34)$ runs
around the equator opposite to that of $(AB;12)$ and therefore carries $\bar m$.
(b)~The block $T_{ij}$ and the cap $w$, Eq.~\eqref{eq:Tw}: one equatorial
loop $\tilde R$, with its $\lambda$ legs $i$, $j$ and its piece of each strand;
$\tilde R=\sqrt{s_is_j}\,R$ carries the extra weight of the two $\lambda$ legs,
and a strand dot is an interface matrix $\sqrt s\,m$, as in Fig.~1 of the main text. The
same picture is a block in (c), whose boxes are the loops on $CA$ and $BC$. A block leaves open one interface matrix per strand, so it lies in the
$\chi^2$-dimensional span of the $m_u\otimes\bar m_v$. (c)~The three replica
quantities as moments of $T$, Eq.~\eqref{eq:Tmoments}. $\Tr T^4$ is the
octahedron of (a), closed again: the boxes are the equatorial vertices, in the
order $13,23,24,14$, joined by $\lambda_3,\lambda_2,\lambda_4,\lambda_1$ on the
middle ring, and the outer and inner rings, labelled $12$ and $34$, are the two
pole loops with their eight interface matrices.}
\label{fig:C4v}
\end{figure}

The idea of the proof is to express all three replica quantities as moments of a single Hermitian matrix $T$, the transfer matrix around the equator of the octahedron [Fig.~\ref{fig:C4v}(a)]. The proof has four steps. 

\begin{enumerate}\setlength{\itemsep}{2pt}\setlength{\parskip}{0pt}
\item[(i)] We construct a Hermitian matrix $T$ and a normalized vector
$|w\rangle$ such that $\gamma^{(3)}=\Tr T^4=\norm{T}{4}^4$, $\gamma_C=\Tr T^2$,
and $\gamma_A=\gamma_B=\langle w|T|w\rangle$ [Eq.~\eqref{eq:Tmoments}].
\item[(ii)] We show that $\gamma_C\le\gamma_A$ [Eq.~\eqref{eq:AC}], so it
suffices to bound $\gamma_A=\langle w|T|w\rangle$ from above in terms of
$\gamma^{(3)}=\norm{T}{4}^4$.
\item[(iii)] Because each block $T_{ij}$ of $T$ acts on the interfaces only
through the $\chi^2$-dimensional operator subspace
$\spanC\{m_u\otimes\cj{m_v}\}$, we construct a dual test operator $\Xi$ on this
subspace to bound $\gamma_A=\Tr(T\Xi)\le\norm{T}{4}\norm{\Xi}{4/3}$. This gives
$\gamma_A\le\chi^2\mathcal K(\gamma^{(3)})^{1/4}$ [Eq.~\eqref{eq:key}], where
$\mathcal K=\sum_k s_k^4\norm{m_k}{4}^2$.
\item[(iv)] Using H\"older's inequality, we bound $\mathcal K$ by the diagonal terms of the purity $\gamma_A$, obtaining $\mathcal K^4\le\chi\gamma_A$
[Eq.~\eqref{eq:Kholder}].
\end{enumerate}
Combining steps (ii)--(iv) yields the theorem:
\begin{equation*}
\gamma_A^4\;\overset{\text{(iii)}}{\le}\;\chi^8\mathcal K^4\gamma^{(3)}
\;\overset{\text{(iv)}}{\le}\;\chi^9\gamma_A\gamma^{(3)}\qquad\Longrightarrow\qquad
\gamma^{(3)}\ge\chi^{-9}\gamma_A^3\;\overset{\text{(ii)}}{\ge}\;
\chi^{-9}\gamma_A\gamma_B\gamma_C .
\end{equation*}

\textbf{\boldmath Construction of matrix $T$.}\ 
In the octahedron~\eqref{eq:octa}, the four $\lambda$ indices of region $C$ connect the four $CA$ and $BC$ vertices in a closed four-step cycle, while $(AB;12)$ and $(AB;34)$ form the top and bottom loops of four interface matrices [Fig.~\ref{fig:C4v}(a)]. Cutting across the top and bottom loops and one $\lambda$ bond [dashed line in Fig.~\ref{fig:C4v}(a)] unwraps the octahedron into a periodic chain of four identical transfer blocks $T_{ij}$ [Fig.~\ref{fig:C4v}(b,c)].
To make the blocks uniform, we absorb the extra $C_{4v}$ weight $\varpi_\lambda=s_{\lambda_1}s_{\lambda_2}s_{\lambda_3}s_{\lambda_4}$ symmetrically into these four vertices by defining $\tilde R_{iujv}=\sqrt{s_is_j}\,R_{iujv}$ on each $CA$ or $BC$ vertex, and each block $T_{ij}$ combines one such vertex with one matrix $\sqrt{s_u}\,m_u$ on the top line and one conjugated matrix $\sqrt{s_v}\,\cj{m_v}$ on the bottom line (since $(AB;34)$ is traversed in the opposite direction):
\begin{equation}
\begin{aligned}
T_{ij}\;&=\;\tnTbox\;=\;\sum_{uv}\cj{\tilde R_{iujv}}\sqrt{s_us_v}\;m_u\otimes\cj{m_v}
\;=\;s_is_j\sum_{uv}s_us_v\,\cj{f_{iujv}}\;m_u\otimes\cj{m_v},\\[2pt]
|w\rangle\;&=\;\tnWcap\;=\;\sum_is_i^2\,|i\rangle\otimes\kk{m_i}.
\end{aligned}
\label{eq:Tw}
\end{equation}
Here $T=\sum_{ij}|i\rangle\langle j|\otimes T_{ij}$ acts on $\mathbb C^\chi\otimes\mathbb C^{D^L}\otimes\mathbb C^{D^L}$, and $|w\rangle$ is a unit boundary vector ($\langle w|w\rangle=\sum_i s_i^4=1$) that closes the top and bottom lines through a single interface matrix $m_i$. Since $f_{juiv}=\cj{f_{iujv}}$ [Eq.~\eqref{eq:Rsym}] and $m_u,m_v$ are Hermitian, $T_{ji}=T_{ij}^\dagger$, so $T$ is Hermitian.

As shown in Fig.~\ref{fig:C4v}(c), all three replica contractions in Eqs.~\eqref{eq:octa} and~\eqref{eq:g2C4} are moments of $T$:
\begin{equation}
\gamma_C=\Tr T^2=\tnTrTtwo ,\qquad
\gamma_A=\gamma_B=\langle w|T|w\rangle=\tnWTW ,\qquad
\gamma^{(3)}=\Tr T^4=\tnTrTfour .
\label{eq:Tmoments}
\end{equation}
Closing four blocks into a ring directly reassembles the octahedron~\eqref{eq:octa}, giving $\gamma^{(3)}=\Tr T^4$. Closing two blocks into a ring contracts the interface matrices on the top and bottom lines via $\Tr(m_um_{u'})=\delta_{uu'}$, giving $\Tr T^2=\sum_{ijuv}s_us_v|\tilde R_{iujv}|^2=\sum_{ijuv}(s_is_js_us_v)^2|f_{iujv}|^2=\gamma_C$. Finally, sandwiching one block between $\langle w|$ and $|w\rangle$ closes the top and bottom lines through $m_i$ and $m_j$; using the vectorization identity $(U\otimes V)\kk Y=\kk{UYV^{\mathsf T}}$,
\begin{equation}
\bb{m_i}\,(m_u\otimes\cj{m_v})\,\kk{m_j}=\Tr(m_im_um_jm_v)=f_{iujv} ,
\label{eq:vecm}
\end{equation}
which immediately yields $\langle w|T|w\rangle=\sum_{ijuv}s_i^3s_j^3s_us_v|f_{iujv}|^2=\gamma_A$.

\textbf{\boldmath Comparison of $\gamma_A$ and $\gamma_C$.}\ By cyclic relabeling $(ijkl)\to(jkli)$ in Eq.~\eqref{eq:g2C4}, we can write
\begin{equation*}
\gamma_A=\sum|f_{ijkl}|^2(s_is_k)^3(s_js_l)=\sum|f_{ijkl}|^2(s_is_k)(s_js_l)^3 .
\end{equation*}
Averaging these two expressions and subtracting $\gamma_C=\sum|f_{ijkl}|^2(s_is_k)^2(s_js_l)^2$ gives
\begin{equation}
\gamma_A-\gamma_C=\tfrac12\sum_{ijkl}|f_{ijkl}|^2\,s_is_js_ks_l\,
(s_is_k-s_js_l)^2\ \ge0 .
\label{eq:AC}
\end{equation}
Since $\gamma_B=\gamma_A\ge\gamma_C$, it remains to show $\gamma^{(3)}\ge\chi^{-9}\gamma_A^3$.

\textbf{\boldmath H\"older's inequality on the operator span.}\ 
We now bound $\gamma_A=\langle w|T|w\rangle$ in terms of $\gamma^{(3)}=\Tr T^4=\norm{T}{4}^4$. For any test operator $\Xi$ such that $\langle w|T|w\rangle=\Tr(T\,\Xi)$, H\"older's inequality~\eqref{eq:holder} gives $\gamma_A\le\norm{T}{4}\norm{\Xi}{4/3}=(\gamma^{(3)})^{1/4}\norm{\Xi}{4/3}$.
The naive choice $\Xi=|w\rangle\langle w|$ has $\norm{\Xi}{4/3}=1$, which gives only the trivial area-law bound $\gamma^{(3)}\ge\gamma_A^4$ because $|w\rangle$ lives in the full space of dimension $\chi D^{2L}$. Crucial to our bound is that each block $T_{ij}$ in Eq.~\eqref{eq:Tw} lies in the much smaller $\chi^2$-dimensional subspace spanned by $\{m_u\otimes\cj{m_v}\}_{u,v=1}^\chi$. Consequently, $\Xi$ only needs to reproduce the expectation value $\langle w|\,\cdot\,|w\rangle$ on this $\chi^2$-dimensional subspace. Below we construct such a test operator $\Xi$ satisfying $\norm{\Xi}{4/3}\le\chi^2\mathcal K$, which yields
\begin{equation}
\gamma_A=\langle w|T|w\rangle=\tnWTW\le\chi^2\,\mathcal K\,(\gamma^{(3)})^{1/4},\qquad
\mathcal K=\sum_{k=1}^\chi s_k^4\norm{m_k}{4}^2 .
\label{eq:key}
\end{equation}

To construct $\Xi$ without introducing $D^L$-dependent factors, we need a basis $\{h_a\}_{a=1}^\chi$ of the real $\chi$-dimensional space $\mathcal V=\spanR\{m_1,\dots,m_\chi\}$ whose dual coordinate functionals are bounded in the Schatten $4$-norm (the orthonormal basis $\{m_k\}$ itself fails this requirement because $\Tr(m_k Y)=1$ does not bound $\norm{Y}{4}$ when $m_k\propto I$, where $\norm{m_k}{4}=D^{-L/4}$).

By Auerbach's lemma, we choose $\{h_1,\dots,h_\chi\}\subset\mathcal V$ to maximize the scale-invariant volume
\begin{equation*}
|\det(h_1,\dots,h_\chi)|\Big/\prod_{a=1}^\chi\norm{h_a}{4}
\end{equation*}
over the compact set of unit vectors $\norm{h_a}{4}=1$. Varying a single basis vector $h_a\to h_a+\epsilon Y$ ($Y\in\mathcal V$) at the maximum equates the variation of $\ln|\det|$ (which by Cramer's rule is the $a$-th coordinate of $Y$ in the basis $\{h_b\}$) to the variation of $\ln\norm{h_a}{4}=\frac14\ln\Tr(h_a^4)$, yielding the biorthogonality relation
\begin{equation}
h_a\in\mathcal V,\qquad \norm{h_a}{4}=\norm{h_a^3}{4/3}=1,\qquad
\Tr(h_a^3h_b)=\delta_{ab}\qquad(a,b=1,\dots,\chi).
\label{eq:auerbach}
\end{equation}
Thus the dual functionals $Y\mapsto\Tr(h_a^3 Y)$ have unit $4/3$-norm: $|\Tr(h_a^3 Y)|\le\norm{h_a^3}{4/3}\norm{Y}{4}=\norm{Y}{4}$ for all $Y\in\mathcal V$.

Expanding $m_u=\sum_aO_{ua}h_a$ with $O$ real allows us  to write each block as $T_{ij}=\sum_{ab}c^{ab}_{ij}\,h_a\otimes\cj{h_b}$. Substituting this expansion and $|w\rangle=\sum_i s_i^2|i\rangle\otimes\kk{m_i}$ into $\langle w|T|w\rangle$ via Eq.~\eqref{eq:vecm} gives
\begin{equation}
\langle w|T|w\rangle=\sum_{ijab}c^{ab}_{ij}\,\Gamma^{ab}_{ij},\qquad
\Gamma^{ab}_{ij}=s_i^2s_j^2\Tr(m_ih_am_jh_b),
\label{eq:Gamma}
\end{equation}
where each $\chi\times\chi$ matrix $\Gamma^{ab}$ is Hermitian ($\cj{\Gamma^{ab}_{ji}}=\Gamma^{ab}_{ij}$). Since $\Tr(h_a^3 h_c)=\delta_{ac}$ extracts the coefficient $c^{ab}_{ij}$ from $T_{ij}$, the test operator
\begin{equation}
\Xi=\sum_{a,b=1}^\chi\cj{\Gamma^{ab}}\otimes h_a^3\otimes\cj{h_b^3}
\label{eq:Xi}
\end{equation}
satisfies $\Tr(T\,\Xi)=\sum_{ij}\Tr(T_{ij}\Xi_{ji})=\sum_{ijab}c^{ab}_{ij}\Gamma^{ab}_{ij}=\langle w|T|w\rangle$.

To bound $\norm{\Xi}{4/3}$, note that $\Gamma^{ab}_{ij}=\Tr[(s_i^2h_am_i)^\dagger(s_j^2m_jh_b)]$ is the overlap matrix $\Gamma^{ab}=U_a^\dagger W_b$ of the maps $U_a,W_b:\mathbb C^\chi\to\mathbb C^{D^L\times D^L}$ defined by $U_ae_i=s_i^2h_am_i$ and $W_be_i=s_i^2m_ih_b$. Applying H\"older's inequality~\eqref{eq:holder} with $(r,p,p')=(2,4,4)$ and $\norm{h_a}{4}=1$ gives
\begin{equation}
\begin{aligned}
&\norm{U_a}{2}^2=\sum_i s_i^4\norm{h_am_i}{2}^2
\le\sum_i s_i^4\norm{h_a}{4}^2\norm{m_i}{4}^2=\mathcal K,\\[2pt]
&\norm{\Gamma^{ab}}{4/3}\le\norm{\Gamma^{ab}}{1}\le\norm{U_a}{2}\,\norm{W_b}{2}
\le\mathcal K ,
\end{aligned}
\label{eq:Gammanorm}
\end{equation}
and similarly $\norm{W_b}{2}^2\le\mathcal K$. Because Schatten norms are multiplicative under tensor products and $\norm{h_a^3}{4/3}=1$, each of the $\chi^2$ terms in Eq.~\eqref{eq:Xi} has $4/3$-norm at most $\mathcal K$. The triangle inequality then gives $\norm{\Xi}{4/3}\le\chi^2\mathcal K$, proving Eq.~\eqref{eq:key}.

\textbf{\boldmath Bound on $\mathcal K$ by the purity.}\ The quantity $\mathcal K=\sum_k s_k^4\norm{m_k}{4}^2$ is bounded by the diagonal $(i=j=k=l)$ terms of $\gamma_A$ in Eq.~\eqref{eq:g2C4}: since $f_{kkkk}=\Tr(m_k^4)=\norm{m_k}{4}^4$ and all terms of Eq.~\eqref{eq:g2C4} are nonnegative,
\begin{equation*}
\sum_{k=1}^\chi s_k^8\norm{m_k}{4}^8\ \le\ \gamma_A .
\end{equation*}
Applying H\"older's inequality with exponents $(4,\frac43)$ to $\mathcal K=\sum_k\big(s_k^2\norm{m_k}{4}^2\big)\,s_k^2$, followed by the dimension bound~\eqref{eq:count} with $n=\chi$, $a=\frac23$, $b=1$ and $\sum_k s_k^4=1$, gives
\begin{equation}
\mathcal K=\sum_k\big(s_k^8\norm{m_k}{4}^8\big)^{1/4}s_k^2
\le\Big(\sum_k s_k^8\norm{m_k}{4}^8\Big)^{1/4}\Big(\sum_k(s_k^4)^{2/3}\Big)^{3/4}
\le\gamma_A^{1/4}\chi^{1/4},
\label{eq:Kholder}
\end{equation}
or $\mathcal K^4\le\chi\gamma_A$.

\textbf{\boldmath The $\chi^{-9}$ bound, equality, and strictness.}\ Raising Eq.~\eqref{eq:key} to the fourth power and inserting $\mathcal K^4\le\chi\gamma_A$ gives
\begin{equation}
\gamma_A^4\le\chi^8\mathcal K^4\gamma^{(3)}\le\chi^9\gamma_A\gamma^{(3)},
\qquad\text{i.e.}\qquad
\gamma^{(3)}\ge\chi^{-9}\gamma_A^3\ge\chi^{-9}\gamma_A\gamma_B\gamma_C ,
\label{eq:chainC4}
\end{equation}
where we used $\gamma_B=\gamma_A\ge\gamma_C$ from Eq.~\eqref{eq:AC}. Eight of the nine powers of $\chi$ come from the $\chi^2$-dimensional operator span raised to the fourth power, and the remaining factor of $\chi$ comes from Eq.~\eqref{eq:Kholder}.

At $\chi=1$, $s_1=1$, $\gamma_A=\gamma_B=\gamma_C=(\Tr m_1^4)^2$, and $\gamma^{(3)}=(\Tr m_1^4)^6$, so $\tilde{S}_2^{(3)}=0$ and Eq.~\eqref{eq:thmC4} is an equality. For $\chi>1$, the bound is strict: if $m_im_j\ne0$ for some $i\ne j$, then $f_{iijj}=\norm{m_im_j}{2}^2>0$, so the off-diagonal $(i,i,j,j)$ terms in Eq.~\eqref{eq:g2C4} make $\sum_k s_k^8\norm{m_k}{4}^8<\gamma_A$ and Eq.~\eqref{eq:chainC4} is strict. Otherwise, $m_km_l=0$ for all $k\ne l$ (block-orthogonal corner), so $f_{ijkl}$ vanishes unless $i=j=k=l$, reducing both $C_{3v}$ and $C_{4v}$ contractions to
\begin{equation}
\gamma_A=\gamma_B=\gamma_C=\sum_k s_k^8\norm{m_k}{4}^8,\qquad
\gamma^{(3)}=\sum_k s_k^{16}\norm{m_k}{4}^{24}
\label{eq:blockorth}
\end{equation}
(for $C_{4v}$, with $s_k^4$ replaced by $s_k^3$ in $C_{3v}$). Applying H\"older's inequality with exponents $(3,\frac32)$ and $\sum_k s_k^4=1$ then gives $\gamma_A=\sum_k(s_k^{16}\norm{m_k}{4}^{24})^{1/3}(s_k^4)^{2/3}\le(\gamma^{(3)})^{1/3}$, so $\gamma^{(3)}\ge\gamma_A\gamma_B\gamma_C$ and $\tilde{S}_2^{(3)}\le0<\tfrac92\ln\chi$.

\subsection{Absence of a bound without symmetry}
\label{sec:nosym}

The symmetric form of the environments is essential for Theorems~\ref{thm:C3} and~\ref{thm:C4}. Without it, $\tilde{S}_2^{(3)}$ is unbounded already at $\chi=2$. We demonstrate this using record states in which the physical state of each region records the virtual indices on its two interfaces,
\begin{equation}
|\psi\rangle=\sum_{abc}\sqrt{w^A_{ac}\,w^B_{ba}\,w^C_{cb}}\;|ac\rangle_A\,|ba\rangle_B\,|cb\rangle_C .
\label{eq:record}
\end{equation}
Here each $w^X$ is a $D^L\times D^L$ matrix with nonnegative entries whose rows and columns lie on the same interfaces as those of $E_X$. The region tensors $X_{p;\alpha\beta}=\delta_{p,\alpha\beta}\sqrt{w^X_{\alpha\beta}}$ yield the diagonal environments
\begin{equation}
(E_X)_{\alpha\alpha';\beta\beta'}=\delta_{\alpha\alpha'}\delta_{\beta\beta'}\,w^X_{\alpha\beta} .
\label{eq:Erecord}
\end{equation}
Each $E_X$ acts as $w^X$ on the diagonal subspace spanned by $|\beta\beta\rangle$ and vanishes elsewhere, so its rank equals $\operatorname{rank}(w^X)$.

In Eq.~\eqref{eq:Z}, the Kronecker deltas of Eq.~\eqref{eq:Erecord} equate all ket and bra indices within each cycle of the relative permutation $\pi=\sigma_Y^{-1}\sigma_X$ on every interface. Each cycle therefore retains only a single independent index, reducing the replica contractions to
\begin{equation}
Z_1=\Tr(w^Cw^Bw^A),\qquad
Z_2^A=\sum_{ac}\big(w^A_{ac}\big)^2\big[(w^Cw^B)_{ca}\big]^2,\qquad
Z_4=\Tr(W^CW^BW^A),
\label{eq:Zrecord}
\end{equation}
with $Z_2^B$ and $Z_2^C$ given by cyclic permutations of $A$, $B$, and $C$. In $Z_4$, each interface carries two two-cycles and hence two independent indices, so the four copies of $E_X$ combine into $W^X_{\alpha_1\alpha_2;\beta_1\beta_2}=w^X_{\alpha_1\beta_1}w^X_{\alpha_1\beta_2}w^X_{\alpha_2\beta_1}w^X_{\alpha_2\beta_2}$.

For any integer $d\ge1$, we take $D^L=d+1$ with basis vectors $e_0,\dots,e_d$ and $u=e_1+\dots+e_d$, and set
\begin{equation}
w^A=e_0e_0^{\mathsf T}+e_1u^{\mathsf T},\qquad
w^B=ue_0^{\mathsf T}+e_0e_1^{\mathsf T},\qquad
w^C=e_0u^{\mathsf T}+ue_0^{\mathsf T}.
\label{eq:wex}
\end{equation}
All three matrices have rank $2$, so every environment passes exactly through a corner bond of dimension $\chi=2$. Direct evaluation of Eqs.~\eqref{eq:gammas} and~\eqref{eq:Zrecord} yields $Z_1=2d$, $\gamma_A=\gamma_B=(d+1)/(4d)$, $\gamma_C=1/(2d)$, and $\gamma^{(3)}=1/(8d^2)$, giving
\begin{equation}
\tilde{S}_2^{(3)}=\ln\frac{d+1}{2\sqrt d}\;\simeq\;\frac12\ln\frac d4 .
\label{eq:Snosym}
\end{equation}
Thus $\tilde{S}_2^{(3)}$ grows without bound as $d\to\infty$, exceeding the $C_{3v}$ bound $3\ln2$ already at $d=254$. For any $\chi>2$, taking the direct sum of each $w^X$ with the $(\chi-2)\times(\chi-2)$ identity matrix $I_{\chi-2}$ raises every rank to $\chi$ while shifting Eq.~\eqref{eq:Snosym} only by $O(\chi/d)$.

This construction violates both assumptions of Theorems~\ref{thm:C3} and~\ref{thm:C4}: the environments differ across regions, and none has the positive semidefinite form~\eqref{eq:H2} because $w^A$ and $w^B$ are asymmetric while $w^C$ has eigenvalues $\pm\sqrt d$. Consequently, no upper bound on $\tilde{S}_2^{(3)}$ in terms of $\chi$ alone holds for a generic PEPS.

\subsection{Scope}
\label{sec:remarks}

As discussed in Sec.~\ref{sec:hyp}, the strict $C_{3v}$ or $C_{4v}$ reflection and rotation symmetries of Eq.~\eqref{eq:sym_sm} guarantee that the corner environment $E$ is Hermitian ($E=E^\dagger$) and that the region environments take the symmetric forms $E_A=E_B=E_C=E$ ($C_{3v}$) or $E_A=E_B=E$, $E_C=E^2$ ($C_{4v}$). In the $C_{3v}$ honeycomb geometry, where the corner bisector cuts only virtual bonds, reflection symmetry also guarantees $E=GG^\dagger\succeq0$; on the square lattice, where the diagonal bisector passes through lattice sites, positive semidefiniteness of $E$ is an additional requirement.

For an exact corner environment of rank up to $D^{2L}$, Theorems~\ref{thm:C3} and~\ref{thm:C4} recover the standard extensive area-law bounds $\tilde{S}_2^{(3)}\le 6L\ln D$ and $\tilde{S}_2^{(3)}\le 9L\ln D$. Their key utility is for boundary-MPS or corner-transfer-matrix approximations~\cite{Nishino1996,Orus2009} that compress each corner environment through a single corner bond of dimension $\chi$ in the positive semidefinite form~\eqref{eq:H2}: any such approximation can capture a positive tripartite entanglement $\tilde{S}_2^{(3)}>0$ only if $\chi\ge e^{\tilde{S}_2^{(3)}/3}$ ($C_{3v}$) or $\chi\ge e^{2\tilde{S}_2^{(3)}/9}$ ($C_{4v}$). Note that the numerical bMPS algorithm of Sec.~\ref{sec:contract} evaluates $S^{XY}$ and $R^{XY}$ directly without enforcing positivity or reflection symmetry, where $S^{XY}$ is a general $\chi\times\chi$ matrix rather than the diagonal $s_k\delta_{kl}$ of Eq.~\eqref{eq:S}.

Finally, the bounds are one-sided: block-orthogonal corners satisfy $\tilde{S}_2^{(3)}\le0$ [Eq.~\eqref{eq:blockorth}], so a negative $\tilde{S}_2^{(3)}$ places no lower bound on $\chi$. Moreover, the prefactors $3$ and $9/2$ are not tight: numerical optimization over small Hermitian positive semidefinite corners gives maximum ratios $\tilde{S}_2^{(3)}/\ln\chi\approx 0.255, 0.27, 0.29$ for $\chi=2,3,4$ in both geometries, indicating that the optimal constants lie between these values and $3$ ($9/2$). Because our proof relies on bosonic tensor contractions, parity-graded fermionic PEPS~\cite{Kraus2010} (where replica swaps introduce fermion signs) lie outside the scope of Theorems~\ref{thm:C3} and~\ref{thm:C4}.

\section{Monte Carlo evaluation of \texorpdfstring{$\tilde{S}_2^{(3)}$}{S-tilde} for the classical Ising state}
\label{sec:mc}

The amplitudes of the classical Ising state are Boltzmann weights, so its replica
contractions are classical partition functions~\cite{Stephan2009}. On a finite lattice $\tilde{S}_2^{(3)}$
can therefore be computed directly by Monte Carlo, without a boundary
contraction. We write $e^{-2\tilde{S}_2^{(3)}}$ as the ratio of two six-layer Ising
models that differ only on the interfaces, and evaluate the ratio by
thermodynamic integration with cluster updates~\cite{Hastings2010RenyiQMC,Humeniuk12QMC}.

\subsection{Replica partition functions}

On an $L\times L$ square lattice with open boundaries and even $L$, the
classical Ising state is
\begin{equation}
|\psi(\beta)\rangle=\sum_{\{s\}}\exp\Big(\frac\beta2\sum_{\langle ij\rangle}s_is_j\Big)\,|\{s\}\rangle ,
\qquad s_i=\pm1 ,
\label{eq:mcpsi}
\end{equation}
with norm $Z_1=\langle\psi|\psi\rangle=\sum_{\{s\}}e^{\beta\sum_{\langle ij\rangle}s_is_j}$,
the partition function of the classical Ising model. Region $C$ is one half of
the lattice, and $A$ and $B$ are the two quadrants of the other half, so that
the three regions meet at the center.

The replica contractions $Z(\sigma_A,\sigma_B,\sigma_C)$ of
Sec.~\ref{sec:setting} take a simple form. The amplitudes are real and
diagonal in the spin basis, so contracting the physical indices of region $X$
between ket $r$ and bra $\sigma_X(r)$ sets the bra configuration of replica
$\sigma_X(r)$ on $X$ equal to the ket configuration $s^{(r)}$ of replica $r$.
The ket and bra factors of each bond then give
\begin{equation}
Z(\sigma_A,\sigma_B,\sigma_C)=\sum_{\{s^{(r)}\}}\exp\Big\{\frac\beta2
\sum_{\langle ij\rangle}\sum_{r=1}^{n}\big[s_i^{(r)}s_j^{(r)}
+s_i^{(r)}s_j^{(\pi_{ij}(r))}\big]\Big\},\qquad
\pi_{ij}=\sigma_Y^{-1}\sigma_X\ \ (i\in X,\ j\in Y).
\label{eq:mcZ}
\end{equation}
On a bond inside a region $\pi_{ij}$ is the identity, and the bond couples
each replica to itself with the Ising coupling $\beta$. On a bond of the
interface $XY$, the bra term couples replica $r$ at $i$ to replica $\pi(r)$ at
$j$, with $\pi=\sigma_Y^{-1}\sigma_X$ the relative permutation of
Sec.~\ref{sec:seams}. By Eq.~\eqref{eq:gammas},
\begin{equation}
\tilde{S}_2^{(3)}=\tfrac12\big(\ln Z_2^A+\ln Z_2^B+\ln Z_2^C-\ln Z_4-2\ln Z_1\big) .
\label{eq:mcS}
\end{equation}
This is a difference of entropies, and nothing forces it to be positive.

\subsection{Two six-layer Ising models}

The numerator and the denominator of
$e^{-2\tilde{S}_2^{(3)}}=Z_4Z_1^2/(Z_2^AZ_2^BZ_2^C)$ contain the same number of
replicas, six. Both are therefore six-layer Ising models of the form
Eq.~\eqref{eq:mcZ}, with layers $a=1,\dots,6$ and region permutations
\begin{equation}
\begin{aligned}
N:&\quad \sigma_A=I,\quad \sigma_B=(12)(34),\quad \sigma_C=(13)(24),
&&Z_N=Z_4Z_1^2,\\
D:&\quad \sigma_A=(12),\quad \sigma_B=(34),\quad \sigma_C=(56),
&&Z_D=Z_2^AZ_2^BZ_2^C .
\end{aligned}
\label{eq:mcND}
\end{equation}
In $N$, layers $1$--$4$ form the four-replica contraction and layers $5$, $6$
are two copies of the norm; in $D$ the layer pairs $(12)$, $(34)$ and $(56)$
carry $Z_2^A$, $Z_2^B$ and $Z_2^C$. With
$K_E(s)=\sum_{\langle ij\rangle}\sum_{ab}J^{E,ij}_{ab}\,s_{i,a}s_{j,b}$ the
log weight of model $E=N,D$, the couplings are
\begin{equation}
J^{E,ij}_{ab}=\frac\beta2\big[\delta_{ab}+\delta_{b,\pi^E_{ij}(a)}\big],
\qquad Z_E=\sum_se^{K_E(s)},\qquad \tilde{S}_2^{(3)}=\tfrac12(\ln Z_D-\ln Z_N) .
\label{eq:mcJ}
\end{equation}
Inside each region both models couple every layer to itself with strength
$\beta$, so they are identical away from the interfaces. On the interfaces the
relative permutations are
\begin{equation}
\pi^N_{AB}=\pi^D_{AB}=(12)(34),\qquad
\pi^N_{BC}=(14)(23),\quad \pi^D_{BC}=(34)(56),\qquad
\pi^N_{CA}=(13)(24),\quad \pi^D_{CA}=(12)(56).
\label{eq:mcpi}
\end{equation}
In this assignment of layers the interface $AB$ is also the same in both
models, and only the bonds of $BC$ and $CA$ distinguish them. For $\beta\ge0$
every coupling in Eq.~\eqref{eq:mcJ} is ferromagnetic.

\subsection{Thermodynamic integration and cluster updates}

We connect the two models by the interpolating log weight
$K_\lambda=(1-\lambda)K_D+\lambda K_N$, $0\le\lambda\le1$, with the probability
distribution $p_\lambda(s)=e^{K_\lambda(s)}/Z_\lambda$. Since
$d\ln Z_\lambda/d\lambda=\langle K_N-K_D\rangle_\lambda$,
\begin{equation}
\tilde{S}_2^{(3)}=-\frac12\int_0^1d\lambda\,\langle\Delta K\rangle_\lambda,\qquad
\Delta K=K_N-K_D=\frac\beta2\sum_{\langle ij\rangle\in BC,\,CA}\ \sum_{a=1}^6
s_{i,a}\big(s_{j,\pi^N_{ij}(a)}-s_{j,\pi^D_{ij}(a)}\big).
\label{eq:mcTI}
\end{equation}
The terms $\delta_{ab}$ of the couplings cancel in $\Delta K$, and so do all
bonds away from $BC$ and $CA$. The sign follows from
$\tilde{S}_2^{(3)}=\tfrac12(\ln Z_D-\ln Z_N)$.

At every $\lambda$ the weight $e^{K_\lambda}$ is a product of ferromagnetic
pair couplings: $\beta$ inside the regions, and on an interface $\beta/2$
between equal layers, $(1-\lambda)\beta/2$ along $\pi^D$ and $\lambda\beta/2$
along $\pi^N$, couplings that join the same pair of spins being added. It is
therefore sampled with Swendsen--Wang cluster updates~\cite{Swendsen1987}:
each coupling $J$ between two aligned spins is activated with probability
$1-e^{-2J}$, and every connected cluster of activated couplings is flipped
with probability $\frac12$. The integral in Eq.~\eqref{eq:mcTI} is evaluated
by Gauss--Legendre quadrature with $12$ nodes. At each node the measurements of
$\Delta K$ follow the equilibration sweeps and are grouped into $20$
contiguous blocks, and the block errors of the nodes are combined with the
quadrature weights. The estimate of $\tilde{S}_2^{(3)}$ is exact in the limit of long
runs and converged quadrature; its error bars assume blocks longer than the
autocorrelation time and negligible correlations between nodes, which the
cluster updates make plausible but do not guarantee.

\subsection{Comparison with iPEPS}

\begin{figure}[t]
\centering
\includegraphics[width=\textwidth]{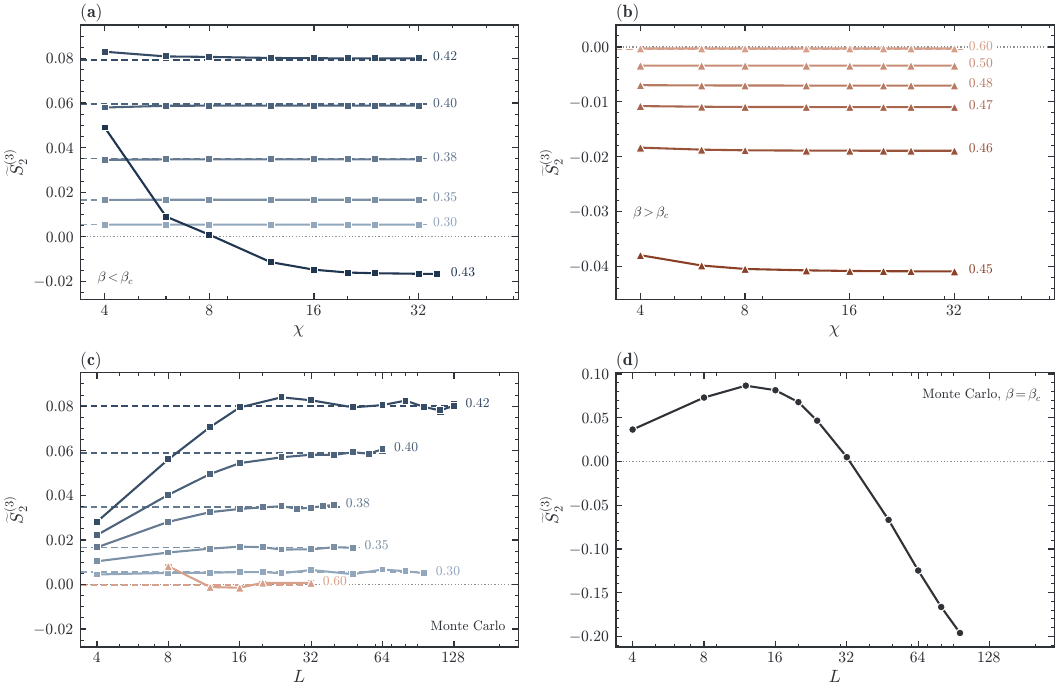}
\caption{Convergence of the classical Ising PEPS in the boundary dimension and
comparison with Monte Carlo. (a), (b) $\tilde{S}_2^{(3)}$ against $\chi$ at fixed
$\beta$ on the disordered and ordered sides, with an unconstrained boundary
MPS. Four points at $\beta=0.30$ and $0.38$ where the contraction fails are
omitted. Dashed lines are Monte Carlo plateaus where they are available.
(c) Monte Carlo $\tilde{S}_2^{(3)}$ on open $L\times L$ lattices against $L$ for $\beta=0.30$--$0.42$ and $\beta=0.60$, with dashed lines at the $\chi$-converged iPEPS values. (d) Monte Carlo $\tilde{S}_2^{(3)}$ at $\beta_c$ against $L$.}
\label{fig:rkmc}
\end{figure}

Away from the critical region both the boundary dimension and the lattice
size converge, and the two methods can be compared directly. We measure the
distance from $\beta_c$ by the exact spin correlation length $\xi_\beta$, with
$\xi^{-1}=2(\beta^*-\beta)$ for $\beta<\beta_c$, $\xi^{-1}=4(\beta-\beta^*)$
for $\beta>\beta_c$ and $e^{-2\beta^*}=\tanh\beta$. At fixed $\beta$
the iPEPS junction term converges in $\chi$ [Fig.~\ref{fig:rkmc}(a,b)]. Far
from $\beta_c$ a boundary dimension $\chi=8$ already suffices, and closer to
$\beta_c$ the convergence is slower, as for $\beta=0.43$ with
$\xi_\beta\approx23$. A corner-transfer-matrix
contraction~\cite{Nishino1996,Orus2009} gives the same values within
$10^{-5}$.

The Monte Carlo estimate at each $\beta$ is a constant fit to its largest
sizes, which lie beyond about eight correlation lengths. We keep it when these
values are constant and when the direct integral of Eq.~\eqref{eq:mcTI}
agrees within three standard deviations with its reconstruction from
separately integrated components $\ln Z_2^X$ and $\ln Z_4$. On the disordered
side this holds for all nine values from $\beta=0.10$ to $\beta=0.42$, up to
$\xi_\beta\approx12$. These plateaus agree with the iPEPS values within two
standard deviations, including the maximum $\tilde{S}_2^{(3)}\approx0.08$.
Figure~\ref{fig:rkmc}(c) shows five of them together with $\beta=0.60$. On the ordered side only $\beta=0.60$ and
$\beta=0.70$ pass, and they deviate from the iPEPS values by $0.5$ and $2.3$
standard deviations. Closer to the transition the direct integral and its
reconstruction disagree by up to about ninety standard deviations, and we
leave these points out.

At $\beta_c$ the Monte Carlo junction term has no plateau
[Fig.~\ref{fig:rkmc}(d)]. It rises to a maximum near $L\approx12$ and then
decreases steadily with $L$. The finite size acts as an infrared cutoff, as
the finite boundary dimension does for the iPEPS.

\subsection{Classical Ising PEPS at finite boundary dimension}
\label{sec:rkoff}

\begin{figure}[t]
\centering
\includegraphics[width=0.62\textwidth]{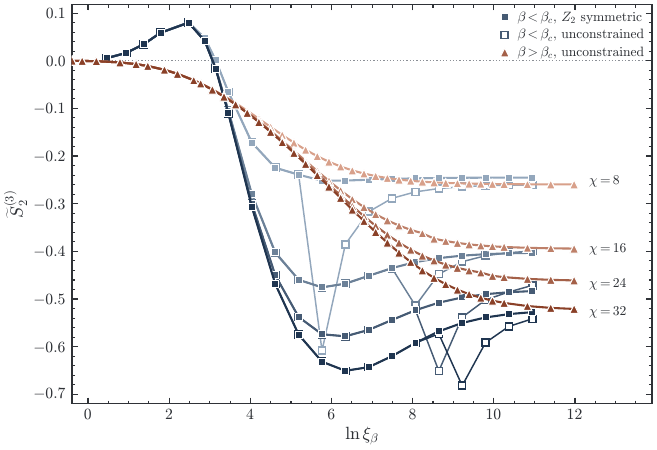}
\caption{Junction term of the classical Ising PEPS against the exact
correlation length $\xi_\beta$, for boundary dimensions $\chi=8$, $16$, $24$
and $32$ (colors). On the ordered side ($\beta>\beta_c$, dashed) the boundary
MPS is unconstrained. On the disordered side ($\beta<\beta_c$, solid) open
squares are unconstrained and filled squares are $Z_2$ symmetric. The dips of
the unconstrained disordered data come from a premature breaking of the
spin-flip symmetry of the boundary MPS.}
\label{fig:rkoff}
\end{figure}

Figure~\ref{fig:rkoff} follows the junction term through the transition at
fixed boundary dimension. For short correlation lengths the data for all
$\chi$ coincide with the converged values of Fig.~\ref{fig:rkmc}, and the two
sides behave differently. On the ordered side $\tilde{S}_2^{(3)}$ decreases
monotonically. On the disordered side it rises to $\tilde{S}_2^{(3)}\approx0.08$ at
$\xi_\beta\approx12$, changes sign near $\xi_\beta\approx22$ and then
decreases. Once $\xi_\beta$ exceeds $\xi_\chi$, the curves
for different $\chi$ separate and saturate. The cutoff is then set by $\chi$,
and the saturated values lie close to those at $\beta_c$ for the same $\chi$
[main-text Fig.~\FigRK(c)]. On the disordered side an unconstrained boundary
MPS breaks the spin-flip symmetry of the boundary state before $\xi_\beta$
reaches $\xi_\chi$. This produces the sharp dips of the open squares, which
move to longer correlation lengths as $\chi$ grows. Imposing the $Z_2$
symmetry on the boundary MPS, with even and odd sectors of dimension $\chi/2$,
removes them. Some seam transfer matrices then have an exactly degenerate
leading eigenvalue, and we fix the combination by propagating the far
boundary with power iteration. On the ordered side the unconstrained boundary
MPS converges to a symmetry-broken state with the exact spontaneous
magnetization and needs no constraint.

\section{Transverse-field Ising iPEPS}
\label{sec:tfim}

\begin{figure}[t]
\centering
\includegraphics[width=0.85\textwidth]{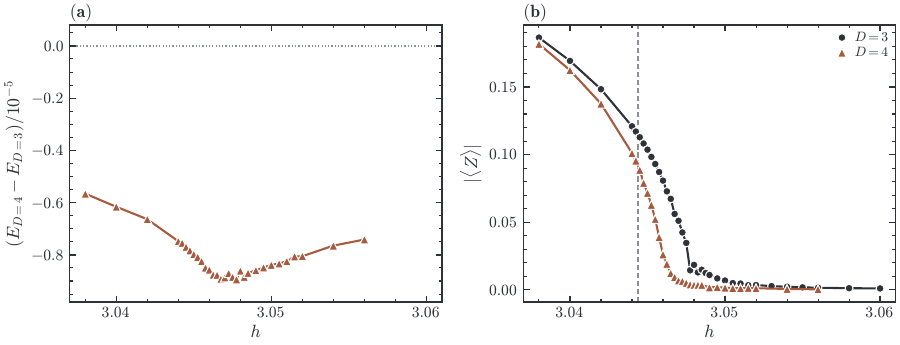}
\caption{Optimized iPEPS of the transverse-field Ising model against $h$, for
$D=3$ at $\chi_{\rm opt}=48$ and $D=4$ at $\chi_{\rm opt}=96$. At each $h$ the
state of lowest energy is shown. (a) Energy per site of the $D=4$ state
relative to the $D=3$ state. (b) Magnetization $|\langle Z\rangle|$ in the CTMRG environment. The dashed line marks the quantum Monte Carlo critical field $h_c=3.04438$. }
\label{fig:tfimgs}
\end{figure}

We optimize $C_{4v}$-symmetric iPEPS for
$H=-\sum_{\langle ij\rangle}Z_iZ_j-h\sum_iX_i$ by automatic differentiation in
a CTMRG environment of dimension $\chi_{\rm opt}$. Near the transition the
optimization can end in different local minima. At each $h$ we therefore
start from several converged states and keep the one of lowest energy. For
$D=3$ the initial states are taken from $h=3.038$ on the ordered side and from
$h=3.05$ and $3.056$ on the disordered side. For $D=4$ all runs start from the
ordered state at $h=3.038$.

Figure~\ref{fig:tfimgs} shows the selected states. The $D=4$ energies lie $10^{-5}$ below the $D=3$ ones, with the largest gain near
the transition. The magnetization drops steeply where the correlation length
$\xi$ of the CTMRG environment peaks [main-text
Fig.~\FigTFIM(c)], at $h\approx3.0458$ for $D=4$ and $h\approx3.0475$ for
$D=3$. On the disordered side it leaves a small tail, which is smaller for
$D=4$. Most $D=4$ runs and about a third of the $D=3$ runs stop at the step
limit before the gradient reaches $10^{-5}$. Their final gradients stay below
$10^{-4}$ for $D=4$ and below $2\times10^{-3}$ for $D=3$.

\begin{figure}[t]
\centering
\includegraphics[width=0.85\textwidth]{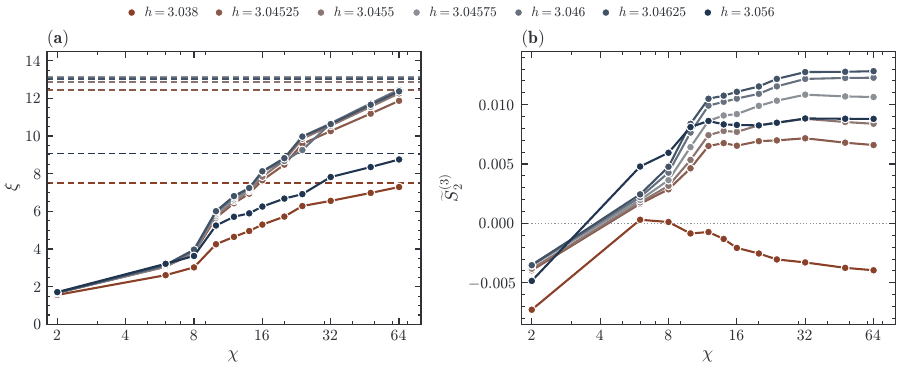}
\caption{Fixed $D=4$, $\chi_{\rm opt}=96$ states at the fields $h$ given in
the legend, measured with an unconstrained boundary MPS of dimension $\chi$.
(a) Correlation length $\xi_\chi$ from VUMPS. Dashed lines give correlation length $\xi$ from CTMRG of the same states. (b) Junction term $\tilde{S}_2^{(3)}$.}
\label{fig:tfimchi}
\end{figure}

For seven fixed $D=4$ states we evaluate $\tilde{S}_2^{(3)}$ with an unconstrained
boundary MPS of dimension $\chi=2$--$64$, as in Sec.~\ref{sec:contract}.
Figure~\ref{fig:tfimchi}(a) shows that $\xi_\chi$ approaches $\xi$ from below and reaches about $95\%$ of it at $\chi=64$. Near the transition $\tilde{S}_2^{(3)}$ grows with $\chi$ and levels off for $\chi\gtrsim32$ [Fig.~\ref{fig:tfimchi}(b)]. The plateau rises from $\tilde{S}_2^{(3)}\approx0.007$ at $h=3.04525$ to $\tilde{S}_2^{(3)}\approx0.013$ at $h=3.04625$. The disordered state at
$h=3.056$ levels off at $\tilde{S}_2^{(3)}\approx0.009$. In the ordered state at
$h=3.038$ the junction term turns negative and still decreases slowly at
$\chi=64$.

\bibliography{ref}